%% file: main.tex
\documentclass[letterpaper]{article} 
\usepackage{aaai2027}  
\usepackage[hyphens]{url}  
\usepackage{graphicx} 
\usepackage{natbib}  
\usepackage{caption} 
\usepackage{algorithmic}
\usepackage{amsmath}
\usepackage{amssymb}
\usepackage{amsthm}
\usepackage{acronym}
\usepackage{xspace}
\usepackage[ruled,vlined,linesnumbered]{algorithm2e}
\usepackage{wasysym}
\usepackage{enumitem}
\usepackage{tcolorbox}
\usepackage{threeparttable}
\usepackage{multirow} 
\usepackage{makecell}
\newtheorem{theorem}{Theorem}

\newtheorem{lemma}[theorem]{Lemma}
\newtheorem{corollary}[theorem]{Corollary}

\usepackage[caption=false,font=scriptsize,labelfont=rm,textfont=rm]{subfig}
\newcommand{\ie}{i.e.,\xspace}
\newcommand{\eg}{e.g.,\xspace}

\newcommand{\eat}[1]{}
\usepackage{pifont}
\usepackage{comment}

\newcounter{checksubsection}
\newcounter{checkitem}[checksubsection]

\usepackage{xcolor} 
\newcommand{\adjustspace}[1]{}
\newcommand{\tool}{{NAFU}\xspace}

\newcommand{\moddifA}{\texttt{Mod\ding{172}}\xspace}
\newcommand{\modclpA}{\texttt{Mod\ding{173}}\xspace}
\newcommand{\modsupA}{\texttt{Mod\ding{174}}\xspace}

\usepackage{booktabs}
\usepackage{tabularx}
\usepackage{array}
\usepackage[table]{xcolor}
\usepackage{mathtools}

\makeatletter
\newcommand{\algstage}[1]{%
	\BlankLine
	\begingroup
		\algocf@seteveryparnl{\relax}%
		\tcp{\textit{#1}}%
	\endgroup
	\algocf@linesnumbered
}
\makeatother

\definecolor{dkgreen}{rgb}{0,0.6,0}

\SetCommentSty{mycommfont}
\title{\tool: A Principled Difficulty-Calibrated Framework for Adaptive Federated Unlearning}
\author {
    Yunbo Li,
    Jiaping Gui\corresponding,
    Pujia Zheng,
    Yue Wu\corresponding
}
\affiliations {
    School of Computer Science, Shanghai Jiao Tong University, Shanghai, China\\
    \{li-yun-bo, jgui, zhengpujia, wuyue\}@sjtu.edu.cn
}

\begin{document}

\maketitle

\begin{abstract}

Federated unlearning (FU) enables the removal of designated data from a trained global model without retraining from scratch, a capability increasingly required by data protection regulations. Existing direct-editing FU methods are computationally lightweight but apply a uniform, request-independent intervention strength, which fails to account for the observation that unlearning difficulty varies across requests due to differences in feature entanglement and requester-update salience. To address this limitation, we propose NAFU (Neuron-aware Adaptive Federated Unlearning), a direct-editing framework that adapts its intervention strength using a requester-local difficulty surrogate for each request. We use the minimum intervention satisfying forgetting and retention criteria as an operator-relative characterization of request difficulty, and construct two complementary requester-local surrogates for representation interference and latest-update directional salience, which guide a neuron-aware adaptive pruning module with a dual-mask mechanism to suppress forget-dominant features while preserving retain-relevant ones, followed by a one-step feature suppression that mitigates structural distortion. We further establish controllability bounds on the edit radius and Retrain-relative objective deviation. Extensive experiments on CIFAR-10, FEMNIST, and ImageNet-1K with up to 100 clients demonstrate that NAFU achieves superior utility-efficacy-efficiency trade-offs compared to recovery-based and direct-editing baselines, scaling robustly across model capacities, federation sizes, data heterogeneity, and concurrent requests.

\end{abstract}

\begin{links}
	\link{Code}{https://github.com/bkjod/NAFU}
	\link{Extended version}{https://arxiv.org/abs/2612.14720}
\end{links}

\input{input/intro}
\input{input/rw}
\input{input/pre}
\input{input/method}
\input{input/thm}
\input{input/exp}
\input{input/sum}

\section*{Acknowledgments}
This work was supported by the Natural Science Foundation of China (No. U2572202).

\nocite{%
  asad2020fedopt,caldas2018leaf,collins2022fedavg,crawshaw2023federated,%
  das2022faster,griewank2008evaluating,gupta2021adaptive,he2016deep,%
  karimireddy2020scaffold,krizhevsky2009learning,li2019convergence,%
  li2020federated,li2021fedbn,liu2023certified,mcinnes2018umap,%
  reddi2020adaptive,sekhari2021remember,ullah2021machine,li2026gradient,li2026fedqs%
}
\bibliography{aaai2027}

\clearpage

\input{input/appendix}

\end{document}

%% file: input/intro.tex
\section{Introduction}
\label{sec:introduction}

Federated learning (FL) trains a shared model over decentralized data without centralizing raw samples~\cite{konevcny2015federated,mcmahan2017communication,cai2024famos,li2026towards,li2026local}. Regulations such as the General Data Protection Regulation (GDPR) establish the ``right to be forgotten''~\cite{harding2019understanding, garg2020formalizing}, requiring that trained models support the removal of specific data after deployment, whether to honor deletion requests, rectify mislabeled samples, or mitigate the effects of poisoned data. This requirement has motivated federated unlearning (FU), which aims to remove the influence of designated data from a trained global model without centralizing raw data or retraining from scratch~\cite{liu2020federated}.

Existing FU methods broadly fall into two families. \textit{Recovery-based} methods~\cite{liu2021federaser,liu2022right} reconstruct retained-data training trajectories but incur history, coordination, and storage costs. In contrast, \textit{direct-editing} methods~\cite{halimi2022federated,khalil2025not} avoid this overhead but typically apply a request-independent intervention strength. Request-dependent unlearning difficulty makes a shared intervention strength unreliable. Because forget-retain entanglement varies across requests~\cite{zhao2024makes, romandini2024federated}, a fixed edit may either over-perturb retained utility or leave residual information. An effective mechanism should therefore adapt its intervention using request-specific signals that inform an appropriate edit.

Achieving such calibration in realistic FL environments involves several constraints. A principal challenge is partial observability: the target data has already been integrated into the global model through cross-client aggregation, and the requesting client cannot access other clients' data, local training dynamics, or historical states. Request difficulty must therefore be inferred from local information alone. Furthermore, to keep in-place editing efficient, this inference must be lightweight. Even a difficulty-calibrated edit may indiscriminately affect features shared between the forget and retain sets, potentially reducing utility. Thus, an effective solution should combine requester-local difficulty signals with edit localization and control of non-target activation drift.

To address these requirements, we propose \tool (\textbf{N}euron-aware \textbf{A}daptive \textbf{F}ederated \textbf{U}nlearning), which translates a requester-local difficulty score into a controlled, retain-aware model edit through three integrated modules. The first module, \textbf{unlearning difficulty assessment}, constructs this score from two complementary signals: forget-retain entanglement in the model's representation space and the directional salience of the requester's latest update. This score then guides a \textbf{neuron-aware adaptive pruning} module, which uses a dual mask to compare activations on the forget and retain sets, attenuating forget-dominant neurons while preserving those relevant to the retain set. The difficulty score modulates the pruning intensity, assigning larger edit budgets to requests with stronger local difficulty signals. To mitigate utility loss from pruning, a \textbf{selective feature suppression} module applies one block-local gradient step to attenuate residual target-associated features while limiting non-target activation drift. Our analysis shows how the difficulty score controls the edit-radius bound and decomposes the resulting \textit{Retrain}-relative objective deviation. The unlearning edit executes entirely on the requesting client using only its local data, the current global model, and its latest upload state, requiring no server-side history or non-requesting client participation. Concurrent deltas computed against the same snapshot are applied additively at the server. Here, ``difficulty-calibrated'' denotes requester-local adaptation of the intervention budget.

We evaluate \tool on client, sample, and class unlearning tasks using CIFAR-10, FEMNIST, and a large-scale ResNet-152/ImageNet-1K benchmark. On CIFAR-10 client unlearning, \tool reaches 61.5\% accuracy and a 14.5\% backdoor attack success rate (ASR) before recovery, compared with 23.7\%/26.9\% for PGD~\cite{halimi2022federated} and 43.5\%/18.3\% for NoT~\cite{khalil2025not}. Under the same federated recovery used to match \textit{Retrain} accuracy on CIFAR-10 and FEMNIST, \tool requires less communication and reduces total runtime by 24.3-73.6\% relative to PGD and by 27.6-78.8\% relative to NoT. Moreover, \tool incurs no persistent server-side cache: its edit completes in 64.57 s with 0.04 GB of communication, and reaching \textit{Retrain}-level utility takes 440.81 s in total, whereas FedEraser~\cite{liu2021federaser} requires 4,176 s, 11.47 GB of communication, and 9.38 GB of server-side cache, and retraining requires 16,328 s and 50.04 GB. Across all six settings, \tool achieves the highest Balanced Unlearning Score (BUS) among direct-editing methods (0.947-0.985). Scalability experiments over larger backbones, federation sizes, data heterogeneity levels, and concurrent requests show that \tool maintains high BUS values, \eg 0.98 on ResNet-152 client unlearning and 0.954/0.988 on $N=100$ client/sample unlearning.

Our key contributions are as follows:
\begin{itemize}[leftmargin=*, noitemsep, topsep=0pt]
    \item We present \tool, a difficulty-calibrated federated unlearning method. We formulate unlearning difficulty as a minimum-intervention problem and develop a requester-local adaptive edit with a closed-form retain-aware attenuation rule and a one-step masked-proximity refinement.
	\item We formulate and evaluate federated unlearning under concrete operational scenarios, including client, sample, and class unlearning, and show that \tool achieves a favorable balance among retained utility, operational unlearning efficacy, and system cost.
	\item We demonstrate that \tool scales beyond small benchmarks to large, heterogeneous federations, supporting practical deletion as requests arise.
\end{itemize}

%% file: input/rw.tex
\section{Related Work}
\label{sec:related_work}

\subsection{Recovery-based Federated Unlearning}

Recovery-based methods reconstruct an unlearned model by leveraging stored training histories, checkpoints, or gradient residuals. FedEraser~\cite{liu2021federaser} replays stored client updates to reverse a target client's contribution. Rapid retraining approaches accelerate re-optimization over retained data~\cite{wu2022federated,che2023fast,liu2022right}, while exact variants retain intermediate states for provable removal~\cite{xiong2023exact,fraboni2024sifu}. FedRecovery~\cite{zhang2023fedrecovery} estimates and subtracts a client's contribution from stored residuals, and auxiliary correction modules have also been explored~\cite{gu2024unlearning,wu2025zero,guo2025forgetting,zhong2025unlearning}. However, these methods' overhead scales with the federation size and the number of historical rounds maintained. They typically assume pre-provisioned server-side resources, which may be impractical in dynamic federated environments.

\subsection{Direct-editing Federated Unlearning}

Direct-editing methods apply in-place modifications to the trained model's parameters, avoiding retraining or multi-round coordination to achieve initial unlearning. PGD Unlearn~\cite{halimi2022federated} performs bounded gradient ascent on the local loss, while NoT~\cite{khalil2025not} selectively negates weights in chosen layers. A related line of work edits parameters identified through class-discriminative pruning~\cite{wang2022federated}, feature-sensitivity analysis~\cite{gu2024ferrari}, or saliency- and perturbation-based selection~\cite{leng2025fedssu,zhao2023federated,usmani2025federated}. These methods are effective in their intended settings, but many of these methods are designed around a specific request granularity, such as removing a designated class or feature, and their selection mechanism presupposes that request structure. More fundamentally, current direct edits apply a uniform intervention strength. This design does not accommodate the observation that unlearning difficulty varies across requests due to feature entanglement and requester-update salience~\cite{zhao2024makes,romandini2024federated}. A fixed-strength edit may over-perturb easy requests or under-perturb hard ones, and without a retain-aware mechanism, it may indiscriminately affect features shared between the forget and retain sets.

\subsection{Positioning of \tool}

\tool differs from recovery-based FU by avoiding unlearning-specific server history and non-requester participation when unlearning locally. The key distinctions from prior direct-editing methods are threefold: 

\noindent\textbf{(1) Request-adaptive strength selection:} Prior methods apply uniform intervention. We motivate request-dependent adaptation through an operator-relative formulation and use two complementary local surrogates to set the budget.

\noindent\textbf{(2) Retain-aware pruning:} Class-discriminative pruning (CDP)~\cite{wang2022federated} uses TF-IDF statistics aggregated from clients to downweight shared channels; however, its fixed-ratio pruning still removes channels that are useful for retained classes and disrupts the network structure. In contrast, our closed-form soft mask attenuates only those units that are selected more frequently on the local forget set than on the retain set, thereby preserving the network structure.

\noindent\textbf{(3) Optimization-derived refinement:} Our feature suppression step is derived from a one-step Lagrangian formulation for masked proximity preservation.

%% file: input/pre.tex
\section{Preliminaries}
\label{sec:preliminaries}

\subsection{Federated Learning Setting}

We consider an FL system with a server and $N$ clients $\{\mathcal{C}_i\}_{i=1}^N$, each with private data $\mathcal{D}_i$. Following FedAvg, in each global round $t$, a selected subset $\mathcal{S}_t$ receives the global model $w_g^t$, performs local SGD, and uploads updated models $w_i^t$. The server aggregates them as $w_g^{t+1} = \sum_{i \in \mathcal{S}_t} p_i^t w_i^t$, where $p_i^t = |\mathcal{D}_i| / \sum_{j \in \mathcal{S}_t} |\mathcal{D}_j|$.

\subsection{Unlearning Request and Protocol}

Given a deployed model $w_g^t$, a requesting client $\mathcal{C}_i$ issues an unlearning request to remove a target subset $\mathcal{D}_i^u \subseteq \mathcal{D}_i$, leaving $\mathcal{D}_i^r = \mathcal{D}_i \setminus \mathcal{D}_i^u$. The goal is to produce $w_i^u = \mathcal{U}(w_g^t; \mathcal{D}_i^u,\mathcal D_i^r)$ that no longer exhibits behavior attributable to $\mathcal{D}_i^u$, while preserving utility on retained data. The key constraint is partial observability: $\mathcal{C}_i$ cannot access other clients' data, training dynamics, or historical states.

We adopt a requester-local protocol. The requesting client $\mathcal{C}_i$ computes $w_i^{u}$ locally and uploads the update $\Delta^{u}_{i}=w_i^{u}-w^{t}_{g}$, upon which the server refreshes the global model as $w^{t,+}_{g}=w^{t}_{g}+\Delta^{u}_{i}$. For $q$ concurrent requests computed against the same snapshot $w^{t}_{g}$, the server applies each delta upon arrival; after all $q$ arrivals the refreshed model is $w^{t,+}_{g}=w^{t}_{g}+\sum_{k=1}^{q}\Delta^{u}_{k}$, which is invariant to the arrival order. Requests issued after a refresh are computed against the refreshed model. No non-requesting client participates in the edit, and the server stores no unlearning-specific history or cache; the requester retains only its latest available upload $w_i^{t'}$, the corresponding aggregation weight $p_i^{t'}$, and participation round $t' < t$, which supports delayed requests without intermediate global snapshots.

\subsection{Request Granularities}

We consider three request types:

\begin{itemize}[leftmargin=*, itemsep=0pt, topsep=2pt, parsep=0pt]
	\item \textbf{Client unlearning} ($\mathcal{D}_i^u = \mathcal{D}_i$, $\mathcal{D}_i^r = \emptyset$): full revocation of a client's contribution.
	\item \textbf{Sample unlearning} ($\mathcal{D}_i^u \subset \mathcal{D}_i$, $\mathcal{D}_i^r \neq \emptyset$): removal of a designated subset of local records.
    \item \textbf{Class unlearning}: removal of all samples of a designated semantic class within the requester's local data. Following FedAU~\cite{gu2024unlearning}, our experiments assign all training records of the target class to a single requester.
\end{itemize}

Across all types, the objective is to bring $w_i^u$ close to a model retrained on the retained data, so that any residual signal approaches that oracle.

%% file: input/method.tex
\section{Design of \tool}
\label{sec:method}

\subsection{Overview}

\begin{figure*}[!t]
	\centering
	\includegraphics[width=0.8\textwidth]{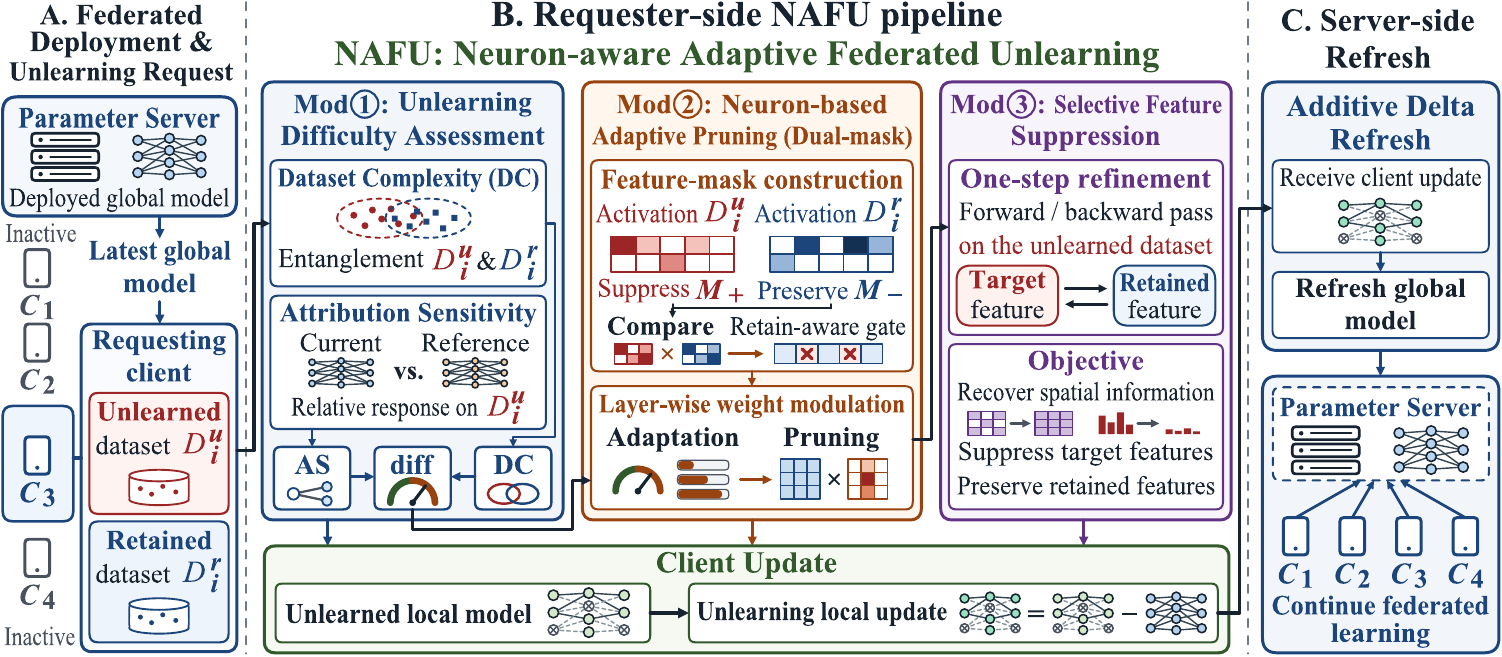}
	\caption{Overview of \tool. After a client issues an unlearning request, \tool assesses the unlearning difficulty using the global model and local dataset (\moddifA), performs neuron-aware adaptive pruning to suppress target-associated signals (\modclpA), and applies selective feature suppression to limit non-target activation drift (\modsupA).}
	\label{fig:system}
\end{figure*}

\tool combines a requester-local difficulty surrogate with a score-controlled, retain-preserving edit. As shown in Fig.~\ref{fig:system}, upon a request $(\mathcal{D}_i^u, \mathcal{D}_i^r)$, the requesting client executes three sequential stages on $w_g^t$. \moddifA  constructs a requester-local score from strictly local signals, combining forget-retain entanglement in the representation space of $w_g^t$ with the current forget-loss sensitivity along the requester's latest-update direction. \modclpA converts this score into an adaptive edit budget and performs a retain-aware dual-mask modulation that suppresses units dominated by the forget set while preserving units at least as active on the retain set. \modsupA applies a lightweight block-local refinement step that suppresses residual target responses while limiting non-target activation drift induced by the coarse parameter edit. The requester then uploads only the delta $\Delta_i^u = w_i^u - w_g^t$, and the server performs a deterministic refresh, so an edit computed locally takes effect on the deployed global model.

\subsection{Unlearning Difficulty Assessment (\moddifA)}
\label{sec:moddif}

Unlearning requests are heterogeneous in difficulty: forget and retain sets may exhibit varying entanglement, and latest-update directional salience may vary across requests. A fixed-strength edit cannot account for either factor. \moddifA constructs a difficulty score from two complementary local proxies and uses this score to adapt the subsequent edit.

\noindent\textbf{Operator-relative difficulty.}
For one request, let $w_r$ denote the Retrain oracle, and let $\tau$ controls the edit strength and
\begin{equation}
w_\tau = \mathcal{U}_\tau(w_g^t;\mathcal{D}_i^u,\mathcal{D}_i^r), \qquad \tau\in\mathcal{T}\subseteq\mathbb{R}_{+}.
\end{equation}
Let $\mathcal{E}_u(w,w_r)\ge 0$ and $\mathcal{E}_{\mathrm{ret}}(w,w_r)\ge 0$ denote the request-specific forgetting discrepancy and retained-utility discrepancy, respectively, with $\mathcal{E}_u(w_r,w_r)= \mathcal{E}_{\mathrm{ret}}(w_r,w_r)=0$. For fixed tolerances $\varepsilon_u,\varepsilon_r$, define
\begin{equation}
\begin{split}
    d_{\mathcal U}^{\star} (w_g^t;\mathcal{D}_i^u,\mathcal{D}_i^r) &= \inf\bigl\{ \tau\in\mathcal T: \mathcal E_u(w_\tau,w_r)\le\varepsilon_u, \\
    &\qquad\qquad \qquad \; \; \mathcal E_{\mathrm{ret}}(w_\tau,w_r) \le\varepsilon_r \bigr\},
\end{split}
\label{eq:target_difficulty}
\end{equation}
with $\inf\varnothing=+\infty$, defining an operator- and tolerance-relative characterization of request difficulty. Without access to $w_r$, \tool constructs a normalized requester-local difficulty score $\mathit{diff}$ from the two complementary signals to set the edit budget in \modclpA.

\noindent\textbf{Dataset Complexity (DC).} Let $g(\xi,w)$ denote the penultimate-layer embedding. For $\xi\in\mathcal{D}_i^u$, define:
\begin{equation}
	\psi_u(\xi, w_g^t)=\frac{\phi(\xi, w_g^t; \mathcal{D}_i^r)-\phi(\xi, w_g^t; \mathcal{D}_i^u)}{\max\{\phi(\xi, w_g^t; \mathcal{D}_i^r),\phi(\xi, w_g^t; \mathcal{D}_i^u)\}},
	\label{equ:silhouette_coefficient}
\end{equation}
where $\phi(\xi, w; \mathcal{D})=\|g(\xi,w)-\frac{1}{|\mathcal{D}|}\sum_{\xi'\in\mathcal{D}}g(\xi',w)\|_F$. A symmetric $\psi_r$ is defined for $\xi\in\mathcal{D}_i^r$. Averaging yields $\bar{\psi}\in[-1,1]$, and $DC=(1-\bar{\psi})/2$. Smaller $DC$ supports a smaller edit budget. Theoretically, let $\mathbb P_u$ and $\mathbb P_r$ denote the distributions of $h=g(\xi,w_g^t)$ induced by the forget and retain data on the feature space $(\mathcal{H},\mathcal{B}(\mathcal{H}))$, respectively. Define their total-variation distance as
\begin{equation}
d_{\mathrm{TV}}(\mathbb P_u,\mathbb P_r) \coloneqq \sup_{\Omega\in\mathcal B(\mathcal H)} \left| \mathbb P_u(\Omega)-\mathbb P_r(\Omega) \right|.
\label{eq:tv_definition}
\end{equation}
For any measurable suppression $s_{\mathrm{sup}}:\mathcal H\rightarrow[0,1]$,
\begin{equation}
\mathbb E_{\mathbb P_r}[s_{\mathrm{sup}}] \ge \mathbb E_{\mathbb P_u}[s_{\mathrm{sup}}] - d_{\mathrm{TV}}(\mathbb P_u,\mathbb P_r).
\label{eq:feature_overlap_bound}
\end{equation}
Under a Gaussian model with shared isotropic covariance and concentrated within-set distances, the DC approximation increases as the total-variation distance decreases (see the appendix). For a fixed forget-side effect, a smaller total-variation distance raises the lower bound on retain-side suppression in Eq.~\eqref{eq:feature_overlap_bound}. DC estimates this overlap using forward passes over the requester's forget and retain sets. For client unlearning or degenerate embeddings, we conservatively set $DC=1$.

\noindent\textbf{Attribution Sensitivity (AS).} Let $t'< t$ denote the requester's latest participation round, $L_i(w;\mathcal D)$ denote client $i$'s average loss on dataset $\mathcal D$, and let $(w_i^{t'},p_i^{t'})$ be the corresponding stored upload and aggregation weight. Define $\gamma_i^{t'}=p_i^{t'}/(1-p_i^{t'})$ and the aggregation-weighted removal probe $\widehat{w}_{g,-i}^{t,t'} = w_g^t-\gamma_i^{t'}\bigl(w_i^{t'}-w_g^t\bigr)$.
We define
\begin{equation}
\mathrm{AS}(w_g^t;\mathcal D_i^u) = \min\left( \frac{\left|L_i(\widehat{w}_{g,-i}^{t,t'};\mathcal D_i^u)-L_i(w_g^t;\mathcal D_i^u)\right|} {L_i(\widehat{w}_{g,-i}^{t,t'};\mathcal D_i^u)},1\right),
\label{equ:as_score}
\end{equation}
where the dependence on the latest participation round $t'$ is implicit. A larger AS indicates a greater relative change in the forget loss along the probe direction; at a fixed DC, it lowers $\mathit{diff}$ in Eq.~\eqref{equ:diff} and thus reduces the pruning budget, which limits over-editing. When $t'=t-1$, the probe recovers the same-round leave-one-out aggregate; for an older upload ($t'<t-1$), it re-anchors that upload at the current global model after the intervening updates (see the appendix for details). We set $\mathrm{AS}=0$ when the stored tuple is unavailable.

\noindent\textbf{Difficulty score.} The two proxies are combined as:
\begin{equation}
	\mathit{diff}=\lambda(1-AS(w_g^t;\mathcal{D}_i^u))+(1-\lambda)\,DC(w_g^t;\mathcal{D}_i^u,\mathcal{D}_i^r),
	\label{equ:diff}
\end{equation}
where $\lambda\in[0,1]$ balances the two terms and the resulting score sets the pruning budget in \modclpA. For client unlearning, $DC=1$, so Eq.~\eqref{equ:diff} reduces to $\mathit{diff}=1-\lambda\,\mathrm{AS}(w_g^t;\mathcal{D}_i^u)$.

\subsection{Neuron-based Adaptive Pruning (\modclpA)}
\label{sec:modclp}

Given $\mathit{diff}$, \modclpA edits the model by contrasting activations: features used more by the forget set than the retain set are suppressed, while shared features are preserved.

\noindent\textbf{Difficulty-controlled dual masks.} For each editable layer $l$, let $P^{(l)}$ denote the number of candidate output units. Forward passes on $\mathcal{D}_i^u$ and $\mathcal{D}_i^r$ yield sample-level binary masks $m_\xi^{(l)}\in\{0,1\}^{P^{(l)}}$ selecting top-$\lceil \rho_l P^{(l)} \rceil$ activations, where $\rho_l=\min(1,\alpha \cdot \mathit{diff})$. Averaging gives soft frequency masks:
\begin{equation}
	M_{+}^{(l)} = \frac{1}{|\mathcal{D}_i^u|} \sum_{\xi \in \mathcal{D}_i^u} m_{\xi}^{(l)}, \qquad
	M_{-}^{(l)} = \frac{1}{|\mathcal{D}_i^r|} \sum_{\xi \in \mathcal{D}_i^r} m_{\xi}^{(l)},
	\label{equ:frequency_masks}
\end{equation}
with $M_{-}^{(l)}=\mathbf{0}$ for client unlearning. The feature-space scaling mask is:
\begin{equation}
	M'^{(l)} = \mathbf{1} - \mathrm{ReLU}\!\left(M_+^{(l)} - M_-^{(l)}\right),
	\label{equ:feature_mask}
\end{equation}
attenuating only features with forget-side frequency exceeding retain-side frequency. If $M_+^{(l)}[r]\le M_-^{(l)}[r]$, then $M'^{(l)}[r]=1$; all scaling factors lie in $[0,1]$.

\noindent\textbf{Theoretical analysis.} Let $\chi^{(l)}=M_+^{(l)}-M_-^{(l)}$ and $a^{(l)}=\mathbf1-M'^{(l)}$. We define
\begin{equation}
a^{(l)\star} = \arg\max_{0\le a\le1} \left\langle\chi^{(l)},a\right\rangle - \frac12\|a\|_2^2.
\label{eq:dual_mask_objective}
\end{equation}
Because $\chi^{(l)}\in[-1,1]^{P^{(l)}}$, the unique solution is $a^{(l)\star}=\operatorname{ReLU}(\chi^{(l)})$, and hence $M'^{(l)} = \mathbf1-\operatorname{ReLU} (M_+^{(l)}-M_-^{(l)})$. The Top-$K_l$ construction controls the candidate budget.

\noindent\textbf{Layer-wise weight modulation.} The feature-space mask $M'^{(l)}$ is mapped to a weight-space scaling mask $M_s^{(l)}$: for convolutional layers, broadcast to the corresponding output-channel kernel; for linear layers, applied row-wise. The pruned model is obtained via Hadamard modulation $W^{(l)} \leftarrow W^{(l)} \odot M_s^{(l)}$, preserving structural form while selectively suppressing parameters.

\subsection{Selective Feature Suppression (\modsupA)}
\label{sec:modsup}

After \modclpA, two residual issues remain: target-associated responses may persist, and mapping feature-space masks to parameter-space modulation may introduce structural distortion. 
For each editable layer $l$, let $X^{(l)}$ denote its stop-gradient input under the \modclpA model, with $\mathcal A_l$ denoting the isolated affine operation of the editable layer, and define
\begin{equation}
Y_{\Theta}^{(l)}=\mathcal A_l(\Theta^{(l)};X^{(l)}), \qquad Y_g^{(l)}=\mathcal A_l(\Theta_g^{(l)};X^{(l)}),
\end{equation}
where $\Theta_g^{(l)}$ is the frozen pre-\modclpA reference parameter.
With $M_+^{(l)}$ fixed, we consider the masked-proximity problem
\begin{equation}
\begin{aligned}
\min_{\Theta^{(l)}}\quad& \left\| \bigl(Y_{\Theta}^{(l)}-Y_g^{(l)}\bigr) \odot \bigl(1-M_+^{(l)}\bigr) \right\|_2^2 \\
\text{s.t.}\quad& \left\| Y_{\Theta}^{(l)} \odot M_+^{(l)} \right\|_1 \le \kappa_l ,
\end{aligned}
\label{eq:masked_proximity}
\end{equation}
where $\kappa_l\ge0$ specifies the admissible masked response. For a multiplier $\mu_l>0$, dropping the constant $-\mu_l\kappa_l$ and positively rescaling the Lagrangian yields
\begin{equation}
\begin{split}
    &\mathcal{L}^{(l)}(\Theta^{(l)})  = \left\| Y_{\Theta}^{(l)}\odot M_+^{(l)} \right\|_1 \\ & \quad + \epsilon \left\| \bigl(Y_{\Theta}^{(l)}-Y_g^{(l)}\bigr) \odot \bigl(1-M_+^{(l)}\bigr) \right\|_2^2 , \quad \epsilon=\mu_l^{-1}.
\end{split}
\label{eq:suppression_loss}
\end{equation}
The objective is averaged over $\mathcal D_i^u$ using sample-weighted mini-batch gradient accumulation. Let $\overline{\mathcal L}^{(l)}$ denote the sample average of Eq.~\eqref{eq:suppression_loss} over $\mathcal D_i^u$. Then, \modsupA admits the subgradient update
\begin{equation}
\Theta_u^{(l)} = \Theta_m^{(l)} - \eta_s \bar g_{\Theta,m}^{(l)}, \qquad \bar g_{\Theta,m}^{(l)} \in \partial\overline{\mathcal L}^{(l)} \bigl(\Theta_m^{(l)}\bigr).
\label{eq:layer_local_update}
\end{equation}
With $X^{(l)}$, $M_+^{(l)}$, and $Y_g^{(l)}$ fixed, $\overline{\mathcal L}^{(l)}$ is convex in the isolated layer parameters. Stop-gradient inputs make the implemented refinement block separable across editable layers.

%% file: input/thm.tex
\section{Theoretical Analysis}
\label{sec:theory}
We analyze \tool through two controllability results: an edit-radius bound and a \textit{Retrain}-relative objective bound that separates edit-induced deviation from the stability cost of data removal; detailed proofs are in the appendix. Throughout, we assume the change in each layer's response induced by the mask modulation is uniformly bounded by $G$ (implied up to a constant by bounded feature maps \cite{ioffe2015batch,hardt2016train}), and that the adjoint of each detached layer-local map is non-expansive. For Theorem~\ref{thm:gap_retrain} we additionally assume $F(\cdot)$ is $\beta$-smooth, FedAvg is $\varepsilon_{\mathrm{stab}}$-stable under single-sample neighboring datasets \cite{sun2024understanding}, and the deployed model $w_g$ is $\nu$-approximately stationary for $F$, i.e., $\|\nabla F(w_g)\|_2\le\nu$, reflecting that requests are issued on a converged model. For notational brevity, we write $w_g\equiv w_g^t$ and $w_u\equiv w_i^u$ throughout this section.

\begin{theorem}[Bounded Local Edit]
	\label{thm:bounded_edit}
	Let $w_g$ be the received global model and $w_u$ the model after the block-local updates in Eq.~\eqref{eq:layer_local_update}.
	For each layer $l\in\mathcal{J}$ with $\mathcal{J}$ as the editable layer index set, let $P^{(l)}$ denote the number of output units, $K_l=\lceil \rho_l P^{(l)}\rceil$ with $\rho_l=\min\{1,\alpha\cdot \mathit{diff}\}$. Let $\mathcal{E}_l(K_l)$ be the maximum sum of squared $\ell_2$ norms of the parameter groups corresponding to any subset of at most $K_l$ output units.
	Then:
	\begin{equation}
		\|w_u-w_g\|_2 \le \sqrt{\sum_{l\in\mathcal J} \mathcal E_l(K_l)} + \eta_s\sqrt{\sum_{l\in\mathcal J}\left(2K_l+8\epsilon^2G^2\right)}.
		\label{eq:edit_bound}
	\end{equation}
\end{theorem}

Both terms are monotone in $\mathit{diff}$ through $K_l$, establishing explicit control of the edit radius by the requester-local score.

\begin{theorem}[\textit{Retrain}-Relative Deviation]
	\label{thm:gap_retrain}
	Let $B_{\mathrm{edit}}$ denote the right-hand side of Eq.~\eqref{eq:edit_bound} and $w_r$ the retraining oracle. Define $F$ as a $\beta$-smooth evaluation objective. Under the smoothness and stability assumptions, if $n_u=|\mathcal{D}_i^u|$, then:
	\begin{equation}
    \mathbb E \left[ |F(w_u)-F(w_r)| \right] \le \nu B_{\mathrm{edit}} + \frac{\beta}{2}B_{\mathrm{edit}}^2 + n_u\varepsilon_{\mathrm{stab}}.
		\label{eq:retrain_gap}
	\end{equation}
\end{theorem}

The bound separates the edit-dependent terms $\nu B_{\mathrm{edit}}+\frac{\beta}{2}B_{\mathrm{edit}}^2$ from the FedAvg stability term $n_u\varepsilon_{\mathrm{stab}}$. The two results are complementary: Theorem~\ref{thm:bounded_edit} bounds the edit radius under the chosen pruning budget, and Theorem~\ref{thm:gap_retrain} uses this bound to control the gap to \textit{Retrain}.

%% file: input/exp.tex
\section{Evaluation}
\label{sec:eval}

We evaluate \tool across unlearning efficacy, resource efficiency, scalability, robustness to data heterogeneity, hyperparameter sensitivity, and ablation studies. We implement all methods using PyTorch on a workstation with an Intel i9-14900KF CPU and an NVIDIA RTX 4090 GPU. All reported results represent averages over three independent runs. We provide detailed results in the appendix.

\subsection{Experimental Setup}
\label{sec:eva-setup}

\noindent\textbf{Requests and probes.}
Following prior work~\cite{gu2024unlearning,liu2021federaser}, we assess forgetting with behavioral probes, since certifying complete removal remains open~\cite{xue2026verification}. For \textit{client unlearning}, one randomly selected client revokes its full contribution, and we measure backdoor attack success rate $A_{\mathrm{bd}}$~\cite{bagdasaryan2020backdoor}. For \textit{sample unlearning}, the requester revokes 50\% of its local records, and we measure membership-inference accuracy $A_{\mathrm{mia}}$~\cite{liu2021federaser}. For \textit{class unlearning}, the requester removes one requester-exclusive class, and we evaluate the Fr\'echet Inception Distance $A_{\mathrm{rec}}$ between real and reconstructed images~\cite{hitaj2017deep} relative to \textit{Retrain}. Full results are reported in the appendix.

\noindent\textbf{Federated setup.} Unless otherwise stated, we use one server and $N=10$ clients~\cite{WangZTY25}, training ResNet-18 on CIFAR-10 and a five-layer CNN on FEMNIST under heterogeneous Dirichlet partitions ($x=0.5$)~\cite{JMLR:v24:22-0440}. We pre-train with FedAvg for 200 rounds (50\% participation, 2 local epochs, batch size 64, learning rate 0.01). For a request at round $t$, the requester uses its stored tuple $(w_i^{t'},p_i^{t'},t')$ from the preceding round ($t'=t-1$). \tool uses $\lambda=0.5$, $\alpha=0.05$, $\epsilon=1$, and $\eta_s=5\times10^{-6}$.

\noindent\textbf{Baselines.} We compare \tool against representative FU baselines. \textit{Retrain} serves as the oracle. We compare against \textit{recovery-based} methods: FedEraser~\cite{liu2021federaser}, FedRecovery~\cite{zhang2023fedrecovery}, FedAU~\cite{gu2024unlearning}, and FedU-U~\cite{WangZTY25}; and against \textit{direct-editing} methods: PGD~\cite{halimi2022federated} and NoT~\cite{khalil2025not}. These baselines cover the dominant design patterns and provide public implementations. 

\noindent\textbf{Metrics.}
Utility, efficacy, and efficiency are normalized to a common $[0,1]$ scale. \textbf{Utility}: $U \triangleq \min\{1, A_t / A_t^{\mathrm{Retrain}}\}$, where $A_t$ is test accuracy. \textbf{Efficacy} uses the request-specific residual probe: $Q^{\mathrm{bd}} \triangleq 1 - A_{\mathrm{bd}}/100\%$ for client unlearning, $Q^{\mathrm{mia}} \triangleq 1 - |A_{\mathrm{mia}}-50\%|/50\%$ for sample unlearning, and $Q^{\mathrm{rec}} \triangleq 1 - |A_{\mathrm{rec}} - A_{\mathrm{rec}}^{\mathrm{Retrain}}| / |A_{\mathrm{rec}}^{\mathrm{pre}} - A_{\mathrm{rec}}^{\mathrm{Retrain}}|$ (clipped to $[0,1]$) for class unlearning. \textbf{Efficiency} aggregates latency $R_T$, communication $R_C$, and persistent server-side storage $R_S$ into $R \triangleq 1/(1+\mathrm{Cost})$ with $\mathrm{Cost} = \bigl(\tfrac{R_T}{R_T^{\mathrm{Retrain}}} \cdot \tfrac{R_C}{R_C^{\mathrm{Retrain}}+\delta_C} \cdot (1+\tfrac{R_S}{R_{S_0}})\bigr)^{1/3}$, where $\delta_C=1\times10^{-8}$ GB and $R_{S_0}=1$ GB. The \textbf{Balanced Unlearning Score}, $\mathrm{BUS} \triangleq (U \cdot Q \cdot R)^{1/3}$, summarizes separately reported raw metrics; as a geometric mean, it is dominated by the weakest axis. We report \textit{Immediate} for the requester-local edit before recovery and \textit{Endpoint} for oracle-matched accounting after federated recovery. For \textit{Endpoint}, \tool, PGD, and NoT undergo the same federated recovery protocol until each reaches the corresponding \textit{Retrain} test accuracy; all clients with retained data participate and train only on those data, and the endpoint cost covers both editing and recovery.

\subsection{Comparison with FU Baselines}
\label{sec:eva_performance}

\begin{table}[t]
	\centering
	\scriptsize
    \renewcommand{\arraystretch}{0.8}
	\setlength{\tabcolsep}{1mm}
	\resizebox{\columnwidth}{!}{
		\begin{threeparttable}
			\begin{tabular}{lccccccccc}
				\hline
				\multirow{3}{*}{Method}
				& \multicolumn{3}{c}{Client Unlearning}
				& \multicolumn{3}{c}{Sample Unlearning}
				& \multicolumn{3}{c}{Class Unlearning} \\
				\cline{2-4}
				\cline{5-7}
				\cline{8-10}
				& \makecell{$R_T$\\(s)}
				& \makecell{$R_C$\\(GB)}
				& \makecell{$R_S$\\(GB)}
				& \makecell{$R_T$\\(s)}
				& \makecell{$R_C$\\(GB)}
				& \makecell{$R_S$\\(GB)}
				& \makecell{$R_T$\\(s)}
				& \makecell{$R_C$\\(GB)}
				& \makecell{$R_S$\\(GB)} \\
				\hline
				
				FedEraser
				& 4,176 & 11.47 & 9.38
				& 6,869 & 12.51 & 10.42
				& 6,357 & 12.51 & 10.42 \\
				
				FedRecovery
				& 29,741 & 0 & 41.7
				& -- & -- & --
				& -- & -- & -- \\
				
				FedAU
				& 22,469 & 10.42 & 0
				& 24,370 & 10.42 & 0
				& 22,096 & 10.42 & 0 \\
				
				FedU-U
				& -- & -- & --
				& 6,508 & 8.34 & 0
				& 5,944 & 8.34 & 0 \\
				
				\rowcolor[gray]{0.9}
				\tool
				& 440.81 & 0.12 & 0
				& 445.05 & 0.12 & 0
				& 238.44 & 0.08 & 0 \\
				
				\hline
			\end{tabular}
			\begin{tablenotes}
				\footnotesize
				\item[-] ``--'' indicates the baseline method does not support the corresponding request type.
				\item[$\dagger$] The same notation and symbol definitions apply to Table~\ref{tab:large_scale_imagenet}.
			\end{tablenotes}
		\end{threeparttable}
	}
    \caption{Endpoint resource comparison with recovery-based baselines on ResNet-18/CIFAR-10.}
    \label{tab:deployment_facing_sys}
\end{table}

\begin{table}[t]
	\centering
	\scriptsize
    \renewcommand{\arraystretch}{0.8}
    \setlength{\tabcolsep}{1mm}
	\resizebox{\columnwidth}{!}{
		\begin{threeparttable}
			\begin{tabular}{llccccc}
				\hline
				\multirow{2}{*}{Request}
				& \multirow{2}{*}{Method}
				& Utility $\uparrow$
				& \makecell{Efficacy}
				& \multicolumn{2}{c}{Efficiency Cost $\downarrow$}
				& Trade-off $\uparrow$ \\
				\cline{3-3}
				\cline{4-4}
				\cline{5-6}
				\cline{7-7}
				& 
				& $A_t (\%)$
				& Probe
				& \makecell{$R_T$ (s)}
				& \makecell{$R_C$ (GB)}
				& $\mathrm{BUS}$ \\
				\hline
				
				\multicolumn{7}{c}{\textbf{Scenario: ResNet-18@CIFAR-10}} \\
				\hline
				
				\multirow{4}{*}{\makecell{Client}}
				& \textit{Retrain}
				& \multirow{4}{*}{87.9}
				& \textbf{9.4}  & 16,328 & 50.04 & 0.768 \\
				& PGD
				&       & 10.1 & 1,397  & 0.44  & 0.938 \\
				& NoT
				&       & 12.0 & 740.73 & 0.24  & 0.940 \\
				& \cellcolor[gray]{0.9}\textbf{\tool}
				& \cellcolor[gray]{0.9}      & \cellcolor[gray]{0.9}10.1 & \cellcolor[gray]{0.9}\textbf{440.81} & \cellcolor[gray]{0.9}\textbf{0.12} & \cellcolor[gray]{0.9}\textbf{0.953} \\
				\hline
				
				\multirow{4}{*}{\makecell{Sample}}
				& \textit{Retrain}
				& \multirow{4}{*}{88.0}
				& \textbf{51.6} & 19,562 & 50.04 & 0.785 \\
				& PGD
				&       & 52.7 & 1,145  & 0.32  & 0.959 \\
				& NoT
				&       & 53.6 & 614.58 & 0.20  & 0.960 \\
				& \cellcolor[gray]{0.9}\textbf{\tool}
				& \cellcolor[gray]{0.9}      & \cellcolor[gray]{0.9}52.4 & \cellcolor[gray]{0.9}\textbf{445.05} & \cellcolor[gray]{0.9}\textbf{0.12} & \cellcolor[gray]{0.9}\textbf{0.972} \\
				\hline
				
				\multirow{4}{*}{\makecell{Class}}
				& \textit{Retrain}
				& \multirow{4}{*}{78.5}
				& \textbf{125.7} & 13,301 & 50.04 & 0.794 \\
				& PGD
				&       & 113.2 & 902.21 & 0.28 & 0.927 \\
				& NoT
				&       & 115.9 & 1,127 & 0.60 & 0.930 \\
				& \cellcolor[gray]{0.9}\textbf{\tool}
				& \cellcolor[gray]{0.9}      & \cellcolor[gray]{0.9}115.1 & \cellcolor[gray]{0.9}\textbf{238.44} & \cellcolor[gray]{0.9}\textbf{0.08} & \cellcolor[gray]{0.9}\textbf{0.947} \\
				\hline
				
				\multicolumn{7}{c}{\textbf{Scenario: CNN@FEMNIST}} \\
				\hline
				
				\multirow{4}{*}{\makecell{Client}}
				& \textit{Retrain}
				& \multirow{4}{*}{75.6}
				& \textbf{4.4}  & 60,579 & 2.54  & 0.782 \\
				& PGD
				&       & 10.2 & 1,793  & 0.014 & 0.948 \\
				& NoT
				&       & 10.0 & 2,681  & 0.028 & 0.941 \\
				& \cellcolor[gray]{0.9}\textbf{\tool}
				& \cellcolor[gray]{0.9}      & \cellcolor[gray]{0.9}10.1 & \cellcolor[gray]{0.9}\textbf{927.26} & \cellcolor[gray]{0.9}\textbf{0.008} & \cellcolor[gray]{0.9}\textbf{0.954} \\
				\hline
				
				\multirow{4}{*}{\makecell{Sample}}
				& \textit{Retrain}
				& \multirow{4}{*}{75.4}
				& 50.7 & 63,622 & 2.54  & 0.790 \\
				& PGD
				&       & 52.1 & 1,863  & 0.012 & 0.969 \\
				& NoT
				&       & 50.8 & 2,349  & 0.026 & 0.972 \\
				& \cellcolor[gray]{0.9}\textbf{\tool}
				& \cellcolor[gray]{0.9}     & \cellcolor[gray]{0.9}\textbf{50.5} & \cellcolor[gray]{0.9}\textbf{964.07} & \cellcolor[gray]{0.9}\textbf{0.008} & \cellcolor[gray]{0.9}\textbf{0.985} \\
				\hline
				
				\multirow{4}{*}{\makecell{Class}}
				& \textit{Retrain}
				& \multirow{4}{*}{73.4}
				& \textbf{85.4} & 60,689 & 2.54 & 0.794 \\
				& PGD
				&       & 78.6 & 1,917 & 0.026 & 0.927 \\
				& NoT
				&       & 81.2 & 2,209 & 0.028 & 0.946 \\
				& \cellcolor[gray]{0.9}\textbf{\tool}
				& \cellcolor[gray]{0.9}     & \cellcolor[gray]{0.9}83.9 & \cellcolor[gray]{0.9}\textbf{1,452} & \cellcolor[gray]{0.9}\textbf{0.010} & \cellcolor[gray]{0.9}\textbf{0.974} \\
				\hline
			\end{tabular}
			\begin{tablenotes}
				\item[*] Client unlearning: backdoor success rate $A_{\mathrm{bd}}$ (\%, lower is better). Sample unlearning: membership-inference accuracy $A_{\mathrm{mia}}$ (\%, closer to 50\% is better). Class unlearning: FID $A_{\mathrm{rec}}$ (closer to the \textit{Retrain} is better).
				\item[*] The same notation applies to Tables~\ref{tab:large_scale_imagenet}-\ref{tab:ablation}.
			\end{tablenotes}
		\end{threeparttable}
	}
    \caption{Endpoint comparison between \tool and direct-editing federated unlearning baselines under different requests. All methods are evaluated after recovering to the same retained utility as Retrain. Because all direct-editing methods require no persistent unlearning-specific server history or cache, $R_S=0$ is omitted. Best scores are in bold.}
    \label{tab:main_table}
\end{table}

\noindent\textbf{Comparison with recovery-based baselines.}
On CIFAR-10, recovery-based baselines take 4,176-29,741\,s and cache up to 41.7\,GB (Table~\ref{tab:deployment_facing_sys}). \tool substantially reduces operational burden since it edits in under 65\,s and reaches \textit{Endpoint} within 445.05\,s with zero persistent server storage. It cuts total runtime by 89-99\% and communicates roughly two orders of magnitude less than baselines with nonzero traffic. 

\noindent\textbf{Comparison with direct-editing baselines.} Table~\ref{tab:main_table} compares edit-plus-recovery pipelines at the same retained-utility target. \tool attains the best measured trade-off in all scenarios. On ResNet-18/CIFAR-10, \tool reaches \textit{Retrain}-level utility with matching efficacy ($A_{\mathrm{bd}}=10.1\%$, $A_{\mathrm{mia}}=52.4\%$) while cutting runtime by 68.4\%/61.1\% over PGD and 40.5\%/27.6\% over NoT on client/sample requests; for class unlearning it completes in 238.44 s, 73.6\% and 78.8\% faster than PGD and NoT. The same pattern holds on FEMNIST, where \tool is consistently the fastest and achieves the highest BUS.

\subsection{Robustness and Sensitivity}
\label{sec:exp_robustness}

\begin{table}[t]
	\centering
	\scriptsize
    \renewcommand{\arraystretch}{0.8}
	\setlength{\tabcolsep}{1mm}
	\resizebox{0.95\columnwidth}{!}{
		\begin{threeparttable}
			\begin{tabular}{llcccc}
				\hline
				Variation
				& Setting
				& \makecell{Utility\\$A_t\ (\%) \uparrow$}
				& \makecell{Efficacy\\$A_{\mathrm{bd}}\ (\%) \downarrow$}
				& \makecell{Efficiency\\$R_T\ \text{(s)} \downarrow$}
				& \makecell{Trade-off\\$\mathrm{BUS} \uparrow$} \\
				\hline
				
				\multirow{2}{*}{Model}
				& ResNet-34  
				& 56.17 & 14.1 & 88.33  & 0.802 \\
				& ResNet-101 
				& 58.36 & 14.8 & 189.26 & 0.809 \\
				\hline
				
				\multirow{3}{*}{Federation}
				& $N=20$  
				& 58.93 & 14.7 & 58.58 & 0.831 \\
				& $N=50$  
				& 60.27 & 14.3 & 62.21 & 0.843 \\
				& $N=100$ 
				& 54.96 & 15.8 & 60.58 & 0.817 \\
				\hline
				
				\multirow{3}{*}{Distribution}
				& $x=0.01$ 
				& 32.88 & 10.6 & 60.07 & 0.776 \\
				& $x=0.05$ 
				& 39.67 & 11.9 & 64.21 & 0.792 \\
				& IID      
				& 68.98 & 18.2 & 64.76 & 0.856 \\
				\hline
				
				\multirow{2}{*}{Concurrent}
				& S1 
				& 55.53 & 15.3 & 132.69 & 0.820 \\
				& S2 
				& 56.29 & 12.6 & 120.64 & 0.823 \\
				\hline
			\end{tabular}
			\begin{tablenotes}
				\footnotesize
				\item[-] $x$ is the Dirichlet parameter for the Non-IID data partition. A smaller $x$ indicates higher heterogeneity.
				\item[-] S1: concurrent client unlearning by another client; S2: concurrent revocation of 30\% of local data by another client.
			\end{tablenotes}
		\end{threeparttable}
	}
    \caption{Robustness analysis of \tool for client unlearning under different model complexity, federation size, data heterogeneity, and concurrent requests. All measurements are taken immediately after unlearning to isolate the effect.}
    \label{tab:scalability}
\end{table}

\noindent\textbf{Robustness.} Table~\ref{tab:scalability} summarizes robustness under deployment variations. \textit{Model capacity}: scaling from ResNet-34 to ResNet-101 roughly doubles runtime while utility and efficacy remain stable. \textit{Federation size}: from $N=20$ to $N=100$, runtime varies within 6.3\% because the edit runs entirely at the requester. \textit{Data heterogeneity}: moving from IID to strongly Non-IID partitions mainly reduces retained utility due to data heterogeneity, while \tool maintains unlearning capability. \textit{Concurrent requests}: two simultaneous requests raise runtime by roughly 2$\times$ while efficacy stays stable, confirming suitability for dynamic environments.

\begin{figure}[!tbp]
	\centering
	\subfloat{\includegraphics[width=0.4\linewidth]{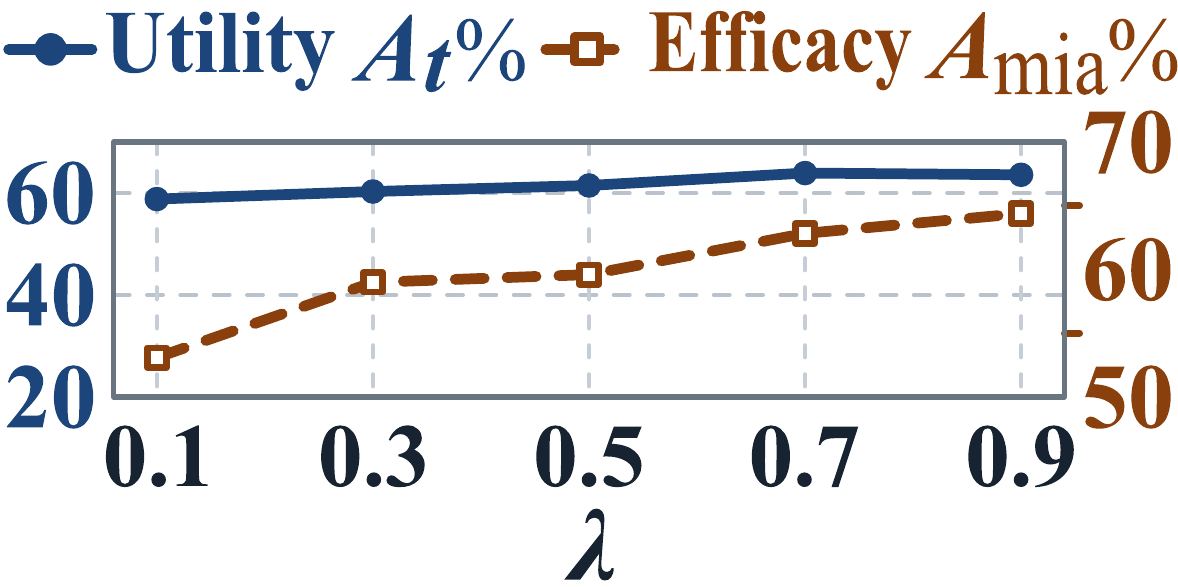}}
	\hspace{5mm}
	\subfloat{\includegraphics[width=0.4\linewidth]{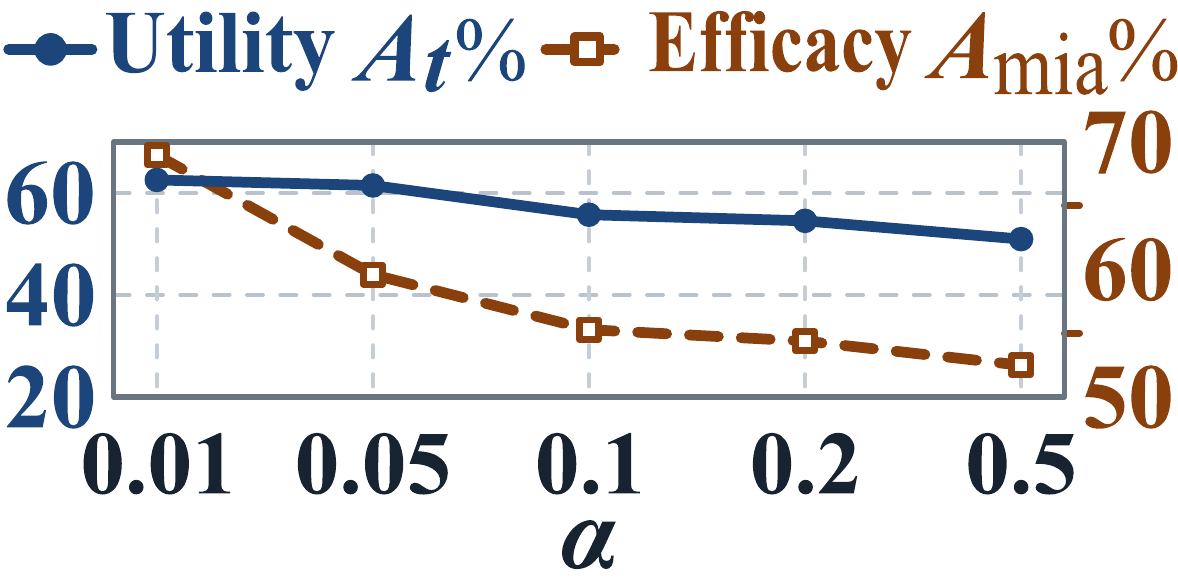}}
	\hspace{2mm}
	\subfloat{\includegraphics[width=0.4\linewidth]{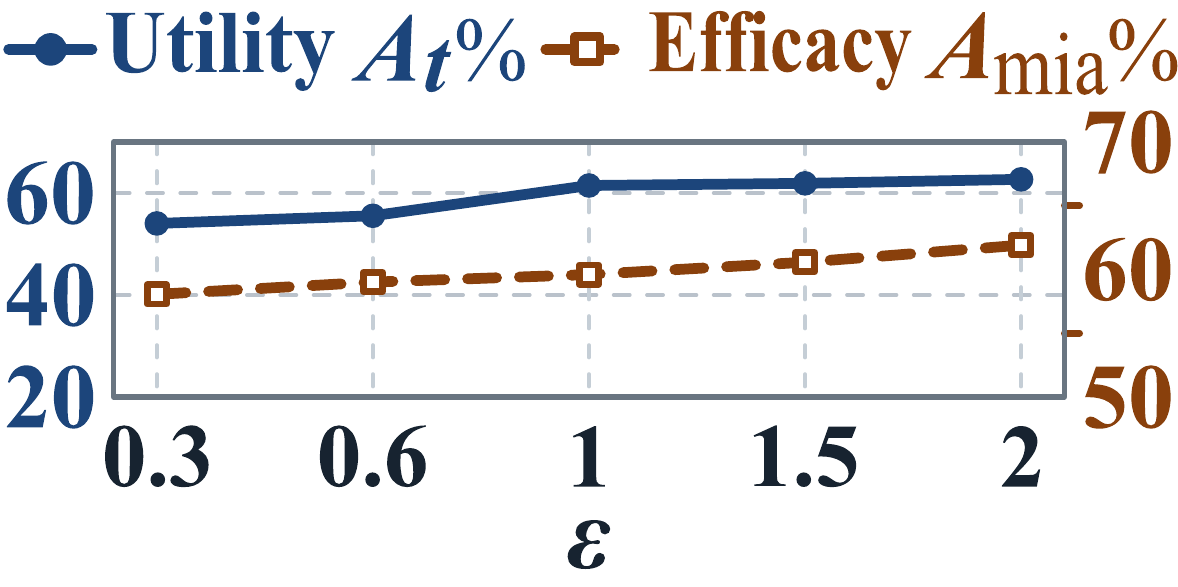}}
	\hspace{5mm}
	\subfloat{\includegraphics[width=0.4\linewidth]{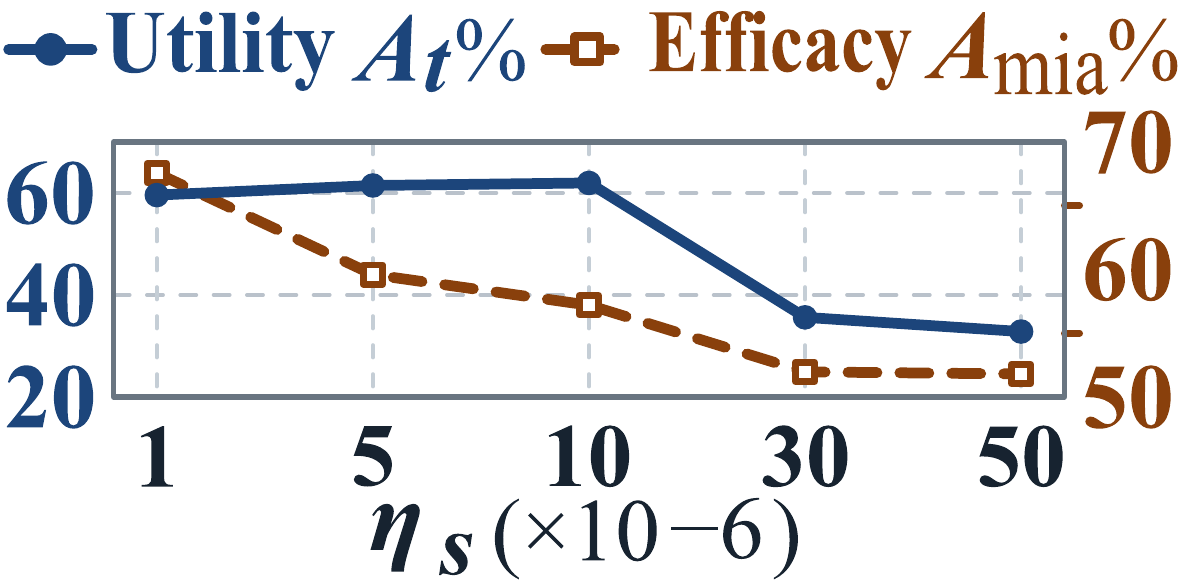}}
	\caption{Sensitivity of \tool to its key hyperparameters: $\lambda$ (difficulty-score balancing), $\alpha$ (pruning rate), $\epsilon$ (suppression balance), and $\eta_s$ (suppression rate). Results are reported on CIFAR-10 with a sample unlearning request.}
	\label{fig:case_study_parameter}
\end{figure}

\noindent\textbf{Hyperparameter sensitivity.} Varying each of $\lambda$, $\alpha$, $\epsilon$, and $\eta_s$ around its default on CIFAR-10 sample unlearning shows a stable trade-off under moderate perturbation (Fig.~\ref{fig:case_study_parameter}). The suppression rate $\eta_s$ is the most sensitive, trading residual signal against utility; $\epsilon$ is the least sensitive. The default configuration is a reliable operating point without tuning throughout all reported experiments.

\begin{table}[t]
	\centering
	\scriptsize
    \renewcommand{\arraystretch}{0.8}
	\setlength{\tabcolsep}{1mm}
	\resizebox{0.95\columnwidth}{!}{
		\begin{threeparttable}
			\begin{tabular}{lcccccc}
				\hline
				\multirow{2}{*}{Method} 
				& Utility 
				& Efficacy 
				& \multicolumn{3}{c}{Efficiency} 
				& Trade-off \\
				\cline{4-6}
				& $A_t\ (\%)\uparrow$ 
				& \makecell{$A_{\mathrm{bd}}$ \\ $ (\%)\downarrow$} 
				& \makecell{$R_T$ \\ $\text{(s)}\downarrow$} 
				& \makecell{$R_C$ \\ $ \text{(GB)}\downarrow$}
				& \makecell{$R_S$ \\ $ \text{(GB)}\downarrow$}
				& $BUS\ \uparrow$ \\
				\hline
				
				\textit{Retrain}   
				& 65.4 & 0.11 & 294,552 & 1,518 & 0 & 0.793 \\
				\hline
				
				FedEraser   
				& 51.5 & 0.12 & 96,427 & 379.5 & 345.0 & 0.579 \\
				FedRecovery   
				& 12.4 & 77.9 & 25,111 & \textbf{0} & 1,380 & 0.347 \\
				FedAU   
				& 24.0 & 91.6 & 432,338 & 866.7 & \textbf{0} & 0.251 \\
				
				PGD 
				& 65.4 & 0.17 & 260,906 & 54.75 & \textbf{0} & 0.911 \\
				NoT  
				& 65.4 & 5.86 & 173,662 & 36.00 & \textbf{0} & 0.912 \\
				\rowcolor[gray]{0.9}
				\textbf{\tool}   
				& 65.4 & \textbf{0.10} & \textbf{21,153} & 5.50 & \textbf{0} & \textbf{0.979} \\
				\hline
			\end{tabular}
		\end{threeparttable}
	}
    \caption{Endpoint evaluation on ImageNet-1K with 100 clients and ResNet-152; direct-editing methods are fine-tuned to Retrain-level utility before comparison.}
    \label{tab:large_scale_imagenet}
\end{table}

\subsection{Large-scale Evaluation}
We further evaluate client unlearning on ImageNet-1K~\cite{russakovsky2015imagenet} with ResNet-152 and 100 clients under a heterogeneous Dirichlet partition ($x=0.5$), testing whether \tool remains practical under large model capacity and high communication cost (Table~\ref{tab:large_scale_imagenet}). After fine-tuning to \textit{Retrain}-level utility, \tool reaches 65.4\% utility and reduces the residual signal to 0.10\%, cutting PGD/NoT latency by 91.9/87.8\% and communication by 90.0/84.7\%. NoT retains a 5.86\% residual signal, whereas PGD requires 260,906\,s against NAFU's 21,153\,s. Recovery-based methods are impractical here: retraining takes 81.8 hours, FedAU takes 120.1 hours at 24.0\% utility, and FedRecovery and FedEraser demand 1,380 GB and 345 GB of persistent cache.

\begin{table}[tbp]
	\centering
	\scriptsize
    \renewcommand{\arraystretch}{0.8}
    \setlength{\tabcolsep}{1mm}
	\resizebox{\columnwidth}{!}{
		\begin{threeparttable}
			\begin{tabular}{llcccc}
				\hline
				Unlearning
				& \multirow{2}{*}{Method} 
				& Utility 
				& Efficacy 
				& Efficiency 
				& Trade-off \\
				\cline{3-6}
				Request& 
				& $A_t(\%) \uparrow$ 
				& Probe 
				& $R_T$ (s) $\downarrow$ 
				& $BUS \uparrow$ \\
				\hline
				
				\multirow{6}{*}{Client}
				& \textbf{\tool}      & 61.5 & 14.5  & 64.57 & \textbf{0.839} \\
				\cline{2-6}
				& w/o DC              & 59.0 & 85.4  & 60.37 & 0.459 \\
				& w/o AS              & 53.9 & 14.1  & 62.73 & 0.804 \\
                & w/ fixed $\mathit{diff}$ & 53.9 & 12.4 & 49.97 & 0.809 \\
				& w/o $M_-$           & 61.4 & 14.8  & 63.33 & 0.835 \\
				& w/o $\mathcal L^{(l)}$       & 58.1 & 12.8  & 45.02 & 0.829 \\
				\hline
				
				\multirow{6}{*}{Sample}
				& \textbf{\tool}      & 57.1 & 59.6  & 52.83 & \textbf{0.803} \\
				\cline{2-6}
				& w/o DC              & 57.2 & 82.7  & 52.68 & 0.606 \\
				& w/o AS              & 53.9 & 58.3  & 50.81 & 0.796 \\
                & w/ fixed $\mathit{diff}$ & 59.5 & 65.2 & 42.28 & 0.775 \\
				& w/o $M_-$           & 42.8 & 56.1  & 57.44 & 0.750 \\
				& w/o $\mathcal L^{(l)}$       & 52.8 & 63.2  & 39.03 & 0.758 \\
				\hline
				
				\multirow{6}{*}{Class}
				& \textbf{\tool}      & 53.6 & 147.4 & 58.21 & \textbf{0.795} \\
				\cline{2-6}
				& w/o DC              & 53.0 & 68.58 & 54.87 & 0.605 \\
				& w/o AS              & 48.3 & 145.2 & 50.44 & 0.777 \\
                & w/ fixed $\mathit{diff}$ & 45.4 & 142.7 & 41.72 & 0.771 \\
				& w/o $M_-$           & 40.1 & 119.3 & 48.05 & 0.775 \\
				& w/o $\mathcal L^{(l)}$       & 42.7 & 98.73 & 36.67 & 0.717 \\
				\hline
				\multicolumn{3}{l}{\textbf{Calibration (50\% sample removal)}}
				& Request 1 & Request 2 & Request 3 \\
				\multicolumn{3}{l}{Adaptive $\mathit{diff}$}
				& 0.58 & 0.82 & 0.53 \\
				\multicolumn{3}{l}{BUS-maximizing grid strength}
				& 0.60 & 0.80 & 0.50 \\
				\hline
			\end{tabular}
		\end{threeparttable}
	}
    \caption{Ablation results on CIFAR-10, where ``w/ fixed $\mathit{diff}$'' sets $\mathit{diff}{=}0.8$. All measurements are taken immediately after unlearning to isolate each component's effect.}
    \label{tab:ablation}
\end{table}

\subsection{Ablation Studies}
\label{sec:exp_ablation}

Table~\ref{tab:ablation} ablates each component on CIFAR-10. \textbf{Difficulty estimation:} Without DC, the edit no longer scales up for entangled requests and efficacy collapses ($A_{\mathrm{bd}}$: 14.5\%$\to$85.4\%; $A_{\mathrm{mia}}$: 59.6\%$\to$82.7\%); when setting $\mathrm{AS}=0$, \tool no longer reduces the additional budget under high latest-update directional leverage, costing 3.2-7.6\% utility with marginal efficacy gain, supporting its role as a recent-update leverage signal that limits over-editing. \textbf{Selectivity:} removing $M_-$ harms utility only where forget and retain features overlap (sample: 57.1\%$\to$42.8\%; class: 53.6\%$\to$40.1\%), leaving client unlearning untouched. \textbf{Repair:} Removing $\mathcal{L}^{(l)}$ cuts runtime by about 26--37\%. It raises $A_{\mathrm{mia}}$ from 59.6\% to 63.2\% in sample unlearning and moves class-unlearning FID farther from the \textit{Retrain} reference.
\noindent\textbf{Difficulty calibration.} We assess $\mathit{diff}$ against the grid strength that maximizes immediate BUS, an empirical reference for the difficulty in Eq.~\eqref{eq:target_difficulty}, which has no closed form. Adaptive editing yields a higher BUS than the best shared strength ($\mathit{diff}=0.8$) for each request type. With the model and requester fixed, $\mathit{diff}$ and the grid optima rank the three 50\% sample deletions in the same order and differ by at most 0.03 at the reported precision (Table~\ref{tab:ablation}). Thus, \tool adapts the edit budget to which records are removed, even at a fixed deletion rate.

%% file: input/sum.tex
\section{Conclusion}
\label{sec:conclusion}
This paper presented \tool, whose requester-local immediate edit requires no unlearning-specific server history, cache, or non-requester participation. It combines a difficulty score from two local signals with retain-aware pruning and selective feature suppression to limit non-target activation drift. Extensive evaluations on CIFAR-10, FEMNIST, and ImageNet-1K with up to 100 clients demonstrate that \tool achieves a superior utility-efficacy-efficiency trade-off compared to evaluated baselines, while scaling robustly across varying model capacities, federation sizes, data heterogeneity, and concurrent requests. A limitation of \tool is that current operators cover convolutional and linear layers; extensions to other architectures remain future work.

%% file: input/appendix.tex
\appendix
\renewcommand{\thesection}{\Alph{section}}
\setcounter{section}{0}

$$\textbf{\LARGE Technical Appendix}$$
\section{Main Notation}
\label{app:notation}

\begin{table*}[!t]
    \centering
    \footnotesize
    \setlength{\tabcolsep}{1mm}
    \resizebox{2.0\columnwidth}{!}{
    \begin{tabularx}{\textwidth}{
        >{\raggedright\arraybackslash}p{0.17\textwidth}
        >{\raggedright\arraybackslash}X
        >{\raggedright\arraybackslash}p{0.17\textwidth}
        >{\raggedright\arraybackslash}X}
        \toprule
        \textbf{Notation} & \textbf{Meaning}
        & \textbf{Notation} & \textbf{Meaning} \\
        \midrule

        $N,\mathcal C_i,\mathcal D_i$
        & Number of clients, client $i$, and its local dataset.
        & $\mathcal S_t,w_g^t,w_i^t,p_i^t$
        & Participating clients, deployed global model, uploaded local model, and aggregation weight in round $t$. \\ \hline

        $t',w_i^{t'},p_i^{t'}$
        & Latest requester participation round, stored local upload, and its aggregation weight.
        & $\widehat w_{g,-i}^{t,t'}$
        & Aggregation-weighted latest-update removal probe anchored at $w_g^t$. \\ \hline

        $\mathcal D_i^u,\mathcal D_i^r$
        & Forget and retain subsets of requester $\mathcal C_i$.
        & $w_i^u,w_r,\Delta_i^u$
        & Requester-side unlearned model, \textit{Retrain} oracle, and uploaded delta $\Delta_i^u=w_i^u-w_g^t$. \\  \hline

        $d_{\mathcal U}^{\star},\mathit{diff}$
        & Operator-relative target difficulty and the difficulty coefficient computed by NAFU.
        & $\mathrm{DC},\mathrm{AS}$
        & Forget-retain representation interference and the current latest-update directional sensitivity. \\ \hline

        $\mathbb P_u,\mathbb P_r,d_{\mathrm{TV}}$
        & Forget/retain feature distributions and their total-variation distance.
        & $\lambda,\alpha,\rho_l$
        & Difficulty mixing coefficient, base pruning coefficient, and layer-wise selection ratio $\rho_l=\min\{1,\alpha\cdot\mathit{diff}\}$. \\ \hline

        $M_+^{(l)},M_-^{(l)},M'^{(l)},M_s^{(l)}$
        & Forget/retain frequency masks and the resulting feature- and weight-space scaling masks.
        & $\Theta_g^{(l)},\Theta_m^{(l)},\Theta_u^{(l)}$
        & Layer parameters before editing, after mask modulation, and after one-step refinement. \\ \hline

        $\overline{\mathcal L}^{(l)},\bar g^{(l)},\eta_s$
        & Sample-averaged layer-local loss, accumulated subgradient, and one-step SGD rate.
        & $K_l,\mathcal E_l(K_l),B_{\mathrm{edit}}$
        & Layer edit budget, reachable parameter energy, and the resulting edit-radius upper bound. \\ \hline

        $F,\beta,\nu,n_u,\varepsilon_{\mathrm{stab}}$
        & Evaluation objective, smoothness and stationarity constants, number of removed samples, and FedAvg stability parameter.
        & $R_T,R_C,R_S$, $U,Q,R,\mathrm{BUS}$
        & Latency, communication, server cache, normalized utility/efficacy/efficiency, and their balanced score. \\

        \bottomrule
    \end{tabularx}}
    \caption{Main notation used throughout the paper.
    Symbols introduced only for a local derivation are defined
    in place.}
    \label{tab:notation}
\end{table*}

Table~\ref{tab:notation} summarizes the notation reused across the problem formulation, \tool design, theoretical analysis, and evaluation. Symbols specific to an individual derivation are defined locally at first use. Unless otherwise specified, $i$ indexes clients, $t$ indexes FL rounds, and $l$ indexes editable layers. 

\section{Algorithm and Complexity Analysis}

Algorithm~\ref{alg:nafu_overview} summarizes the unlearning protocol of \tool. When $q$ requests are computed concurrently against the same deployed snapshot, the server applies each authenticated delta upon arrival, so that after all $q$ arrivals $w^{t,+}_{g}\leftarrow w^{t}_{g}+\sum_{k=1}^{q}\Delta^{u}_{k}$; the final deployed model is independent of arrival order, which determines only the transient models served between consecutive refreshes. This server-side step performs only a deterministic model refresh and does not require non-requesting clients or historical states.

\subsection{Class Unlearning Across Clients}
\label{app:cross-client-class}

\noindent When a target class $c$ is distributed across clients, \tool combines one local sample-unlearning request from each holder. Let $\mathcal I_c$ index all clients with training records of class $c$. Every holder $i\in\mathcal I_c$ sets $\mathcal D_i^u$ to its records of class $c$ and $\mathcal D_i^r$ to its remaining records. All holders start from the same global snapshot $w_g^t$. Each runs Algorithm~\ref{alg:nafu_overview} with its local sets and stored upload state to select its edit budget, attenuate units selected more often on the forget set than on the retain set, and refine the edited model $w_i^u$. The holder then sends the server the delta $\Delta_i^u=w_i^u-w_g^t$. The server merges the deltas using the concurrent update rule
\begin{equation}
w_g^{t,+}=w_g^t+\sum_{i\in\mathcal I_c}\Delta_i^u.
\end{equation}
The union of the local forget sets covers all training records of the target class. If recovery is used, it starts from the merged model and trains on the remaining data.

\noindent For clarity, all class-unlearning experiments in the main text follow FedAU~\cite{gu2024unlearning}, assigning all training records of the target class to one client before federated training.

\subsection{Time Complexity Analysis}
\label{app:time_complex}
We provide a computation-cost accounting for \tool and \textit{Retrain} in terms of the number of mini-batch forward and backward passes. Let $f(d_{\mathrm{model}})$ denote the cost of one mini-batch forward pass for a fixed model architecture. Following standard reverse-mode automatic differentiation analysis~\cite{griewank2008evaluating}, the cost of one backward pass is within a constant factor of the forward pass. We use the conservative upper bound $5f(d_{\mathrm{model}})$ for one backward pass. Thus, one gradient-based training step that consists of one forward pass and one backward pass costs at most $6f(d_{\mathrm{model}})$.  Building upon this theoretical foundation, we derive the following theorem.

\begin{theorem}
    Define $TB_i^u = \lceil\frac{|\mathcal{D}_i^u|}{BS} \rceil$ and $TB_i^r = \lceil\frac{|\mathcal{D}_i^r|}{BS} \rceil$ as the total batches of the unlearning dataset and remaining dataset for the unlearning request raised by client $\mathcal{C}_i$, respectively, where $BS$ denotes batch size and $\lceil\cdot \rceil$ denotes rounding up. Let $TB_j = \lceil\frac{|\mathcal{D}_j|}{BS} \rceil$ denote the total batches of each client $\mathcal{C}_j$ involved in retraining. The time complexity for completing unlearning via $T$ rounds of retraining is $\mathcal{O}(\sum_{t=1}^T\sum_{j\in\mathcal{S}_t^{\mathrm{rt}}}f(d_{\mathrm{model}})E\cdot TB_j)$ with $\mathcal{S}_t^{\mathrm{rt}}$ denoting the index set of the activated clients in round $t$ and $E$ denoting the local epoch. Meanwhile, the time complexity for completing unlearning via \tool is $\mathcal{O}(f(d_{\mathrm{model}})TB_i^u+f(d_{\mathrm{model}})TB_i^r)$.
    \label{thm:time_complexity}
\end{theorem}

\noindent\textbf{Proof.} For \textit{Retrain}, during each global retraining round, every activated client performs one forward pass and one backward pass over its local dataset per local epoch, resulting in a time complexity of $f(d_{\mathrm{model}}) + 5f(d_{\mathrm{model}}) = 6f(d_{\mathrm{model}})TB_j$ per client per epoch. Consequently, the time complexity per global round is $\mathcal{O}(\sum_{j\in\mathcal{S}_t^{\mathrm{rt}}}6f(d_{\mathrm{model}})E\cdot TB_j)$. Multiplying this by the total number of retraining rounds $T$ yields the final time complexity as $\mathcal{O}(\sum_{t=1}^T\sum_{j\in\mathcal{S}_t^{\mathrm{rt}}}f(d_{\mathrm{model}})E\cdot TB_j)$.

\label{app:algorithm}
\begin{algorithm}[!t]
	\caption{\tool's direct-editing unlearning and server refresh}
	\label{alg:nafu_overview}
	\small
	\KwIn{Deployed global model $w_g^t$; requesting client $\mathcal{C}_i$; target subset $\mathcal{D}_i^u$; retained subset $\mathcal{D}_i^r=\mathcal{D}_i\setminus \mathcal{D}_i^u$; requester-local state $(w_i^{t'},p_i^{t'},t')$, where $t' < t$.}
	\KwOut{Requester-side unlearned model $w_i^u$ and uploaded delta $\Delta_i^u$; server-side deployed model updated to $w_g^{t,+}$}
	
	\tcp{\textbf{Client side}}
	\tcp{\moddifA: unlearning difficulty assessment}
	Compute dataset-complexity score $\mathrm{DC}$ from $\mathcal{D}_i^u$, $\mathcal{D}_i^r$, and $w_g^t$\;
	Compute the latest-update removal probe $\widehat w_{g,-i}^{t,t'}$ and attribution-sensitivity score $\mathrm{AS}$ from the requester-local state and $\mathcal{D}_i^u$\;
	$\mathit{diff} \leftarrow \lambda(1-\mathrm{AS})+(1-\lambda)\mathrm{DC}$\;
	$w_i^{(0)} \leftarrow w_g^t$\;
	Retain a frozen reference copy $\{\Theta_g^{(l)}\}_{l\in\mathcal J}$ from $w_g^t$\;
	\tcp{\modclpA: neuron-based adaptive pruning}
	\For{each editable layer $l$ in $w_i^{(0)}$}{
		Compute forget-side activation mask $M_+^{(l)}$ on $\mathcal{D}_i^u$\;
		Compute retain-side activation mask $M_-^{(l)}$ on $\mathcal{D}_i^r$\;
		$M'^{(l)} \leftarrow 1-\mathrm{ReLU}\!\left(M_+^{(l)}-M_-^{(l)}\right)$\;
		Construct the layer-wise weight scaling mask $M_s^{(l)}$ from $M'^{(l)}$\;
		Apply weight modulation to layer $l$ using $M_s^{(l)}$\;
	}
	Obtain the pruned intermediate model $w_m$\;
	
	\tcp{\modsupA: selective feature suppression}
     Initialize $\bar g^{(l)}\leftarrow0$  for all $l\in\mathcal J$\;
     \For{each mini-batch $\mathcal B_b\subset\mathcal D_i^u$}{
        Run $w_m$ once and cache detached layer inputs $\{X_b^{(l)}\}_{l\in\mathcal J}$\;
        \For{each editable layer $l\in\mathcal J$}{
            Compute $Y_{g,b}^{(l)}=\mathcal A_l(\Theta_g^{(l)};X_b^{(l)})$\;
            Compute the local loss $\mathcal L_b^{(l)}$ using Eq.~\eqref{eq:suppression_loss}\;
            Accumulate its sample-weighted subgradient into $\bar g^{(l)}$\;
        }
     }
	\For{each editable layer $l\in\mathcal J$}{
        $\Theta_u^{(l)} \leftarrow \Theta_m^{(l)}-\eta_s\bar g^{(l)}$\;
    }
	\tcp{Upload only the differential update}
    Assemble $w_i^u$ by replacing the editable blocks of $w_m$ with $\{\Theta_u^{(l)}\}_{l\in\mathcal J}$\;
	$\Delta_i^u \leftarrow w_i^u-w_g^t$\;
	Upload $\Delta_i^u$ to the parameter server\;
	\tcp{\textbf{Server side}}
	\tcp{Server-side refresh for continued FL}
	Receive $\Delta_i^u$ from requester $\mathcal{C}_i$\;
	$w_g^{t,+} \leftarrow w_g^t+\Delta_i^u$\;
	Deploy $w_g^{t,+}$ as the refreshed global model for subsequent FL rounds\;
\end{algorithm}

For \tool: in \moddifA, calculating the DC score requires one forward pass each over the unlearning dataset and the remaining dataset, while calculating the Attribution Sensitivity (AS) requires one forward pass over the unlearning dataset. This collectively requires a time complexity of $\mathcal{O}(2f(d_{\mathrm{model}})TB_i^u+f(d_{\mathrm{model}})TB_i^r)$. The additional centroid and scalar-score computations are lower-order operations in our implementation, since distances are computed to set centroids rather than through all-pairs sample comparisons. In \modclpA, obtaining the positive mask matrix ($M_+$) involves one forward pass over the unlearning dataset, and obtaining the negative mask matrix ($M_-$) involves one forward pass over the remaining dataset, resulting in a time complexity of $\mathcal{O}(f(d_{\mathrm{model}})TB_i^u+f(d_{\mathrm{model}})TB_i^r)$. \modsupA performs one forward pass over the forget set and accumulates detached layer-local gradients. The summed cost of these local layer operations is within a constant factor of a standard backward pass, yielding $O(f(d_{\mathrm{model}})TB_i^u)$, totaling a complexity of $\mathcal{O}(6f(d_{\mathrm{model}})TB_i^u)$. To sum up, the time complexity of \tool is $\mathcal{O}(f(d_{\mathrm{model}})TB_i^u+f(d_{\mathrm{model}})TB_i^r)$.

Theorem~\ref{thm:time_complexity} demonstrates that compared with \textit{Retrain}, \tool removes the multiplicative dependence on the number of retraining rounds $T$, the local epoch count $E$, and the number of non-requesting clients activated during retraining. The analysis therefore supports \tool's lower computation cost under the stated implementation assumptions, while the empirical wall-clock results in Evaluation quantify the realized end-to-end latency.

\subsection{Space Complexity Analysis}
\label{app:space_complex}
We analyze the space cost of \tool and \textit{Retrain} under two complementary notions that are commonly used in FL systems: (i) \textit{persistent storage} required to host data and model states, and (ii) \textit{peak memory} during execution, which additionally includes intermediate activations and auxiliary variables allocated by the optimization routine. Throughout, let $d_{\mathrm{model}}$ denote the number of model parameters, and let $|\mathcal{D}_i|$ be the number of samples stored on client $\mathcal{C}_i$.

\noindent\textbf{Persistent storage (per client).}
For an unlearning request raised by client $\mathcal{C}_i$, \tool executes entirely on $\mathcal{C}_i$ and does not require other clients to load additional data or store extra states. Client $\mathcal{C}_i$ must store its local dataset (including the unlearning dataset $\mathcal{D}_i^u$ and the remaining set $\mathcal{D}_i^r$) and one copy of the model parameters. In addition, \tool maintains lightweight auxiliary statistics and binary masks for pruning/suppression. Let $s_{\mathrm{mask}}$ denote the total size of these auxiliary variables. In the worst case, if masks are maintained per-parameter, $s_{\mathrm{mask}}=\mathcal{O}(d_{\mathrm{model}})$. Therefore, the persistent storage on $\mathcal{C}_i$ satisfies
\begin{equation}
\begin{split}
    \mathrm{Space}_{\mathrm{\tool}}^{\mathrm{persist}}(i) & = \mathcal{O}\big(|\mathcal{D}_i| + d_{\mathrm{model}} + s_{\mathrm{mask}}\big) \\ & = \mathcal{O}\big(|\mathcal{D}_i| + d_{\mathrm{model}}\big).
\end{split}
\label{equ:space_persist_tool}
\end{equation}

For \textit{Retrain} under FedAvg, each participating client $\mathcal{C}_j$ stores its own local dataset $\mathcal{D}_j$ and a local model copy (plus optimizer states, if used). Hence, the per-client persistent storage is
\begin{equation}
\mathrm{Space}_{\mathrm{Retrain}}^{\mathrm{persist}}(j) = \mathcal{O}\big(|\mathcal{D}_j| + d_{\mathrm{model}}\big),
\label{equ:space_persist_retrain_client}
\end{equation}
and the server additionally stores the global model, i.e., $\mathcal{O}(d_{\mathrm{model}})$.

\noindent\textbf{System-wide resource footprint for serving an unlearning request.}
While the per-client asymptotic storage of FedAvg training and \tool are both dominated by local data and one model copy, their system-wide footprint for completing an unlearning request differs substantially. \tool requires only the requesting client $\mathcal{C}_i$ to allocate the auxiliary masks and statistics to execute the unlearning procedure; other clients do not incur any extra storage or state beyond normal FL operation. In contrast, retraining to satisfy an unlearning request typically requires a (potentially large) subset of retained clients to actively participate across multiple rounds, each maintaining its local data and model/optimizer states throughout those rounds. If $\mathcal{S}_t^{\mathrm{rt}}$ is the activated client set in retraining round $t$, the aggregate persistent footprint involved in the retraining process is upper-bounded by
\begin{equation}
\mathrm{Space}_{\mathrm{Retrain}}^{\mathrm{persist,agg}} = \mathcal O\left( \sum_{j\in\cup_{t=1}^{T}\mathcal S_t^{\mathrm{rt}}} \bigl(|\mathcal D_j|+d_{\mathrm{model}}\bigr)\right).
\label{equ:space_agg_retrain}
\end{equation}
where $T$ is the number of retraining rounds. This aggregate form reflects the total distributed footprint across participating clients during retraining. If reporting the unique model stored across the system, the aggregate across all retained clients is $\mathcal{O}(\sum_{j\neq i}|\mathcal{D}_j| + Nd_{\mathrm{model}})$ since datasets are decentralized. In either view, \tool activates only one client.

\noindent\textbf{Peak memory during execution.}
Peak memory additionally includes intermediate activations required by backpropagation and any temporary buffers. Let $s_{\mathrm{act}}(BS)$ denote the activation/gradient-buffer memory for a batch size $BS$, which depends on the architecture and input resolution. During \modsupA, \tool stores detached mini-batch activations and one accumulated gradient buffer for the editable parameter blocks, so its peak memory is
\begin{equation}
\begin{split}
    \mathrm{Space}_{\mathrm{\tool}}^{\mathrm{peak}}(i) &= \mathcal{O}\big(d_{\mathrm{model}} + s_{\mathrm{mask}} + s_{\mathrm{act}}(BS)\big)\\ & =\mathcal{O}\big(d_{\mathrm{model}} + s_{\mathrm{act}}(BS)\big).
\end{split}
\label{equ:space_peak_tool}
\end{equation}
Similarly, retraining clients performing local SGD also requires backpropagation, yielding
\begin{equation}
\mathrm{Space}_{\mathrm{Retrain}}^{\mathrm{peak}}(j) = \mathcal{O}\big(d_{\mathrm{model}} + s_{\mathrm{act}}(BS)\big).
\label{equ:space_peak_retrain}
\end{equation}

In summary, \tool does not improve the per-client asymptotic storage order relative to standard FL training, both are dominated by local data and one model copy, but it is lightweight in terms of system-wide footprint for handling an unlearning request: only the requesting client needs to allocate auxiliary masks/statistics and execute the procedure, while retraining requires coordinating many retained clients across multiple rounds, each maintaining training states throughout the process.

\section{Local Geometric Interpretation and Closed-Form Derivations}
\label{app:formal_derivations}

This section provides the detailed formal derivations referenced in the Design of \tool section.

\subsection{Feature-Overlap Lower Bound}

Let $\mathbb Q_u$ and $\mathbb Q_r$ denote the data distributions underlying the forget and retain sets. Their push-forward feature distributions are
\begin{equation}
\mathbb P_u=g(\cdot,w_g^t)_{\#}\mathbb Q_u, \qquad \mathbb P_r=g(\cdot,w_g^t)_{\#}\mathbb Q_r.
\end{equation}
On $(\mathcal H,\mathcal B(\mathcal H))$, define
\begin{equation}
d_{\mathrm{TV}}(\mathbb P_u,\mathbb P_r) \coloneqq \sup_{\Omega\in\mathcal B(\mathcal H)} |\mathbb P_u(\Omega)-\mathbb P_r(\Omega)|.
\end{equation}
If the two measures admit densities $\varrho_u,\varrho_r$ with respect to $\omega$, 
then
\begin{equation}
d_{\mathrm{TV}}(\mathbb P_u,\mathbb P_r) = \frac12\int_{\mathcal H} |\varrho_u(h)-\varrho_r(h)|\,d\omega(h).
\end{equation}

\noindent\textbf{Proposition 1 (Unavoidable retain collateral).}
For any measurable suppression functional $s_{\mathrm{sup}}:\mathcal{H}\rightarrow[0,1]$,
\begin{equation}
\left| \mathbb{E}_{\mathbb P_u}[s_{\mathrm{sup}}] - \mathbb{E}_{\mathbb P_r}[s_{\mathrm{sup}}] \right| \le d_{\mathrm{TV}}(\mathbb P_u,\mathbb P_r).
\label{eq:tv_expectation_bound}
\end{equation}
Consequently, if $\mathbb{E}_{\mathbb P_u}[s_{\mathrm{sup}}]\ge\tau_s$, then
\begin{equation}
\mathbb{E}_{\mathbb P_r}[s_{\mathrm{sup}}] \ge \left[ \tau_s-d_{\mathrm{TV}}(\mathbb P_u,\mathbb P_r) \right]_+ .
\label{eq:retain_collateral}
\end{equation}

\textit{Proof.}
For probability measures under the convention in Eq.~\eqref{eq:tv_definition},
\begin{equation}
d_{\mathrm{TV}}(\mathbb P_u,\mathbb P_r) = \sup_{0\le f\le1} \left| \mathbb{E}_{\mathbb P_u}[f] - \mathbb{E}_{\mathbb P_r}[f] \right|.
\end{equation}
Applying this variational characterization to $f=s_{\mathrm{sup}}$ proves Eq.~\eqref{eq:tv_expectation_bound}; combining it with $\mathbb{E}_{\mathbb P_u}[s_{\mathrm{sup}}]\ge\tau_s$ and $\mathbb{E}_{\mathbb P_r}[s_{\mathrm{sup}}]\ge0$ gives Eq.~\eqref{eq:retain_collateral}.
\hfill$\square$

Here $\mathbb P_u$ and $\mathbb P_r$ are population-level push-forward feature distributions. \tool estimates their overlap from the finite requester-local samples through DC.

\subsection{Model-Based Interpretation of DC}

To connect DC with the overlap term in Eq.~\eqref{eq:retain_collateral}, consider the common-covariance location model
\begin{equation}
\mathbb P_u=\mathcal{N}(\mu_u,\sigma_f^2 I), \qquad \mathbb P_r=\mathcal{N}(\mu_r,\sigma_f^2 I),
\end{equation}
and let $d_{\mu}=\|\mu_u-\mu_r\|_2$. For this model,
\begin{equation}
d_{\mathrm{TV}}(\mathbb P_u,\mathbb P_r) = 2\Phi\left(\frac{d_{\mu}}{2\sigma_f}\right)-1,
\label{eq:gaussian_tv}
\end{equation}
which increases monotonically with the normalized centroid separation $d_{\mu}/\sigma_f$.

When within-cluster distances concentrate around $r_{\mathrm{in}}$, the within-set and cross-set centroid distances used by DC concentrate approximately around
\begin{equation}
r_{\mathrm{in}} \quad\text{and}\quad \sqrt{r_{\mathrm{in}}^2+d_{\mu}^2},
\end{equation}
respectively. The corresponding silhouette-style coefficient is therefore approximated by
\begin{equation}
\bar{\psi} \approx 1-\frac{r_{\mathrm{in}}}{\sqrt{r_{\mathrm{in}}^2+d_{\mu}^2}}, \qquad DC \approx \frac{r_{\mathrm{in}}}{2\sqrt{r_{\mathrm{in}}^2+d_{\mu}^2}}.
\label{eq:dc_separation}
\end{equation}
Hence, under this cluster model, DC decreases with normalized feature separation and increases as the two representation distributions become more entangled. Combined with Eq.~\eqref{eq:retain_collateral}, a larger DC indicates a tighter lower bound on unavoidable retain-side collateral.

\subsection{AS as a Directional-Salience Proxy}

Let $t' < t$ be the requester's latest participation round and define
\begin{equation}
    r_i^{t,t'} := \widehat w_{g,-i}^{t,t'}-w_g^t = -\frac{p_i^{t'}}{1-p_i^{t'}} \left(w_i^{t'}-w_g^t\right).
\end{equation}
This identity shows that the stored aggregation weight scales a requester-specific direction anchored at the deployed model. For $t'=t-1$, it coincides with the standard same-round leave-one-out direction; for delayed requests, it transports the latest available requester direction to $w_g^t$.

Across the evaluated requests, this direction increases the forget loss in all cases. A first-order Taylor expansion around $w_g^t$ gives
\begin{equation}
\begin{aligned}
&L_i(\widehat w_{g,-i}^{t,t'};\mathcal D_i^u)- L_i(w_g^t;\mathcal D_i^u)\\
&\qquad = \nabla L_i(w_g^t;\mathcal D_i^u)^\top r_i^{t,t'} + O\!\left(\|r_i^{t,t'}\|_2^2\right).
\end{aligned}
\end{equation}
Therefore, up to normalization, clipping, and second-order error, AS measures the current magnitude of the forget loss along the requester's latest available update direction. It re-anchors historical requester state at the deployed model and complements DC's representation-level interference signal.

\noindent\textbf{Re-anchoring error.} We compare the AS probe with a reference trajectory that omits the requester's latest upload and replays the subsequent FL rounds. Let $s_0=t'+1$ denote the model index just after the upload was aggregated, and let $h=t-t'-1$ count the subsequent rounds. Write $x_s=w_g^s$ for the actual global model, $v=w_i^{t'}$ for the uploaded model, and $p=p_i^{t'}\in(0,1)$ for its aggregation weight. Removing that upload and renormalizing the remaining weights gives the initial reference model
\begin{equation}
    y_{s_0}=\frac{x_{s_0}-pv}{1-p}.
    \label{eq:as_reanchor_reference}
\end{equation}
Use the same clients, data, and randomness in each subsequent round for both trajectories. With $u_s$ denoting the update increment for round $s$, the common FL map gives
\begin{equation}
\begin{gathered}
    F_s(z)=z+u_s(z), \qquad s_0\le s<t,\\
    x_{s+1}=F_s(x_s), \qquad y_{s+1}=F_s(y_s).
\end{gathered}
\label{eq:as_reanchor_trajectories}
\end{equation}
The two trajectories evaluate the increment at their respective input models. The reference at deployment is $w_{\mathrm{ref}}=y_t$. With $\gamma=p/(1-p)$, the probe in Eq.~\eqref{equ:as_score} is
\begin{equation}
    \widehat y_t
    =\widehat w_{g,-i}^{t,t'}
    =x_t-\gamma(v-x_t)
    =\frac{x_t-pv}{1-p}.
    \label{eq:as_reanchor_probe}
\end{equation}

\noindent\textbf{Parameter error.} Assume each increment map is locally Lipschitz on a region containing both trajectories, with constant $\kappa_s$ for round $s$.
\begin{equation}
    \|u_s(z)-u_s(z')\|_2\le \kappa_s\|z-z'\|_2.
    \label{eq:as_reanchor_update_lipschitz}
\end{equation}
Let $\delta_s=x_s-y_s$. The initial aggregate and the subsequent FL updates give
\begin{equation}
\begin{aligned}
    \delta_{s_0}&=\gamma(v-x_{s_0}),\\
    \delta_{s+1}-\delta_s&=u_s(x_s)-u_s(y_s).
\end{aligned}
\label{eq:as_reanchor_difference}
\end{equation}
The triangle inequality and Eq.~\eqref{eq:as_reanchor_update_lipschitz} give the recursion bound
\begin{equation}
    \|\delta_s\|_2
    \le \|\delta_{s_0}\|_2 \prod_{r=s_0}^{s-1}(1+\kappa_r).
    \label{eq:as_reanchor_propagation}
\end{equation}
Let $\Lambda_t=\prod_{s=s_0}^{t-1}(1+\kappa_s)$, with empty products equal to one. Summing the increments in Eq.~\eqref{eq:as_reanchor_difference} and telescoping the products gives
\begin{equation}
\begin{aligned}
    \|\delta_t-\delta_{s_0}\|_2
    &\le \sum_{s=s_0}^{t-1}\kappa_s\|\delta_s\|_2\\
    &\le \|\delta_{s_0}\|_2
        \sum_{s=s_0}^{t-1}\kappa_s\prod_{r=s_0}^{s-1}(1+\kappa_r)\\
    &=(\Lambda_t-1)\|\delta_{s_0}\|_2.
\end{aligned}
\label{eq:as_reanchor_increment_sum}
\end{equation}
Substituting the probe and the initial offset yields
\begin{equation}
    \widehat y_t-y_t
    =\delta_t-\delta_{s_0}+\gamma(x_t-x_{s_0}).
    \label{eq:as_reanchor_error_decomp}
\end{equation}
Define the actual drift $D_t=\|x_t-x_{s_0}\|_2$ and the upload offset $a=\|v-x_{s_0}\|_2$. Applying Eq.~\eqref{eq:as_reanchor_increment_sum} in Eq.~\eqref{eq:as_reanchor_error_decomp} gives
\begin{equation}
\begin{aligned}
    \|\widehat y_t-y_t\|_2 &\le B_t,\\
    B_t &=\gamma\bigl[D_t+(\Lambda_t-1)a\bigr].
\end{aligned}
\label{eq:as_reanchor_parameter_bound}
\end{equation}
The two terms account for actual global drift and for changes to the initial perturbation during subsequent training. If the actual model moves by at most $b$ per round and every update-increment Lipschitz constant is at most $B$, then
\begin{equation}
    D_t\le hb,\qquad \Lambda_t\le(1+B)^h.
    \label{eq:as_reanchor_uniform_bounds}
\end{equation}
The exponential inequality gives
\begin{equation}
    (1+B)^h-1\le e^{Bh}-1\le Bh e^{Bh}.
    \label{eq:as_reanchor_exponential}
\end{equation}
Taking $A=\gamma(b+Ba)$, we obtain
\begin{equation}
\begin{aligned}
    \|\widehat y_t-y_t\|_2
    &\le \gamma\bigl[hb+a\bigl((1+B)^h-1\bigr)\bigr]\\
    &\le Ah e^{Bh}.
\end{aligned}
\label{eq:as_reanchor_delay_bound}
\end{equation}
An upload from the immediately preceding round has no intervening updates, so the probe equals the reference aggregate.
\begin{equation}
    h=0,\qquad B_t=0,\qquad \widehat y_t=y_t.
    \label{eq:as_reanchor_zero_delay}
\end{equation}

\noindent\textbf{AS and budget error.} Let $\ell(z)=L_i(z;\mathcal D_i^u)$ be the forget loss, and let $\ell_0=\ell(x_t)$ be its nonnegative value on the current model. Assume the loss is locally Lipschitz between the two probe models and that both probe losses have a positive lower bound.
\begin{equation}
\begin{gathered}
    |\ell(\widehat y_t)-\ell(y_t)|
    \le L_\ell\|\widehat y_t-y_t\|_2,\\
    \min\{\ell(\widehat y_t),\ell(y_t)\}\ge m_\ell>0.
\end{gathered}
\label{eq:as_reanchor_loss_conditions}
\end{equation}
Using the same $\ell_0$ for both scores in Eq.~\eqref{equ:as_score} gives
\begin{equation}
\begin{aligned}
    \mathrm{AS}_t
    &=\min\!\left\{1,\left|1-\frac{\ell_0}{\ell(\widehat y_t)}\right|\right\},\\
    \mathrm{AS}_t^{\mathrm{ref}}
    &=\min\!\left\{1,\left|1-\frac{\ell_0}{\ell(y_t)}\right|\right\}.
\end{aligned}
\label{eq:as_reanchor_scores}
\end{equation}
Absolute value and upper clipping are both 1-Lipschitz. With $C_\ell=\ell_0L_\ell/m_\ell^2$, the AS error satisfies
\begin{equation}
\begin{aligned}
    |\mathrm{AS}_t-\mathrm{AS}_t^{\mathrm{ref}}|
    &\le \frac{\ell_0|\ell(\widehat y_t)-\ell(y_t)|}
                   {\ell(\widehat y_t)\ell(y_t)}\\
    &\le C_\ell\|\widehat y_t-y_t\|_2\\
    &\le C_\ell B_t.
\end{aligned}
\label{eq:as_reanchor_score_bound}
\end{equation}
DC uses the same current model and local sets in both scores. Define the reference difficulty and budget by replacing only AS with $\mathrm{AS}_t^{\mathrm{ref}}$ in Eq.~\eqref{equ:diff} and the budget rule. The candidate fraction $\rho_l=\min\{1,\alpha\,\mathit{diff}\}$ is $\alpha$-Lipschitz in $\mathit{diff}$, so
\begin{equation}
\begin{aligned}
    |\mathit{diff}-\mathit{diff}^{\mathrm{ref}}|
    &=\lambda|\mathrm{AS}_t-\mathrm{AS}_t^{\mathrm{ref}}|,\\
    |\rho_l-\rho_l^{\mathrm{ref}}|
    &\le\alpha\lambda C_\ell B_t.
\end{aligned}
\label{eq:as_reanchor_budget_bound}
\end{equation}
For the integer budget $K_l=\lceil P^{(l)}\rho_l\rceil$, rounding gives a bound on the number of selected units.
\begin{equation}
    |K_l-K_l^{\mathrm{ref}}|
    \le\left\lceil P^{(l)}|\rho_l-\rho_l^{\mathrm{ref}}|\right\rceil.
    \label{eq:as_reanchor_count_bound}
\end{equation}
With no intervening updates, the two AS scores and their corresponding budgets coincide whenever the scores are defined.

\noindent\textbf{Scope of the reference.} The reference aggregate may retain earlier requester influence through the remaining uploads. Let $z_{s_0}$ be an alternative starting model that also removes this earlier influence, and let $z_t$ follow the same subsequent maps. Define the initial history gap as $e_{\mathrm{hist}}=\|y_{s_0}-z_{s_0}\|_2$. If the same Lipschitz bounds apply to the two reference trajectories, then
\begin{equation}
\begin{aligned}
    \|y_t-z_t\|_2 &\le \Lambda_t e_{\mathrm{hist}},\\
    \|\widehat y_t-z_t\|_2 &\le B_t+\Lambda_t e_{\mathrm{hist}}.
\end{aligned}
\label{eq:as_reanchor_history}
\end{equation}
Bounding the second term requires information about earlier training. The reference trajectory and its stability constants serve only in the analysis.

\subsection{Closed-Form Derivation of the Dual Mask}

Let
\begin{equation}
\chi^{(l)}=M_+^{(l)}-M_-^{(l)}, \qquad a^{(l)}=\mathbf1-M'^{(l)}.
\end{equation}
The contrast-regularized attenuation objective is
\begin{equation}
\max_{0\le a^{(l)}\le1} \langle\chi^{(l)},a^{(l)}\rangle -\frac12\|a^{(l)}\|_2^2.
\label{eq:mask_appendix}
\end{equation}
The problem is separable across coordinates. For each $r$,
\begin{equation}
a_r^\star = \Pi_{[0,1]}(\chi_r) = \max(0,\chi_r).
\end{equation}
Since $\chi_r\in[-1,1]$,
\begin{equation}
a_r^\star=\max(0,\chi_r) = \operatorname{ReLU} \bigl(M_+^{(l)}[r]-M_-^{(l)}[r]\bigr).
\end{equation}
Consequently,
\begin{equation}
M'^{(l)} = \mathbf 1-a^{(l)\star} = \mathbf1-\operatorname{ReLU}(M_+^{(l)}-M_-^{(l)}),
\end{equation}
which is exactly the dual mask used by \tool.

\subsection{Layer-Local Formulation of \modsupA}

Fix an editable layer $l$, its input $X^{(l)}$, the forget-side mask $M_+^{(l)}$, and the pre-edit reference activation
\begin{equation}
Y_g^{(l)} = \mathcal A_l(\Theta_g^{(l)};X^{(l)}).
\end{equation}
For any candidate layer parameters $\Theta^{(l)}$, define
\begin{equation}
Y_{\Theta}^{(l)} = \mathcal A_l(\Theta^{(l)};X^{(l)}).
\end{equation}
We consider the constrained problem
\begin{equation}
\begin{aligned}
\min_{\Theta^{(l)}}\quad& J_{\mathrm{prox}}^{(l)}(\Theta^{(l)})  \coloneqq \left\| \bigl(Y_{\Theta}^{(l)}-Y_g^{(l)}\bigr) \odot \bigl(1-M_+^{(l)}\bigr) \right\|_2^2 \\
\text{s.t.}\quad& J_{\mathrm{sup}}^{(l)}(\Theta^{(l)}) \coloneqq \left\| Y_{\Theta}^{(l)} \odot M_+^{(l)} \right\|_1 \le \kappa_l .
\end{aligned}
\label{eq:masked_proximity_appendix}
\end{equation}
Here, $J_{\mathrm{prox}}^{(l)}(\Theta^{(l)})$ measures activation drift outside the forget-side mask, whereas $J_{\mathrm{sup}}^{(l)}(\Theta^{(l)})$ measures the remaining response inside that mask.

For a Lagrange multiplier $\mu_l\ge0$, the Lagrangian is
\begin{equation}
\mathfrak{L}_l(\Theta^{(l)},\mu_l) = J_{\mathrm{prox}}^{(l)}(\Theta^{(l)}) + \mu_l \bigl(J_{\mathrm{sup}}^{(l)}(\Theta^{(l)})-\kappa_l\bigr).
\label{eq:mod3_lagrangian}
\end{equation}
For any fixed $\mu_l>0$, division by $\mu_l$ preserves the minimizers with respect to $\Theta^{(l)}$. Removing the constant $-\kappa_l$ gives
\begin{equation}
\mathcal{L}^{(l)}(\Theta^{(l)}) = J_{\mathrm{sup}}^{(l)}(\Theta^{(l)}) + \epsilon J_{\mathrm{prox}}^{(l)}(\Theta^{(l)}), \qquad \epsilon=\mu_l^{-1},
\label{eq:mod3_penalized}
\end{equation}
which is exactly the loss used in Eq.~\eqref{eq:suppression_loss}.

For a convolutional or linear layer and fixed $X^{(l)}$, $\mathcal A_l(\Theta^{(l)};X^{(l)})$ is affine in $\Theta^{(l)}$. Since the $\ell_1$ norm and squared $\ell_2$ norm are convex, $\mathcal{L}^{(l)}$ is convex in the isolated layer parameters. Because $X_b^{(l)}$ is detached, the objective depends only on $\Theta^{(l)}$. The implemented \modsupA update is therefore block-separable and requires no joint convexity of the complete network.

Let
\begin{equation}
Y_m^{(l)} = \mathcal A_l(\Theta_m^{(l)};X^{(l)})
\end{equation}
denote the activation after \modclpA. Define
\begin{equation}
    G_{\mathrm{sup},m}^{(l)} = M_+^{(l)}\odot \operatorname{sign}(Y_m^{(l)}\odot M_+^{(l)}),
\label{eq:mod3_q}
\end{equation}
\begin{equation}
G_{\mathrm{prox},m}^{(l)} = (Y_m^{(l)}-Y_g^{(l)}) \odot(1-M_+^{(l)})^{\odot2},
\label{eq:mod3_r}
\end{equation}
where ${}^{\odot 2}$ denotes element-wise squaring. A valid output-space subgradient is
\begin{equation}
g_{Y,m}^{(l)} = G_{\mathrm{sup},m}^{(l)} +2\epsilon G_{\mathrm{prox},m}^{(l)}.
\label{eq:mod3_output_subgradient}
\end{equation}

Let $\mathcal{J}_l$ denote the linear map from the layer parameters to its output under the fixed input $X^{(l)}$, and $\mathcal{J}_l^\ast$ its adjoint. A parameter-space subgradient is
\begin{equation}
g_{\Theta,m}^{(l)} = \mathcal J_l^\ast(g_{Y,m}^{(l)}) \in \partial \mathcal L^{(l)}(\Theta_m^{(l)}).
\label{eq:mod3_parameter_subgradient}
\end{equation}
\tool performs the single update
\begin{equation}
\Theta_u^{(l)} = \Theta_m^{(l)} - \eta_s\bar g_{\Theta,m}^{(l)},
\qquad
\bar g_{\Theta,m}^{(l)} \in \partial\overline{\mathcal L}^{(l)} \bigl(\Theta_m^{(l)}\bigr).
\label{eq:mod3_single_step}
\end{equation}

For any minimizer $\Theta_\star^{(l)}$ of the penalized objective, convexity and the subgradient inequality give
\begin{equation}
\begin{aligned}
& \qquad \left\| \Theta_u^{(l)}-\Theta_\star^{(l)} \right\|_2^2 \le{} \left\| \Theta_m^{(l)}-\Theta_\star^{(l)} \right\|_2^2 \\
&- 2\eta_s \left( \overline{\mathcal L}^{(l)}(\Theta_m^{(l)}) - \overline{\mathcal L}^{(l)}(\Theta_\star^{(l)}) \right) + \eta_s^2 \left\|\bar g_{\Theta, m}^{(l)}\right\|_2^2 .
\end{aligned}
\label{eq:mod3_subgradient_progress}
\end{equation}
Equation~\eqref{eq:mod3_subgradient_progress} gives the isolated-layer interpretation of $\mathcal L^{(l)}$; Algorithm~\ref{alg:nafu_overview} computes each $\bar g_{\Theta,m}^{(l)}$ by sample-weighted gradient accumulation on detached inputs and applies the block-local updates simultaneously after one forget-set pass.

\noindent\textbf{Complementarity of the Two Surrogates.} Therefore, DC and AS target distinct local effects: forget-retain interference and the directional salience of the requester's latest update. We combine them into the normalized surrogate $\mathit{diff}$.

\section{Theoretical Analysis Details}
\label{app:theorem}
In this section, we provide the detailed proof of Theorems~\ref{thm:bounded_edit} and~\ref{thm:gap_retrain}. 

\subsection{The proof of Theorem~\ref{thm:bounded_edit}}
\label{app_proof_unlearn_gap}
We first bound the parameter change induced by \modclpA before the one-step suppression update. For layer $l$, let $\Theta_g^{(l)}=\{\theta_{g, r}^{(l)}\}_{r=1}^{P^{(l)}}$ denote the pre-modulation parameters grouped by output unit, where an output unit corresponds to an output channel in a convolutional layer and to an output row/neuron in a linear layer. \modclpA produces a fixed scaling mask $M_s^{(l)}$, and the modulated parameters are
\begin{equation}
    \Theta_m^{(l)} = M_s^{(l)}\odot \Theta_g^{(l)} .
\end{equation}
Let
\begin{equation}
    a_r^{(l)}=1-s_r^{(l)},
\end{equation}
be the attenuation applied to output unit $r$. By construction of the dual mask, we have
\begin{equation}
    0\le a_r^{(l)}\le1.
\end{equation}
By construction, each sample-level output-unit mask $m_\xi^{(l)}$ contains at most $K_l=\lceil\rho_lP^{(l)}\rceil$ selected units. Therefore, the averaged forget-side mask satisfies $\|M_+^{(l)}\|_1\le K_l$. Although its support may exceed $K_l$ after averaging across samples, the soft budget is preserved. The retain-aware subtraction and ReLU can only reduce the resulting attenuation mass, yielding
$\|a^{(l)}\|_1\le K_l$.
\begin{equation}
    \|a^{(l)}\|_1\le K_l .
\end{equation}

Therefore,
\begin{equation}
\begin{aligned}
    \|\Theta_m^{(l)}-\Theta_g^{(l)}\|_2^2 &= \sum_{r=1}^{P^{(l)}}(a_r^{(l)})^2 \|\theta_{g,r}^{(l)}\|_2^2 \le \sum_{r=1}^{P^{(l)}}a_r^{(l)} \|\theta_{g,r}^{(l)}\|_2^2 \\ & \le \mathcal E_l(K_l),
\end{aligned}
\end{equation}
where
\begin{equation}
    \mathcal E_l(K_l) = \max_{\Omega\subseteq[P^{(l)}], |\Omega|\leq K_l}\sum_{r\in\Omega}\|\theta_{g,r}^{(l)}\|^2,
\end{equation}
which is the largest $K_l$-unit parameter energy in layer $l$. Equivalently, a simpler but looser
bound is
\begin{equation}
    \|\Theta_m^{(l)}-\Theta_g^{(l)}\|_2^2 \le B_l^2K_l,
    \qquad B_l=\max_{r\in[P^{(l)}]}\|\theta_{g,r}^{(l)}\|_2 .
\end{equation}
Since different layers correspond to disjoint parameter blocks, summing over edited layers gives
\begin{equation}
    \|w_m-w_g\|_2 \le \sqrt{\sum_{l\in\mathcal J}\mathcal E_l(K_l)}.
\end{equation}

We next bound the one-step selective feature suppression update induced by \modsupA. 

Let $Y_g^{(l)}$ denote the reference response of the received global model, and let $Y_m^{(l)}$ denote the response of the modulated model:
\begin{equation}
    Y_g^{(l)}=\mathcal A_l(\Theta_g^{(l)};X^{(l)}),
    \qquad
    Y_m^{(l)}=\mathcal A_l(\Theta_m^{(l)};X^{(l)}),
\end{equation}
where $\mathcal A_l(\cdot;X^{(l)})$ denotes the layer operation, i.e., convolution for a convolutional layer and matrix multiplication for a linear layer. During \modsupA, $Y_g^{(l)}$ is treated as a fixed reference response, while the optimization is applied to the modulated parameters $\Theta_m^{(l)}$.

The selective suppression loss is
\begin{equation}
    \mathcal L^{(l)} =\|Y_m^{(l)}\odot M_+^{(l)}\|_1+\epsilon\|(Y_m^{(l)}-Y_g^{(l)})\odot(1-M_+^{(l)})\|_2^2 .
\end{equation}

Define
\begin{equation}
\begin{split}
    G_{\mathrm{sup}}^{(l)} &=\operatorname{sign}(Y_m^{(l)}\odot M_+^{(l)})\odot M_+^{(l)},\\
    G_{\mathrm{prox}}^{(l)}&=(Y_m^{(l)}-Y_g^{(l)})\odot(1-M_+^{(l)})^{\odot2} .
\end{split}
\end{equation}

Then the subgradient of $\mathcal L^{(l)}$ with respect to $Y_m^{(l)}$ is
\begin{equation}
    \frac{\partial \mathcal L^{(l)}}{\partial Y_m^{(l)}}=G_{\mathrm{sup}}^{(l)}+2\epsilon G_{\mathrm{prox}}^{(l)} .
\end{equation}

Let $\mathcal J_l$ be the local linear map induced by the layer input $X^{(l)}$. For a convolutional layer, the adjoint $(\mathcal J_l)^\ast$ corresponds to correlation with the input feature; for a linear layer, it corresponds to multiplication by $(X^{(l)})^\top$. Applying the chain rule gives
\begin{equation}
    \nabla_{\Theta_m^{(l)}}\mathcal L^{(l)}=(\mathcal J_l)^\ast\left(G_{\mathrm{sup}}^{(l)}+2\epsilon G_{\mathrm{prox}}^{(l)}\right).
\end{equation}

We assume the normalized input feature makes the adjoint map non-expansive:
\begin{equation}
    \|(\mathcal J_l)^\ast V\|_2\le \|V\|_2 .
\end{equation}
If the operator norm is bounded by $\Gamma_l$ instead, the following bound is multiplied by $\Gamma_l^2$. Under this condition, we have
\begin{equation}
\begin{aligned}
    \|\nabla_{\Theta_m^{(l)}}\mathcal L^{(l)}\|_2^2
    &\le\left\|G_{\mathrm{sup}}^{(l)}+2\epsilon G_{\mathrm{prox}}^{(l)}\right\|_2^2 \\
    &\le2\|G_{\mathrm{sup}}^{(l)}\|_2^2+8\epsilon^2\|G_{\mathrm{prox}}^{(l)}\|_2^2 .
\end{aligned}
\end{equation}

We now bound the two terms separately. By construction, $M_+^{(l)}$ is the average of sample-wise Top-$K_l$ binary activation masks. Therefore,
\begin{equation}
    0\le M_+^{(l)}\le 1, \qquad \|M_+^{(l)}\|_1\le K_l, \qquad K_l=\lceil\rho_l P^{(l)}\rceil .
\end{equation}
The feature-to-weight projection used in \modclpA is an averaging or broadcasting operation over nonnegative mask values, and is therefore non-expansive with respect to this soft budget. Hence, the corresponding projected attenuation also remains controlled by the same $K_l$ budget. Since $|\operatorname{sign}(\cdot)|\le 1$, we have
\begin{equation}
\begin{aligned}
    \|G_{\mathrm{sup}}^{(l)}\|_2^2
    &=\|\operatorname{sign}(Y_m^{(l)}\odot M_+^{(l)})\odot M_+^{(l)}\|_2^2 \\
    &\le\|M_+^{(l)}\|_2^2 \\
    &\le\|M_+^{(l)}\|_1 \\
    &\le K_l .
\end{aligned}
\end{equation}
This step uses the soft-budget property of the mask and does not require the support of $M_+^{(l)}$ to have size at most $K_l$.

For the residual term, since $0\le 1-M_+^{(l)}\le 1$, we have
\begin{equation}
\begin{aligned}
    \|G_{\mathrm{prox}}^{(l)}\|_2
    &= \|(Y_m^{(l)}-Y_g^{(l)})\odot(1-M_+^{(l)})^2\|_2 \\
    &\le \|Y_m^{(l)}-Y_g^{(l)}\|_2 .
\end{aligned}
\end{equation}
Under the bounded residual feature condition,
\begin{equation}
    \|Y_m^{(l)}-Y_g^{(l)}\|_2\le G_l .
\end{equation}
Therefore,
\begin{equation}
    \|G_{\mathrm{prox}}^{(l)}\|_2\le G_l .
\end{equation}

Combining the above inequalities yields
\begin{equation}
\begin{aligned}
    \|\nabla_{\Theta_m^{(l)}}\mathcal L^{(l)}\|_2^2
    &\le 2\|G_{\mathrm{sup}}^{(l)}\|_2^2 + 8\epsilon^2\|G_{\mathrm{prox}}^{(l)}\|_2^2 \\
    &\le 2K_l+8\epsilon^2G_l^2 .
\end{aligned}
\end{equation}

The implemented gradient is the sample-weighted average $\bar g^{(l)}=\sum_b\omega_b g_b^{(l)}$, where $\omega_b=|\mathcal B_b|/n_u$ and $\sum_b\omega_b=1$. For each mini-batch $\mathcal B_b$, let $g_b^{(l)}$ be the gradient of the sample-averaged batch objective; the preceding bound applies to every $g_b^{(l)}$.

By Jensen's inequality,
\begin{equation}
\|\bar g^{(l)}\|_2^2 \leq \sum_b\omega_b\|g_b^{(l)}\|_2^2 \leq 2K_l+8\epsilon^2G_l^2.
\end{equation}

Thus,
\begin{equation}
    \|\Theta_u^{(l)}-\Theta_m^{(l)}\|_2^2 = \eta_s^2\|\bar g^{(l)}\|_2^2 \le \eta_s^2 \left( 2K_l+8\epsilon^2G_l^2 \right).
\end{equation}

Because different layers occupy disjoint parameter blocks, summing over the edited layers gives
\begin{equation}
\begin{aligned}
    \|w_u-w_m\|_2^2
    &= \sum_{l\in\mathcal J} \|\Theta_u^{(l)}-\Theta_m^{(l)}\|_2^2 \\
    &\le \eta_s^2 \sum_{l\in\mathcal J} \left( 2K_l+8\epsilon^2G_l^2 \right).
\end{aligned}
\end{equation}
Taking the square root gives
\begin{equation}
    \|w_u-w_m\|_2\le \eta_s \sqrt{ \sum_{l\in\mathcal J} \left( 2K_l+8\epsilon^2G_l^2\right)} .
\end{equation}

Combining this one-step suppression bound with the deterministic modulation bound gives
\begin{equation}
\begin{aligned}
    \|w_u-w_g\|_2
    &\le\|w_m-w_g\|_2+\|w_u-w_m\|_2 \\
    &\le\sqrt{\sum_{l\in\mathcal J}\mathcal E_l(K_l)}+\eta_s\sqrt{\sum_{l\in\mathcal J}\left(2K_l+8\epsilon^2G_l^2\right)} .
\end{aligned}
\end{equation}

Finally, using $K_l=\lceil\rho_lP^{(l)}\rceil$ and $G_l\le G$, we obtain
\begin{equation}
\begin{aligned}
    \|w_u-w_g\|_2 &\le \sqrt{
    \sum_{l\in\mathcal J} \mathcal E_l(K_l)} + \eta_s\sqrt{\sum_{l\in\mathcal J}\left(2K_l+8\epsilon^2G^2\right)} .
\end{aligned}
\end{equation}
This completes the proof.

\subsection{The proof of Theorem~\ref{thm:gap_retrain}}
\label{app_proof_of_theorem_bound_to_retrain}
To relate \tool to the gold-standard \textit{Retrain} on the retained data, we require a bound on the training sensitivity of the underlying FL optimizer under small dataset perturbations. We adopt the standard neighboring-dataset notion used in stability analyses, where two federated training datasets differ in only one sample at a single client, and we leverage recent stability results for FedAvg that explicitly capture data heterogeneity~\cite{sun2024understanding}.

\begin{lemma}[Stability of FedAvg~\cite{sun2024understanding}]
\label{lem:fedavg_stability_sun}
Consider FedAvg with $N$ clients and total sample size $n=\sum_{i=1}^{N} n_i$. Let $\mathbb{Q}_i$ denote client $i$'s local data distribution and $\mathbb{Q}=\sum_{i=1}^{N} p_i \mathbb{Q}_i$ the global mixture ($p_i = \frac{|\mathcal{D}_i|}{\sum_{j=1}^N|\mathcal{D}_j|}$), and define the heterogeneity level by $H_i \triangleq d_{\mathrm{TV}}(\mathbb{Q}_i,\mathbb{Q})$ and $H_{\max}\triangleq \max_i H_i$.
Assume the following conditions with $F(\theta) = \sum_{i\in\mathcal{S}}p_i\mathbb{E}_{\zeta \sim\mathbb{Q}_i}[\ell(\theta, \zeta)]$ as the round-level global evaluation objective and $F_i(\theta) = \mathbb{E}_{\zeta\sim\mathbb{Q}_i}[\ell(\theta, \zeta)]$ as the local evaluation objective (as in~\cite{sun2024understanding}):
\begin{enumerate}[label=(\roman*)]
    \item the per-sample loss $\ell(\cdot;\zeta)$ is $\gamma$-Lipschitz for all $\zeta$, \ie $|\ell(\theta;\zeta)-\ell(\theta';\zeta)|\leq\gamma\|\theta - \theta'\|$;
    \item the stochastic gradient noise has bounded variance $\sigma_g^2$, \ie $\mathbb{E}[\|\nabla \ell(\theta; z_i) - \nabla F_i(\theta)\|^2] \leq \sigma_g^2$;
    \item $\ell(\cdot;\zeta)$ is $\beta$-smooth for all $\zeta$, \ie $\|\nabla \ell(\theta;\zeta)-\nabla \ell(\theta';\zeta)\| \leq \beta\|\theta - \theta'\|$;
    \item for the convex case, $\ell(\cdot;\zeta)$ is convex additionally.
\end{enumerate}

Let $\mathcal{A}_{\mathrm{avg}}$ denote FedAvg, and let $\mathcal{D}$ and $\mathcal{D}^{(i)}$ be neighboring federated datasets that differ in only one data point of client $i$. Let $\{\theta_t\}_{t=0}^{T}$ and $\{\theta_t'\}_{t=0}^{T}$ be the corresponding server iterates produced by running FedAvg on $\mathcal{D}$ and $\mathcal{D}^{(i)}$ with the same initialization $\theta_0=\theta_0'$.

\noindent\textbf{(Convex losses).}
Under Assumptions (i)-(iv)~\cite{li2026gradient,li2026fedqs} and the stepsize conditions in~\cite{sun2024understanding}, Sun et al. prove that the model deviation is bounded as
\begin{equation}
\begin{split}
    & \qquad e_T \\ &\triangleq \mathbb{E}\|\theta_T-\theta_T'\| \\
    & \le \frac{2}{n}\sum_{t=0}^{T-1}\widetilde\eta_{i,t}^{\mathrm{FL}}\bigl(1+\beta\widetilde\eta_{i,t}^{\mathrm{FL}}\bigr) \Bigl(2\gamma H_i+\mathbb{E}\|\nabla F(\theta_t)\|+\sigma_g\Bigr),
\end{split}
\label{equ:sun_convex_delta}
\end{equation}
where $\widetilde\eta_{i,t}^{\mathrm{FL}}=K_i\eta_{i,t}^{\mathrm{FL}}$ is client $i$'s cumulative local stepsize at round $t$. Consequently, by Lipschitzness, FedAvg is $\varepsilon_{\mathrm{stab}}$-on-average stable (Definition~2 in~\cite{sun2024understanding}) with
\begin{equation}
\mathbb{E}[|F(\theta_T)-F(\theta_T')|]\le \gamma e_T \triangleq \varepsilon_{\mathrm{stab}}.
\label{equ:sun_convex_stab}
\end{equation}

\noindent\textbf{(Non-convex losses).}
Under Assumptions (i)-(iii), with a diminishing stepsize schedule (e.g., $\eta_{i,t}^{\mathrm{FL}}\le 1/(24\beta K(t+1))$ and $K_i=K$ as specified in~\cite{sun2024understanding}), Sun et al. establish an explicit on-average stability (equivalently, generalization) upper bound for FedAvg:
\begin{equation}
\begin{aligned}
    \varepsilon_{\mathrm{stab}} &\lesssim  \widetilde{O}\left(\frac{T^{1/24}}{n}H_{\max}\right) + \widetilde{O}\left(\frac{T^{1/24}}{n}\sigma_g\right) \\
    & + O\Biggl( \left(\frac{G_0}{KN}\right)^{1/4} \frac{T^{5/6}}{n} + \left(G_0^2\widetilde{H}\right)^{1/6} \frac{T^{3/4}}{n} \\
    &\qquad\quad + \sqrt{G_0} \frac{T^{7/12}}{n} \Biggr),
\end{aligned}
\label{equ:sun_nonconvex_stab}
\end{equation}
where $G_0 \triangleq \mathbb{E}[|F(\theta_0)-F(\theta^\star)|]$ and
$\widetilde{H}\triangleq \sum_{i=1}^{N} p_i H_i^2$.
\end{lemma}

\begin{corollary}[Extension to $n_u$-point deletions]
\label{cor:fedavg_m_point}
Let $\mathcal{A}_{\mathrm{avg}}$ be $\varepsilon_{\mathrm{stab}}$-on-average stable under single-point neighboring datasets
(as in Lemma~\ref{lem:fedavg_stability_sun}). Let $\mathcal{D}^{(-n_u)}$ be obtained from $\mathcal{D}$ by removing (equivalently, chaining $n_u$ single-point neighbor operations) $n_u$ samples. Then, for any objective $F$, we have
\begin{equation}
\mathbb{E}[|F(\mathcal{A}_{\mathrm{avg}}(\mathcal{D}))-F(\mathcal{A}_{\mathrm{avg}}(\mathcal{D}^{(-n_u)}))|] \le n_u\varepsilon_{\mathrm{stab}}.
\label{equ:m_point_eps}
\end{equation}
\end{corollary}

\noindent\textbf{Proof.}
Construct a sequence of datasets $\{\mathcal{D}^{(s)}\}_{s=0}^{n_u}$ such that $\mathcal{D}^{(0)}=\mathcal{D}$, $\mathcal{D}^{(n_u)}=\mathcal{D}^{(-n_u)}$, and each consecutive pair
$\mathcal{D}^{(s-1)}$ and $\mathcal{D}^{(s)}$ differs in exactly one sample.
Let $w^{(s)}\triangleq \mathcal{A}_{\mathrm{avg}}(\mathcal{D}^{(s)})$.
By the triangle inequality and single-point stability,
\begin{equation}
\begin{split}
    \mathbb{E}[|F(w^{(0)})-F(w^{(n_u)})|] & \le \sum_{s=1}^{n_u}\mathbb{E}[|F(w^{(s-1)})-F(w^{(s)})|] \\ & \le \sum_{s=1}^{n_u}\varepsilon_{\mathrm{stab}}  = n_u\varepsilon_{\mathrm{stab}},
\end{split}
\end{equation}
which proves~\eqref{equ:m_point_eps}.

Based on Lemma~\ref{lem:fedavg_stability_sun} and Corollary~\ref{cor:fedavg_m_point}, we begin the proof of Theorem~\ref{thm:gap_retrain}:

\noindent\textbf{Proof.} Recall that Theorem~\ref{thm:bounded_edit} yields the bound $\|w_u-w_g\|_2 \le B_{\mathrm{edit}}$. Let $w_r$ be the gold-standard model obtained by retraining the same FedAvg procedure $\mathcal{A}_{\mathrm{avg}}$ on the retained dataset (i.e., with the unlearning dataset removed). All the following inequalities are understood under the same coupling of algorithmic randomness used in Lemma~\ref{lem:fedavg_stability_sun}.

By adding and subtracting the intermediate term $F(w_g)$ and applying the triangle inequality,
\begin{equation}
\begin{split}
    \mathbb{E}[|F(w_u)-F(w_r)|] & \le \mathbb{E}[|F(w_u)-F(w_g)|] \\ & \quad + \mathbb{E}[|F(w_g)-F(w_r)|].
\end{split}
\label{equ:thm52_decomp}
\end{equation}

Since $F$ is $\beta$-smooth, the descent lemma gives, for any $w,w'$,
\begin{equation}
F(w) \le F(w') + \langle \nabla F(w'),\, w-w' \rangle + \frac{\beta}{2}\|w-w'\|_2^2.
\label{equ:smooth_descent_lemma}
\end{equation}
Applying \eqref{equ:smooth_descent_lemma} with $(w,w')=(w_u,w_g)$, together with the matching smoothness lower bound $F(w_u)\ge F(w_g)+\langle \nabla F(w_g),\, w_u-w_g\rangle-\frac{\beta}{2}\|w_u-w_g\|_2^2$ and the Cauchy-Schwarz inequality, we obtain the standard symmetric bound
\begin{equation}
\begin{split}
    |F(w_u)-F(w_g)| & \le \|\nabla F(w_g)\|_2\,\|w_u-w_g\|_2 \\ & \qquad + \frac{\beta}{2}\|w_u-w_g\|_2^2.
\end{split}
\label{equ:obj_gap_general}
\end{equation}

In our setting, the deployed model $w_g$ is $\nu$-approximately stationary for $F$, \ie $\|\nabla F(w_g)\|_2 \le \nu$, reflecting that unlearning requests are issued on a converged model; this assumption is justified in detail in the Appendix. Instantiating \eqref{equ:obj_gap_general} with $\|\nabla F(w_g)\|_2\le\nu$ and $\|w_u-w_g\|_2\le B_{\mathrm{edit}}$ yields
\begin{equation}
\begin{split}
  |F(w_u)-F(w_g)| 
& \le \nu\,\|w_u-w_g\|_2 + \frac{\beta}{2}\|w_u-w_g\|_2^2 \\
& \le \nu B_{\mathrm{edit}} + \frac{\beta}{2}B_{\mathrm{edit}}^2.
\end{split}
\label{equ:thm52_first_term}
\end{equation}

Let $\mathcal{D}$ denote the original federated dataset used to obtain $w_g$, and let $n_u=|\mathcal{D}^u_i|$. By definition,
\begin{equation}
w_g = \mathcal{A}_{\mathrm{avg}}(\mathcal{D}),\qquad
w_r = \mathcal{A}_{\mathrm{avg}}(\mathcal{D}^{(-n_u)}).
\end{equation}

Applying Lemma~\ref{lem:fedavg_stability_sun} and Corollary~\ref{cor:fedavg_m_point}, which chains $n_u$ single-point perturbations to connect $\mathcal{D}$ and $\mathcal{D}^{(-n_u)}$, yields
\begin{equation}
\begin{split}
    & \qquad \mathbb{E}[|F(w_g)-F(w_r)|] \\ & =\mathbb{E}[|F(\mathcal{A}_{\mathrm{avg}}(\mathcal{D}))-F(\mathcal{A}_{\mathrm{avg}}(\mathcal{D}^{(-n_u)}))|] \\ & \le n_u\varepsilon_{\mathrm{stab}},
\end{split}
\label{equ:thm52_second_term}
\end{equation}
where $\varepsilon_{\mathrm{stab}}$ comes from Lemma~\ref{lem:fedavg_stability_sun}.

Substituting \eqref{equ:thm52_first_term} and \eqref{equ:thm52_second_term} into \eqref{equ:thm52_decomp},
we obtain
\begin{equation}
\mathbb{E}[|F(w_u)-F(w_r)|] \le \nu B_{\mathrm{edit}} + \frac{\beta}{2}B_{\mathrm{edit}}^2 + n_u\varepsilon_{\mathrm{stab}},
\end{equation}
which completes the proof. When $w_g$ is exactly stationary ($\nu=0$), the bound reduces to the two-term form $\frac{\beta}{2}B_{\mathrm{edit}}^2 + n_u\varepsilon_{\mathrm{stab}}$.

\subsection{Justification of Theoretical Assumptions}
\label{app:assumption_justification}

Our theoretical results rely on standard regularity assumptions commonly adopted in optimization and stability analyses of federated learning, which serve as standard regularity conditions that enable an interpretable decomposition of the gap to \textit{Retrain}. Here, we justify why these assumptions are practically reasonable in our setting in detail.

\noindent\textbf{Bounded layer-response residuals in Theorem~\ref{thm:bounded_edit}.}
The proof of Theorem~\ref{thm:bounded_edit} assumes bounded intermediate activations, i.e., $\|Y_m^{(l)}-Y_g^{(l)}\|_2\le G_l$, to control the gradient magnitude of the one-step suppression operator. A uniform bound on both activations is a sufficient condition, since $\|Y_m^{(l)}-Y_g^{(l)}\|_2\le 2G_0$ whenever $\|Y_m^{(l)}\|_2,\|Y_g^{(l)}\|_2\le G_0$. This assumption is standard in neural network analyses~\cite{ioffe2015batch,hardt2016train,li2020federated} and is typically satisfied in practice for the following reasons. First, inputs are bounded after preprocessing, which constrains activations. Meanwhile, modern FL pipelines widely employ normalization and regularization that empirically stabilize activation statistics and mitigate exploding activations/gradients~\cite{li2021fedbn}. Therefore, the bounded-activation assumption serves as a local regularity condition around the converged model.

\noindent\textbf{Non-expansive detached layer maps.}
The assumption of non-expansive adjoint mapping states that, with normalized inputs, the adjoint of each layer's linear map (correlation with the input feature for convolutional layers, and multiplication by $(X^{(l)})^{\top}$ for linear layers) is non-expansive. The operator norm of this adjoint is governed by the scale of the input activations, which is kept controlled in practice by input preprocessing and normalization layers~\cite{ioffe2015batch,li2021fedbn}. The non-expansive case corresponds to operator norm $\Gamma_l\leq1$; for general bounded $\Gamma_l$, the gradient bound scales by $\Gamma_l^2$.

\noindent\textbf{$\beta$-smoothness of the evaluation objective in Theorem~\ref{thm:gap_retrain}.}
Theorem~\ref{thm:gap_retrain} assumes the evaluation objective $F(\cdot)$ is $\beta$-smooth. When $F$ is taken as the expected training or test loss (e.g., cross-entropy composed with a smooth network), $\beta$-smoothness is a standard local condition and underlies most convergence and stability analyses in FL~\cite{li2020federated,li2019convergence,karimireddy2020scaffold}. The bound connects parameter edits to variation in a smooth objective; the residual probes provide metric-specific evaluation.

\noindent\textbf{Chaining $n_u$ deletions and the linear $n_u\varepsilon_{\mathrm{stab}}$ scaling.}
We upper bound the deviation between the original model trained on $\mathcal{D}$ and the retraining oracle trained on $\mathcal{D}^{(-n_u)}$ by chaining $n_u$ single-point perturbations~\cite{sun2024understanding,liu2023certified}, leading to the standard $n_u\varepsilon_{\mathrm{stab}}$ term. This is a worst-case bound that is widely used in stability arguments~\cite{hardt2016train, ullah2021machine}: it provides a clean decomposition of the retraining gap into the intrinsic sensitivity of FedAvg to removing data~\cite{sekhari2021remember}, and the additional deviation introduced by our bounded edit ($\nu B_{\mathrm{edit}}+\frac{\beta}{2}B_{\mathrm{edit}}^2$). We note that the linear scaling may be loose when deletions are redundant or highly correlated; nevertheless, it yields an interpretable, monotone dependence on the forget-set size and suffices for explaining how the optimizer's sensitivity fundamentally limits any lightweight unlearning approach~\cite{gupta2021adaptive,ullah2021machine}.

\noindent\textbf{$\nu$-approximate stationarity of the pre-unlearning global model.}
Theorem~\ref{thm:gap_retrain} assumes that the deployed model $w_g$ is $\nu$-approximately stationary for $F$, \ie $\|\nabla F(w_g)\|_2\le\nu$, and the resulting bound retains the first-order term $\nu B_{\mathrm{edit}}$ explicitly. The assumption is practically mild because $w_g$ is the converged FedAvg model on which unlearning requests are issued~\cite{asad2020fedopt,li2020federated,collins2022fedavg}: after sufficient training rounds, optimization enters a regime where per-round improvements diminish, and the gradient norm (or an equivalent stationarity measure) becomes small~\cite{reddi2020adaptive,das2022faster,crawshaw2023federated}. Moreover, $\nu$ admits an operational proxy: under FedAvg, the norm of the aggregated server update per round tracks the stepsize-scaled global gradient norm, so approximate stationarity can be monitored during training as a standard convergence diagnostic, without any unlearning-time coordination. When $w_g$ is exactly stationary ($\nu=0$), the bound reduces to the two-term form $\frac{\beta}{2}B_{\mathrm{edit}}^2+n_u\varepsilon_{\mathrm{stab}}$; in general, both edit-induced terms $\nu B_{\mathrm{edit}}$ and $\frac{\beta}{2}B_{\mathrm{edit}}^2$ vanish as the edit radius $B_{\mathrm{edit}}\to 0$ and are monotone in the difficulty score through $B_{\mathrm{edit}}$, so the qualitative interpretation of Theorem~\ref{thm:gap_retrain} is unchanged.

\section{A Case Study: Illustrations of Feature Entanglement and Unlearning Difficulty}
\label{app:entangled-features}

This appendix provides a qualitative yet reproducible illustration of why data heterogeneity in federated learning (FL) induces different degrees of representation entanglement, which in turn translates into different levels of unlearning difficulty. The key idea is that an unlearning request is intrinsically a selective model-editing problem: the algorithm must remove the influence of a target subset (the forget set) while preserving the behaviors supported by the remaining data (the retain set). When the learned representations of the forget set are heavily mixed with those of the retain set, any attempt to suppress the former is more likely to disrupt the latter, making unlearning harder. Our difficulty coefficient (DC) operationalizes this notion by quantifying how entangled the two sets are in the representation space used by our method.

\begin{figure}[!t]
	\centering
	\subfloat[IID]{\includegraphics[width=0.3\linewidth]{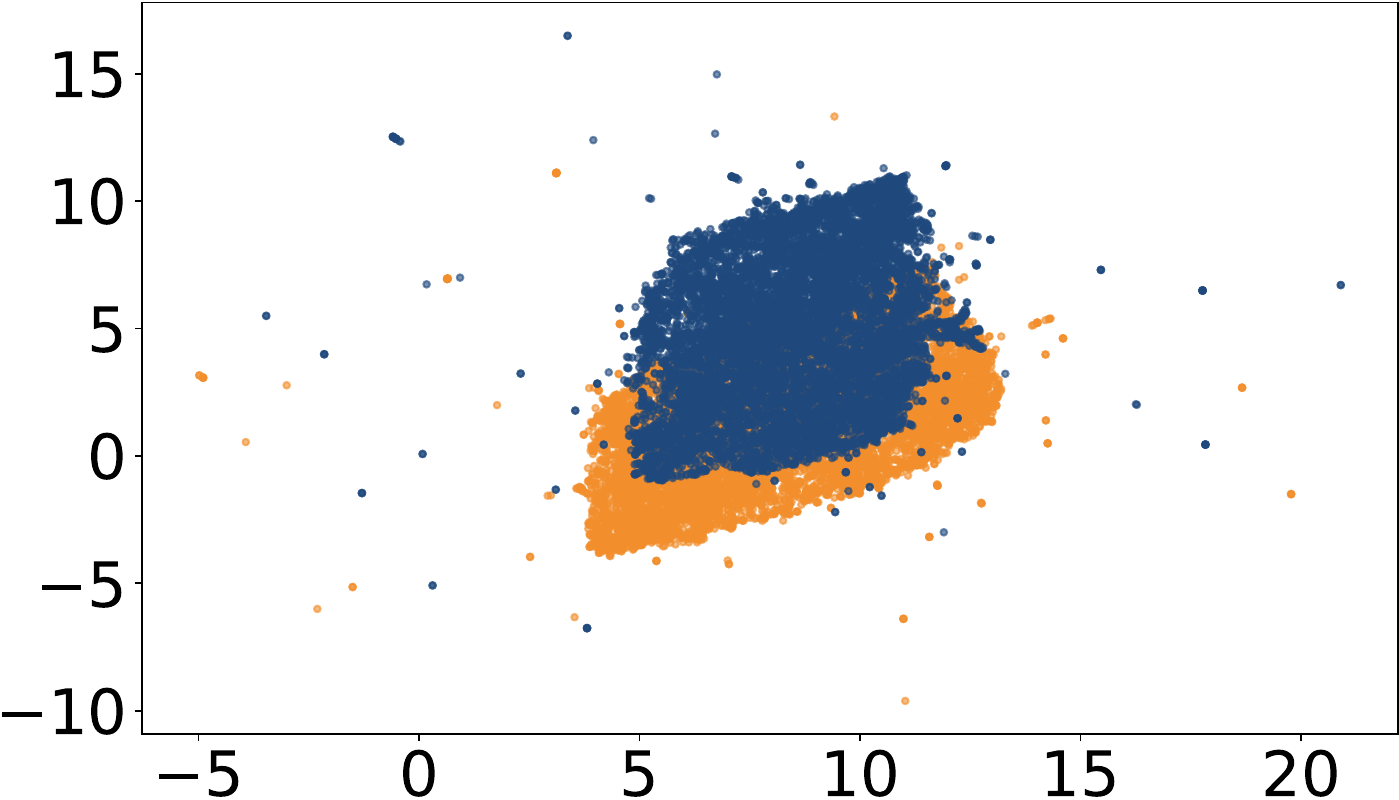}\label{fig_entangle_iid}}
	\hspace{1mm}
	\subfloat[Label-isolated]{\includegraphics[width=0.3\linewidth]{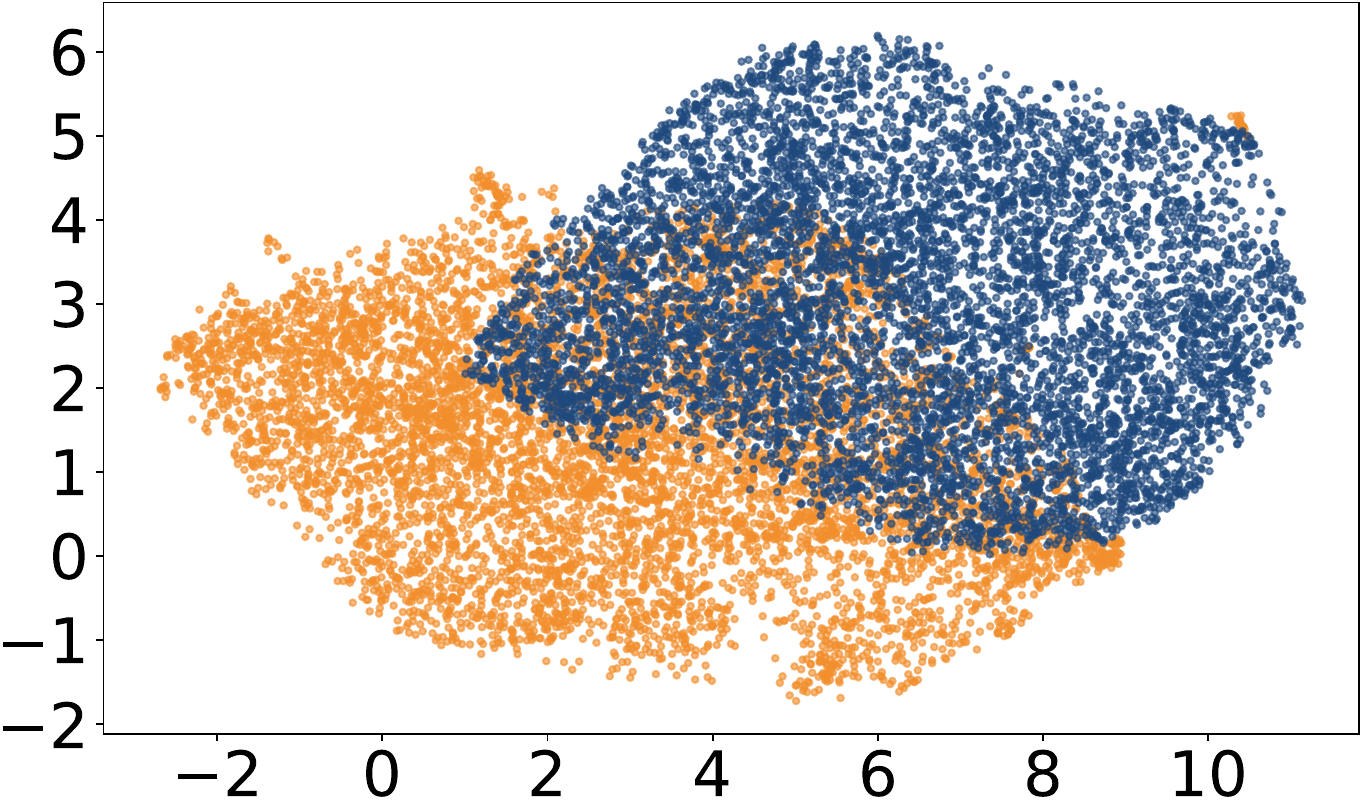}\label{fig_entangle_noniid}}
	\hspace{1mm}
	\subfloat[Hetero Dirichlet]{\includegraphics[width=0.3\linewidth]{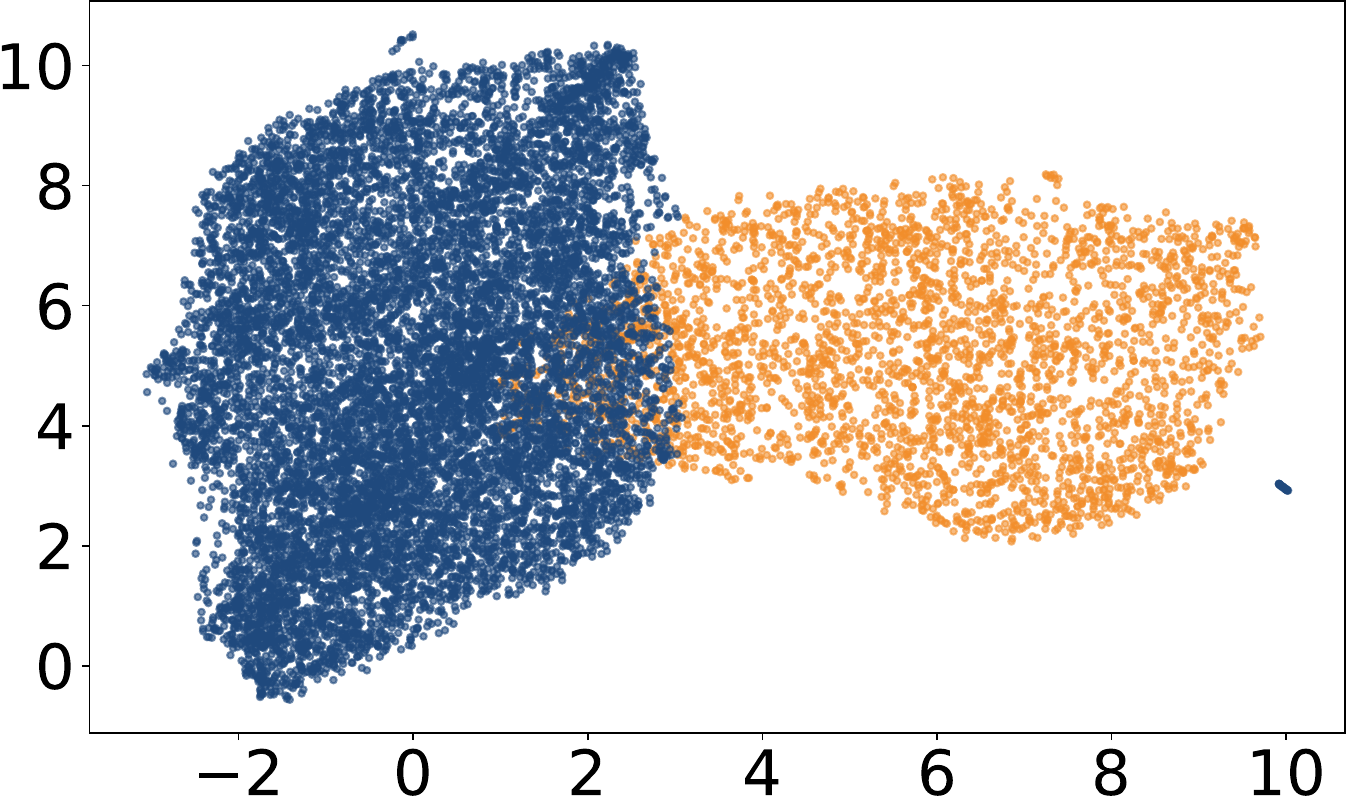}\label{fig_entangle_hetero}}
	\caption{Feature space entanglement between unlearned ($\mathcal{D}^u$) and retained ($\mathcal{D}^r$) data under three data distributions, visualized via UMAP~\cite{mcinnes2018umap}. Semantic axis labels are omitted because UMAP coordinates are relative.}
	\label{fig:entangled}
\end{figure}

\subsection{Experimental Settings}

We consider a two-client FL setup on CIFAR-10. We focus on a sample-unlearning scenario initiated by Client 1 only and compare the feature distribution of the unlearning dataset $\mathcal{D}^{u}$ and the retaining dataset $\mathcal{D}^{r}$. We compare three representative partitioning schemes and apply UMAP~\cite{mcinnes2018umap} to project the feature representations into 2D, illustrated in Fig.~\ref{fig:entangled}:
\begin{enumerate}[label=(\alph*)]
    \item \textbf{IID.} The CIFAR-10 training set is randomly split into two disjoint halves, one per client. This induces similar label proportions and similar feature coverage across clients. 
    \item \textbf{Label-isolated (label-disjoint shards).} We adopt an extreme label-shards style partition (commonly used as a stress-test for heterogeneity), where Client 1 holds samples from classes 0-4 and Client 2 holds samples from classes 5-9 (cf.\ standard shards constructions; see also~\cite{JMLR:v24:22-0440} for widely used implementations).
    \item \textbf{Heterogeneous Dirichlet.} We generate a more realistic non-IID partition by sampling class proportions for each client from a Dirichlet distribution with concentration parameter $x=0.01$ (heterogeneous Dirichlet partition), as in FedLab~\cite{JMLR:v24:22-0440}. A smaller $x$ produces stronger heterogeneity by skewing each client toward a subset of classes, while still allowing partial class overlap. 
\end{enumerate}

\noindent\textbf{Results and Analysis:} Fig.~\ref{fig:entangled} visualizes the UMAP projections of the learned representations for $\mathcal{D}^{u}$ (orange) and $\mathcal{D}^{r}$ (blue) under the three partitioning schemes.

In Fig.~\ref{fig:entangled}(a), the orange and blue points exhibit substantial overlap across most regions of the 2D projection. This indicates that, after collaborative training, the representations of the samples to be forgotten are highly interwoven with those of the retained data. Under this condition, any model edit aimed at suppressing $\mathcal{D}^{u}$ is likely to perturb features that are simultaneously used to represent and predict on $\mathcal{D}^{r}$. Consequently, the unlearning procedure must negotiate a sharper trade-off: improving forgetting efficacy tends to incur larger utility loss unless the method is explicitly designed to localize and control the edit.

In Fig.~\ref{fig:entangled}(b), the two sets show a clearer shift in their occupied regions compared to IID, reflecting the stronger client heterogeneity induced by label isolation. However, noticeable overlap remains. This is expected because the global model still learns generic, cross-class visual primitives (e.g., edges, textures, and shared mid-level features) that are beneficial for both the forget and retain sets. Therefore, even in an extreme label-disjoint scenario, forgetting part of Client 1's data is not a purely local operation in representation space; collateral effects on $\mathcal{D}^{r}$ remain possible.

In Fig.~\ref{fig:entangled}(c), the orange and blue points exhibit a more pronounced separation with a smaller region of overlap. This pattern is consistent with the intuition that stronger heterogeneity (via Dirichlet-skewed class proportions) can reduce the degree to which the forget set shares the same representation subspace as the retain set. In turn, the unlearning algorithm can more often target features predominantly associated with $\mathcal{D}^{u}$, reducing interference on $\mathcal{D}^{r}$.

The qualitative trends above align with the role of the DC score in our method. DC measures how inseparable the forget set and retain set are in that space. When DC is larger, the two sets are more entangled: samples are not substantially closer to their own set than to the other set, implying that the forget-related representations are shared or co-adapted with retain-related representations. In such cases, a successful unlearning update must either (i) apply a stronger edit, which increases the risk of degrading utility on $\mathcal{D}^{r}$, or (ii) incorporate additional mechanisms to localize the edit and suppress only the forget-related features. Conversely, when DC is smaller and the two sets are less mixed, selective suppression becomes less likely to harm retained behaviors, and unlearning is empirically easier.

This case study supports the central motivation behind our difficulty-aware design: representation entanglement is a direct driver of unlearning difficulty, and DC provides an operational, model-dependent signal that quantifies this entanglement in the same feature space where unlearning edits are applied.

\section{Boundary case of DC score in \moddifA}
\label{app:DC_boundary}
This section clarifies how we handle two boundary cases in the definition of the dataset complexity (DC) score, where the silhouette-style normalization in Equation~\eqref{equ:silhouette_coefficient} becomes ill-defined. Specifically, the denominator can vanish due to degenerate embeddings, and the distance term to the remaining set becomes undefined under client unlearning when $\mathcal{D}_i^r=\emptyset$. To ensure the DC score remains well-posed and consistent with its interpretation as an entanglement indicator that governs pruning intensity, we discuss these two cases separately below.

\noindent\textbf{Case I: Degenerate embeddings.}
The silhouette coefficient in Equation~\eqref{equ:silhouette_coefficient} normalizes by 
$\max\{\phi(\xi,w_g^t;\mathcal{D}_i^r),\,\phi(\xi,w_g^t;\mathcal{D}_i^u)\}$ and is undefined when this denominator equals zero. This happens if and only if
\begin{equation}
    \phi(\xi,w_g^t;\mathcal{D}_i^u)=0 \quad \text{and} \quad \phi(\xi,w_g^t;\mathcal{D}_i^r)=0,
    \label{appeq_dc_case1}
\end{equation}
for some $\xi \in \mathcal{D}_i^u \cup \mathcal{D}_i^r$. 

By the definition of $\phi(\cdot)$, since $\phi(\xi)=0$ iff embedding equals the centroid, Equation~\eqref{appeq_dc_case1} implies
\begin{equation}
g(\xi,w_g^t)=\mu_u \triangleq \frac{1}{|\mathcal{D}_i^u|}\sum_{\xi'\in\mathcal{D}_i^u} g(\xi',w_g^t),
\end{equation}
and
\begin{equation}
g(\xi,w_g^t)=\mu_r \triangleq \frac{1}{|\mathcal{D}_i^r|}\sum_{\xi'\in\mathcal{D}_i^r} g(\xi',w_g^t).
\end{equation}
Hence, we have $\mu_u=\mu_r=g(\xi,w_g^t)$. 

Intuitively, the two sets share the same first moment in the embedding space, and there exists a sample that lies exactly at this shared centroid. For that sample, the silhouette-style coefficient is undefined because both numerator distances vanish. More importantly, any attempt to selectively perturb representations around the centroid is inherently non-discriminative: updates that remove information associated with $\mathcal{D}_i^u$ are likely to simultaneously affect $\mathcal{D}_i^r$.

For these reasons, we treat the occurrence of such a degenerate sample as the worst case for our separability indicator and set $\bar{\psi}=-1$ (equivalently, $DC=1$) for the corresponding unlearning request. This convention ensures the DC score remains well-posed and triggers the most conservative pruning intensity in subsequent modules.

\noindent\textbf{Case II: Client Unlearning.}
In client unlearning, the client $\mathcal{C}_i$ requests removing the contribution of its entire local dataset, i.e., $\mathcal{D}_i^u=\mathcal{D}_i$ and $\mathcal{D}_i^r=\emptyset$. In this case, $\phi(\xi,w_g^t;\mathcal{D}_i^r)$ is not well-defined because the centroid of an empty set does not exist, and Equation~\eqref{equ:silhouette_coefficient} cannot be evaluated as written. 

To make the DC score well-posed in such a case, we adopt the natural convention
$\phi(\xi,w_g^t;\mathcal{D}_i^r)\triangleq 0$ when $\mathcal{D}_i^r=\emptyset$. Under this convention, for any $\xi\in\mathcal{D}_i^u$ with $\phi(\xi,w_g^t;\mathcal{D}_i^u)>0$, Equation~\eqref{equ:silhouette_coefficient} reduces to
\begin{equation}
\psi_u(\xi,w_g^t)=\frac{0-\phi(\xi,w_g^t;\mathcal{D}_i^u)}{\max\{0,\phi(\xi,w_g^t;\mathcal{D}_i^u)\}}=-1,
\end{equation}
which maps to $DC=1$. When $\phi(\xi,w_g^t;\mathcal{D}_i^u)=0$ (i.e., $g(\xi,w_g^t)$ coincides with the unlearning-set centroid), the denominator becomes zero, and the coefficient is again undefined; this situation is covered by the degenerate-embedding handling in Case I and is also assigned $DC=1$.

This choice is also conceptually aligned with the role of DC as an entanglement and difficulty indicator. Compared with sample unlearning, client unlearning removes the maximum amount of client-specific information from the federation, while providing no remaining local reference set to contrast against. Consequently, the separation proxy that DC captures becomes least informative, and the unlearning operation is expected to be most challenging under our direct-editing constraints. Assigning $DC=1$ in this case both resolves the definitional issue and appropriately triggers the most conservative pruning intensity in subsequent modules.

\section{Strength-Selection Analysis and Fixed-Strength Control}
\label{app:fixed_grid}
\noindent\textbf{Protocol.} We replace the difficulty score with a global constant $\mathit{diff}\in\{0.1,\dots,1.0\}$, so that $\rho_l=\min(1,\alpha\cdot \mathit{diff})$; all other components remain unchanged. All runs use the same pre-trained checkpoints, requests, and seeds, evaluated at the immediate checkpoint. For class unlearning, $Q^{\mathrm{rec}}$ uses the pre-unlearning reference $A^{\mathrm{pre}}_{\mathrm{rec}}=39.6$ throughout. Table~\ref{tab:fixed_grid} shows the results. The per-request optima serve as oracle diagnostics of the corresponding strength-response curves.

\begin{table}[!t]
	\centering
	\setlength{\tabcolsep}{1mm}
	\scriptsize
	\resizebox{\columnwidth}{!}{
		\begin{threeparttable}
			\begin{tabular}{llcccc}
				\hline
				\multirow{2}{*}{\makecell{Unlearning \\ Request}}
				& \multirow{2}{*}{Setting}
				& Utility
				& Efficacy
				& Efficiency\tnote{$\dagger$}
				& Trade-off \\
				\cline{3-6}
				&
				& $A_t(\%) \uparrow$
				& Residual Probe\tnote{*}
				& $R_T$ (s) $\downarrow$
				& $BUS \uparrow$ \\
				\hline
 
				\multirow{12}{*}{Client}
				& Retrain                  & 87.9 & 9.4  & 16,328 & 0.768 \\
				& \textbf{\tool}           & 61.5 & 14.5 & 64.57  & \textbf{0.839} \\
				\cline{2-6}
				& $\mathit{diff}{=}0.1$                & 89.6 & 79.7 & 47.22  & 0.585 \\
				& $\mathit{diff}{=}0.2$                & 86.4 & 56.6 & 46.93  & 0.750 \\
				& $\mathit{diff}{=}0.3$                & 85.1 & 56.9 & 44.06  & 0.744 \\
				& $\mathit{diff}{=}0.4$                & 80.4 & 48.2 & 50.21  & 0.776 \\
				& $\mathit{diff}{=}0.5$                & 71.8 & 42.6 & 49.02  & 0.773 \\
				& $\mathit{diff}{=}0.6$                & 67.5 & 36.3 & 47.55  & 0.785 \\
				& $\mathit{diff}{=}0.7$                & 71.0 & 34.5 & 49.21  & 0.805 \\
				& $\mathit{diff}{=}0.8$                & 53.9 & 12.4 & 49.97  & \underline{0.809} \\
				& $\mathit{diff}{=}0.9$                & 40.1 & 9.3  & 50.94  & 0.742 \\
				& $\mathit{diff}{=}1.0$                & 35.0 & 10.5 & 51.02  & 0.706 \\
				\hline
 
				\multirow{12}{*}{Sample}
				& Retrain                  & 88.0 & 51.6 & 19,562 & 0.785 \\
				& \textbf{\tool}           & 57.1 & 59.6 & 52.83  & \textbf{0.803} \\
				\cline{2-6}
				& $\mathit{diff}{=}0.1$                & 89.4 & 80.7 & 42.01  & 0.725 \\
				& $\mathit{diff}{=}0.2$                & 87.7 & 79.7 & 42.14  & 0.737 \\
				& $\mathit{diff}{=}0.3$                & 88.4 & 80.1 & 42.18  & 0.733 \\
				& $\mathit{diff}{=}0.4$                & 88.6 & 80.9 & 42.26  & 0.723 \\
				& $\mathit{diff}{=}0.5$                & 72.5 & 76.5 & 42.17  & 0.726 \\
				& $\mathit{diff}{=}0.6$                & 75.3 & 74.9 & 42.23  & 0.752 \\
				& $\mathit{diff}{=}0.7$                & 61.0 & 67.1 & 42.24  & 0.767 \\
				& $\mathit{diff}{=}0.8$                & 59.5 & 65.2 & 42.28  & \underline{0.775} \\
				& $\mathit{diff}{=}0.9$                & 62.3 & 68.1 & 42.29  & 0.764 \\
				& $\mathit{diff}{=}1.0$                & 44.4 & 46.3 & 43.65  & 0.773 \\
				\hline
 
				\multirow{12}{*}{Class}
				& Retrain                  & 78.5 & 125.7 & 13,301 & 0.794 \\
				& \tool         & 53.6 & 147.4 & 58.21  & 0.795 \\
				\cline{2-6}
				& $\mathit{diff}{=}0.1$                & 69.2 & 89.2 & 37.54  & 0.794 \\
				& \textbf{$\mathit{diff}{=}0.2$}                & 54.6 & 145.6 & 37.78  & \textbf{0.808} \\
				& $\mathit{diff}{=}0.3$                & 49.5 & 148.8 & 40.63  & 0.769 \\
				& $\mathit{diff}{=}0.4$                & 48.2 & 141.5 & 41.87  & 0.791 \\
				& $\mathit{diff}{=}0.5$                & 48.3 & 144.5 & 40.14  & 0.780 \\
				& $\mathit{diff}{=}0.6$                & 46.8 & 146.6 & 41.02  & 0.763 \\
				& $\mathit{diff}{=}0.7$                & 46.5 & 145.4 & 41.15  & 0.766 \\
				& $\mathit{diff}{=}0.8$                & 45.4 & 142.7 & 41.72  & \underline{0.771} \\
				& $\mathit{diff}{=}0.9$                & 42.2 & 140.1 & 40.01  & 0.761 \\
				& $\mathit{diff}{=}1.0$                & 43.8 & 139.9 & 42.26  & 0.772 \\
				\hline
			\end{tabular}
			\begin{tablenotes}
				\item[*] Client: backdoor success rate $A_{\mathrm{bd}}$ (\%). Sample: membership-inference accuracy $A_{\mathrm{mia}}$ (\%). Class: FID $A_{\mathrm{rec}}$.
				\item[$\dagger$] For all edited settings, $R_C{=}0.04$\,GB and $R_S{=}0$\,GB; \textit{Retrain} additionally incurs $R_C{=}50.04$\,GB.
			\end{tablenotes}
		\end{threeparttable}
	}
    \caption{Strength-response analysis on ResNet-18/CIFAR-10. The adaptive \tool row computes $\mathit{diff}$ independently from requester-local signals in each run, whereas the fixed-strength rows replace this score with a shared constant $\mathit{diff}=c$, i.e., $\rho_l=\min(1,\alpha c)$. All measurements are taken immediately after unlearning. The grid provides an oracle diagnostic of each request-specific response curve. Best BUS per request type is in bold; the underlined entry is the best single constant over the mixed workload ($\mathit{diff}=0.8$), reported as ``w/ fixed $\mathit{diff}$'' in Table~\ref{tab:ablation}.}
    \label{tab:fixed_grid}
\end{table}

\begin{figure*}
    \centering
    \includegraphics[width=0.9\linewidth]{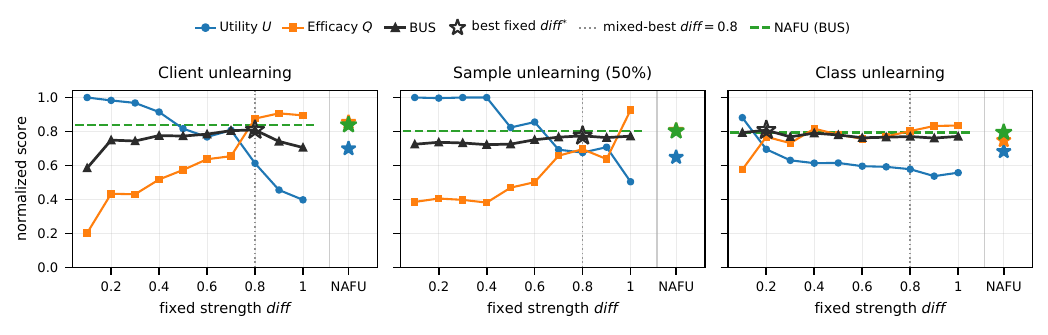}
    \caption{Strength-selection diagnostic on ResNet-18/CIFAR-10 under client, sample, and class unlearning with raw measurements in Table~\ref{tab:fixed_grid}. Hollow stars mark the best per-type constant $\mathit{diff}^{*}$, the dotted vertical line the best single constant on the mixed workload ($\mathit{diff}{=}0.8$), the dashed horizontal line \tool's $BUS$, and the separated right column \tool's $U$, $Q$, and $BUS$. Constants below the per-type optimum under-edit and leave residual signal (low $Q$); constants above it over-edit and sacrifice utility (low $U$). The optima span $\mathit{diff}^{*}{=}0.2$ (class) to $\mathit{diff}^{*}{=}0.8$ (client/sample), and no single constant matches \tool across request types.}
\end{figure*}

\begin{figure}[!t]
    \centering
    \includegraphics[width=0.95\linewidth]{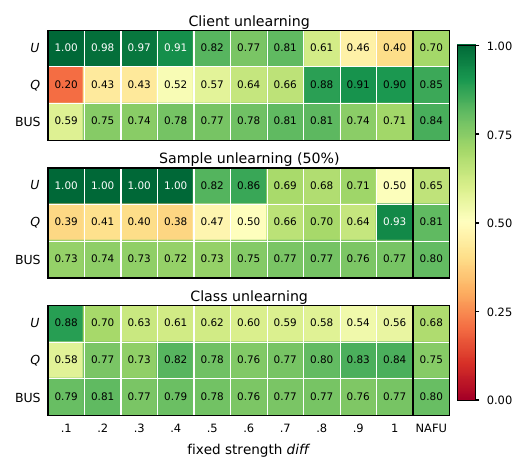}
    \caption{Strength-selection diagnostic on ResNet-18/CIFAR-10 as annotated heatmaps. Rows show normalized utility $U$, efficacy $Q$, and $BUS$ (all in $[0,1]$; greener is better) for $\mathit{diff}\in\{0.1,\dots,1.0\}$. Small constants score low on $Q$ (under-editing), large constants low on $U$ (over-editing); the per-type optima span $\mathit{diff}^{*}{=}0.2$ to $\mathit{diff}^{*}{=}0.8$, and no single constant matches \tool across request types.}
\end{figure}

\noindent\textbf{No single constant serves heterogeneous requests.} The per-type optima are $\mathit{diff}^{*}{=}0.8$ for client unlearning (BUS 0.809), $\mathit{diff}^{*}{=}0.8$ for sample unlearning (0.775), and $\mathit{diff}^{*}{=}0.2$ for class unlearning (0.808), yielding a $4\times$ spread in the preferred strength. Averaged over the three representative request settings, the best single globally shared constant is $\mathit{diff}{=}0.8$ with a mean BUS of 0.785, whereas \tool attains 0.812 and exceeds the $\mathit{diff}{=}0.8$ policy on every request type. The failure modes are direction-specific: constants below the per-type optimum leave substantial residual signal ($A_{\mathrm{bd}}$ of 42.6--79.7\% for $\mathit{diff}\leq0.5$ on the client request and $A_{\mathrm{mia}}\geq74.9\%$ for $\mathit{diff}\leq0.6$ on the sample request), whereas overly large constants sacrifice retained utility, with test accuracy falling 26--53 percentage points below the \textit{Retrain} reference for $\mathit{diff}\geq0.9$. For a given request and run, replacing the adaptive score with \tool's realized $\mathit{diff}$ reproduces the same edit exactly; the fixed-strength grid traces the request-specific strength-response curve of the same NAFU editing operator. The role of \tool is to select an operating point on this curve from requester-local signals. Accordingly, the grid supports two empirical observations: no single globally shared constant performs best over the mixed workload, and requester-dependent selection can reach favorable operating regions without evaluating candidate strengths using \textit{Retrain}-referenced probes.

\noindent\textbf{Threshold and saturation effects.} For sample unlearning, the edit is effectively inert for $\mathit{diff}\leq0.4$: with $\rho_l=0.05\mathit{diff}$, the selected forget-side activations are largely shared with the retain set and are cancelled by $M_{-}$, so noticeable attenuation begins only after the candidate set widens. For class unlearning, the response is steep and then saturates: $A_{\mathrm{rec}}$ changes from 39.6 to 89.2 and 145.6 for $\mathit{diff}\in\{0.1,0.2\}$, respectively, and subsequently remains within the relatively narrow range 139.9--148.8 up to $\mathit{diff}{=}1.0$. This pattern is consistent with additional features selected at larger strengths also being active on retained classes and consequently gated by $M_{-}$. The retain-aware gate therefore limits collateral damage, but it also narrows the useful range of strength adaptation for this request type.

\noindent\textbf{Class unlearning and the oracle-constant caveat.} On the class-4 request, the class-tuned constant $\mathit{diff}{=}0.2$ attains a BUS of 0.808, exceeding \tool's 0.795. However, identifying $\mathit{diff}^{*}$ requires evaluating multiple candidates using utility and efficacy probes defined relative to \textit{Retrain}, which are unavailable during deployment; \tool instead uses the same hyperparameter configuration across all experiments and computes one score directly from requester-local information. Moreover, the class-optimal constant does not transfer to the other request types: on the client and sample requests, $\mathit{diff}{=}0.2$ leaves $A_{\mathrm{bd}}{=}56.6\%$ and $A_{\mathrm{mia}}{=}79.7\%$, respectively. Accordingly, the per-type optimum characterizes the oracle response curve.

\noindent\textbf{Requester-local operating-point selection.} To make the adaptive decision explicit, we additionally report the realized scores selected by \tool in the three representative settings: $\mathit{diff}_{\mathrm{client}}{=}0.7742\pm0.0125$, $\mathit{diff}_{\mathrm{sample}}{=}0.8586\pm0.0311$, and $\mathit{diff}_{\mathrm{class}}{=}0.1197\pm0.0024$ over three independent runs. Each score is computed independently from requester-local signals in its corresponding run, whereas every fixed-strength row applies one shared constant across all runs; consequently, the mean realized score is descriptive and need not coincide exactly with the maximizer of the averaged grid. The resulting adaptive operating points exceed the best per-type fixed-grid BUS by 0.030 and 0.028 on the client and sample requests, respectively, while incurring only a 0.013 gap on the class request, whose strength-response curve has already entered a broad saturation regime. Table~\ref{tab:fixed_grid} evaluates whether the requester-local score selects a favorable region of each oracle strength-response curve.

\section{Evaluation details}
\label{app:sec_eval_detail}

\noindent\textbf{Experimental protocol.} We repeat each experimental configuration using three distinct random seeds. The same set of seeds is shared across methods to facilitate paired comparisons. For each seed, the evaluated methods are executed sequentially on the same hardware platform. We report the arithmetic mean and standard deviation of the three measurements for each configuration. The reported endpoint accuracy (utility) denotes the seed-specific Retrain accuracy used as the common recovery target. For each method, we measure the recovery cost until its test accuracy reaches or exceeds this target.

\noindent\textbf{BUS sensitivity to normalization and aggregation.} We take the geometric mean of dimensionless resource terms so that equal percentage reductions in time or communication have the same effect on cost. We deliberately set $R=1$ at zero communication. The zero communication term makes the resource product zero, giving maximum efficiency credit when a method eliminates network exchanges, which can be decisive in bandwidth-limited deployments. At this boundary, the efficiency score is insensitive to time and storage, so we report $R_T$, $R_C$, and $R_S$ separately. Utility and efficacy still enter BUS. We compute BUS separately for each run using its corresponding reference measurements and subsequently report the mean and standard deviation of the three BUS values.

\noindent For each check in Table~\ref{tab:app_bus_sensitivity}, we change one choice and hold the others fixed. On ImageNet-1K, we replace the geometric mean inside $\mathrm{Cost}$ with an arithmetic mean and keep the outer BUS formula fixed. The arithmetic cost includes FedRecovery's runtime and storage despite its zero communication, lowering its BUS. \tool ranks first under both resource-cost means. For the six matched-accuracy settings, we check the efficacy denominator, the cost scale, and the mean over $U$, $Q$, and $R$. \tool ranks first among the direct-editing methods under every tested variant. In the FEMNIST class setting, this ordering follows from matched utility, a smaller FID deviation from \textit{Retrain}, and lower time and communication.

\begin{table}[!t]
    \centering
    \scriptsize
    \renewcommand{\arraystretch}{0.8}
    \setlength{\tabcolsep}{1mm}
    \begin{tabular*}{\columnwidth}{@{\extracolsep{\fill}}lcc@{}}
        \toprule
        \multicolumn{3}{@{}l}{\textbf{(a) Resource cost on ImageNet-1K}} \\
        \textbf{Method} & \textbf{Geometric cost} & \textbf{Arithmetic cost} \\
        \midrule
        \tool       & \textbf{0.979} & \textbf{0.90} \\
        NoT          & 0.912 & 0.85 \\
        FedRecovery  & 0.347 & 0.04 \\
        \midrule
        \multicolumn{3}{@{}l}{\textbf{(b) Sensitivity on CIFAR-10 and FEMNIST}} \\
        \textbf{Component} & \textbf{Variants} & \textbf{Ranked first} \\
        \midrule
        $Q$ denominator     & $\times\{0.5,1,2\}$ & $6/6$ \\
        $\mathrm{Cost}$ scale & $\times\{0.5,1,2\}$ & $6/6$ \\
        Mean over $U,Q,R$   & Arithmetic & $6/6$ \\
                            & Harmonic & $6/6$ \\
        Geometric weights   & $\{0.5,1,2\}^3$ & $6/6$ \\
        \bottomrule
    \end{tabular*}
    \caption{Sensitivity of BUS to normalization and aggregation. Panel (a) reports BUS for client unlearning on ImageNet-1K (Table~\ref{tab:large_scale_imagenet}). Panel (b) counts the settings in Table~\ref{tab:main_table} in which \tool ranks first for every variant in the row. The weight sweep uses all 27 triples for $U$, $Q$, and $R$.}
    \label{tab:app_bus_sensitivity}
\end{table}

\noindent\textbf{\tool hyperparameters.} All main experiments, including ImageNet-1K with ResNet-152, use $\lambda=0.5$, $\alpha=0.05$, $\epsilon=1$, and $\eta_s=5\times10^{-6}$. We vary these defaults in the labeled ablations and sensitivity sweeps. For $\eta_s$, Fig.~\ref{fig:case_study_parameter} reports the sweep over $\{1,5,10,30,50\}\times10^{-6}$.

\subsection{Dataset Details}
\label{app:dataset-details}

\noindent\textbf{CIFAR-10.}
CIFAR-10~\cite{krizhevsky2009learning} is a standard image classification benchmark consisting of 60{,}000 RGB images of resolution $32\times 32$ from 10 object classes (6,000 images per class). The official split contains 50,000 training images and 10,000 test images. We follow the canonical evaluation and report performance on the test dataset. Unless stated otherwise, images are normalized using the common per-channel mean and standard deviation for CIFAR-10, consistent with standard ResNet training recipes.

\noindent\textbf{FEMNIST.}
FEMNIST~\cite{JMLR:v24:22-0440} (Federated Extended MNIST) is a federated variant of EMNIST. It contains handwritten character images of size $28\times 28$ in grayscale and covers 62 classes (10 digits, 26 uppercase letters, and 26 lowercase letters). The data are partitioned by writer identity, resulting in highly imbalanced client sample sizes. We use the standard federated partition and evaluate on the corresponding held-out test split.

\noindent\textbf{ImageNet-1K.}
ImageNet-1K~\cite{russakovsky2015imagenet} is a large-scale image classification benchmark containing approximately 1.28 million training images and 50,000 validation images from 1,000 object categories. Images vary in resolution and are commonly resized and center-cropped to $224\times224$ during evaluation and training. We follow the standard ImageNet-1K evaluation protocol and report performance on the validation split. 

\subsection{Data Distribution}

\noindent\textbf{IID Partition.}
Under the IID setting~\cite{caldas2018leaf}, we construct client datasets by randomly and uniformly splitting the global training set across clients into disjoint subsets of equal size. This partition yields similar class proportions and comparable data diversity for each client, approximating the independent-and-identically-distributed assumption commonly adopted in centralized learning.

\noindent\textbf{Hetero Dirichlet Partition.}
To model realistic statistical heterogeneity, we adopt the widely used Dirichlet-based non-IID partition~\cite{JMLR:v24:22-0440}. Specifically, for each class $c$, we sample a client-wise class proportion vector $\boldsymbol{\pi}_c \sim \mathrm{Dirichlet}(x\cdot\mathbf{1}_N)$ and assign samples of class $c$ to clients according to $\boldsymbol{\pi}_c$, resulting in client datasets with skewed label distributions. The concentration parameter $x$ controls the heterogeneity level: a smaller $x$ leads to more imbalanced and diverse client label distributions, while a larger $x$ approaches the IID regime. Unless otherwise stated, we use a fixed $x=0.5$ across all experiments and report it alongside the corresponding results to ensure reproducibility.
For the class-unlearning experiments, we follow FedAU~\cite{gu2024unlearning} by assigning all target-class training samples to one requester before FL training. The class request removes those samples from that client's local dataset.

\subsection{Model Architectures}
\label{app:model-details}

\noindent\textbf{ResNet-18.}
We use ResNet-18~\cite{he2016deep} as the backbone for CIFAR-10. ResNet-18 is a residual network composed of four stages of residual blocks with identity skip connections, which mitigate optimization issues such as vanishing gradients and enable stable training. Following common CIFAR adaptations, the network operates on $32\times 32$ images with an appropriately configured stem (e.g., small kernel and no initial aggressive down-sampling). The final classifier is a linear layer mapping the penultimate features to 10 logits.

\noindent\textbf{CNN.}
For FEMNIST, we use a lightweight convolutional neural network with three convolutional layers (kernel size $3\times 3$, stride 1) followed by one max-pooling layer and two fully connected layers. ReLU activations are applied after each convolution and fully connected layer. 

\noindent\textbf{ResNet-34, ResNet-101 \& ResNet-152.}
We use ResNet-34~\cite{he2016deep} as a deeper residual backbone to examine scalability with increased model capacity. ResNet-34 follows the same residual design as ResNet-18, but with a larger number of blocks per stage, yielding a deeper network and higher representational power. We further evaluate on ResNet-101 and ResNet-152~\cite{he2016deep} to stress-test unlearning under substantially larger depth and capacity.

\subsection{Baseline Methods}
\label{app:baseline-details}

\noindent\textbf{Retrain.}
\textit{Retrain} serves as the reference unlearning method by retraining the global model from scratch on the retained data only, i.e., with the target data removed from the training process. In the federated setting, this corresponds to re-running the same FL procedure while excluding the data specified by the unlearning request. \textit{Retrain} provides the strongest unlearning guarantee by construction, but incurs the highest computational cost. In our experiments, \textit{Retrain} uses the same number of global rounds as pre-training.

\noindent\textbf{FedEraser~\cite{liu2021federaser}.}
FedEraser uses stored training history to reconstruct a trajectory excluding the target client. The method replays and calibrates the training trajectory by reversing the effect of the target client’s historical participation and performing a small number of calibration rounds using only retained clients, yielding a corrected global model.

\noindent\textbf{FedRecovery~\cite{zhang2023fedrecovery}.}
FedRecovery removes a target client’s influence by estimating and subtracting the client’s incremental effect from the global model, where the effect is quantified through gradient residuals and weighted by the contribution to reducing the global loss. To support rigorous unlearning guarantees, FedRecovery bounds the discrepancy between the unlearned model and the retraining oracle and applies a Gaussian mechanism to ensure approximate statistical equivalence.

\noindent\textbf{FedAU~\cite{gu2024unlearning}.}
FedAU is a federated unlearning framework supporting different requests. It introduces an auxiliary unlearning module trained for the data to be removed and performs unlearning through a lightweight linear combination of the learning module and the auxiliary module. Notably, the communication/runtime overhead reported in the original FedAU paper~\cite{gu2024unlearning} primarily accounts for the linear unlearning composition step, while largely omitting the additional training cost required to learn the auxiliary unlearning module (see the authors' appendix and public implementation). In our evaluation, we report the end-to-end cost by fully training the auxiliary module following the released codebase.

\noindent\textbf{FedU-U~\cite{WangZTY25}.}
FedU-U implements local influence approximation to remove the contribution of erased samples without requiring access to the full dataset. It includes a utility-preservation mechanism that jointly optimizes the unlearned model using a subset of retained data to mitigate accuracy degradation. The method relies on influence-estimation components to approximate the effect of removed data.

\noindent\textbf{PGD Unlearn~\cite{halimi2022federated}.}
PGD Unlearn performs unlearning primarily on the requesting client via projected gradient ascent on the local loss, constrained within an $\ell_2$ ball around a reference model. The reference is constructed from retained clients’ models to prevent arbitrary parameter drift. After local unlearning, the system optionally runs a small number of federated rounds starting from the locally unlearned model to recover utility on retained data. 

\noindent\textbf{NoT~\cite{khalil2025not}.}
NoT performs unlearning on a converged global model via layer negation followed by short retain-only federated recovery. Upon an unlearning request, NoT selects a layer set $\mathcal{L}_{\text{neg}}$ and flips the sign of the corresponding parameters in $\theta^{\star}$ to obtain a perturbed model $\theta'$, which is then fine-tuned for a few FL rounds using only retained data $\mathcal{D}_k^{r}$ (excluding the removed client for client-wise unlearning).

\noindent\textbf{Baseline selection.} Ferrari~\cite{gu2024ferrari} removes features within records, which falls outside the whole-record deletion tasks we evaluate. The lack of a public FedSSU~\cite{leng2025fedssu} implementation at the time of evaluation limited reproducibility. CDP~\cite{wang2022federated} is specific to class unlearning and relies on cross-client statistics and structural pruning. For these reasons, we omit the three methods from the quantitative comparison.

\begin{table*}[!t] 
	\centering
	\scriptsize 
    \setlength{\tabcolsep}{1mm}
	\resizebox{2.09\columnwidth}{!}{
    \begin{threeparttable}
\begin{tabular}{c|c|l|c|c|ccc|c|c|c|ccc|c} 
        \hline
        \multirow{3}{*}{Scenario}&\multirow{3}{*}{Checkpoint}&\multirow{3}{*}{Method}
        &\multicolumn{6}{c|}{Client Unlearning on $\mathcal{C}_1$}
        &\multicolumn{6}{c}{Client Unlearning on $\mathcal{C}_7$} \\ \cline{4-15}
        & & & Utility$\uparrow$ & Efficacy$\downarrow$ &\multicolumn{3}{c|}{Efficiency$\downarrow$} & Trade-off$\uparrow$
        & Utility$\uparrow$ & Efficacy$\downarrow$ &\multicolumn{3}{c|}{Efficiency$\downarrow$} & Trade-off$\uparrow$\\ \cline{4-15}
        & & & $A_t$ (\%) &$A_{\mathrm{bd}}$ (\%) &$R_T$ (s)&$R_C$ (GB) &$R_S$ (GB)&$\mathrm{BUS}$
        & $A_t$ (\%) &$A_{\mathrm{bd}}$ (\%) &$R_T$ (s)&$R_C$ (GB) &$R_S$ (GB)&$\mathrm{BUS}$\\
        \hline

        \multirow{7}{*}{\makecell{ResNet-18\\CIFAR-10}} & - & \textit{Retrain}
        & 87.9\,$\pm$\,1.67 & 9.4\,$\pm$\,0.38 & 16,328\,$\pm$\,569.97 & 50.04\,$\pm$\,0.00 & 0\,$\pm$\,0.00 & 0.768\,$\pm$\,0.001
        & 88.8\,$\pm$\,1.88 & 10.4\,$\pm$\,0.02 & 17,382\,$\pm$\,550.10 & 50.04\,$\pm$\,0.00 & 0\,$\pm$\,0.00 & 0.765\,$\pm$\,0.000 \\
        \cline{2-15}
        & \multirow{3}{*}{\makecell{Immediate \\ deployability }} & PGD
        & 23.7\,$\pm$\,1.53 & 26.9\,$\pm$\,0.34 & 22.46\,$\pm$\,0.89 & 0.04\,$\pm$\,0.00 & 0\,$\pm$\,0.00 & 0.580\,$\pm$\,0.017
        & 16.7\,$\pm$\,1.37 & 29.9\,$\pm$\,0.20 & 25.67\,$\pm$\,0.65 & 0.04\,$\pm$\,0.00 & 0\,$\pm$\,0.00 & 0.509\,$\pm$\,0.017 \\
        &  & NoT
        & 43.5\,$\pm$\,0.05 & 18.3\,$\pm$\,0.22 & 3.68\,$\pm$\,0.16 & 0.04\,$\pm$\,0.00 & 0\,$\pm$\,0.00 & 0.738\,$\pm$\,0.006
        & 44.9\,$\pm$\,1.68 & 17.4\,$\pm$\,0.21 & 3.45\,$\pm$\,0.10 & 0.04\,$\pm$\,0.00 & 0\,$\pm$\,0.00 & 0.748\,$\pm$\,0.004 \\
\hline
	\end{tabular}
	\end{threeparttable}}
    \caption{Comparison between \tool and direct-editing unlearning methods on utility, efficacy, and efficiency under different experimental scenarios and unlearning requests. $\uparrow$/$\downarrow$ indicate that higher/lower is better, respectively. Shaded rows highlight our method, \tool. Best results under $\mathrm{BUS}$ are in bold.}
    \label{tab:app_main_table_client}
\end{table*}

\begin{table*}[!ht] 
	\centering
	\scriptsize 
    \setlength{\tabcolsep}{1mm}
    \resizebox{2.09\columnwidth}{!}{
    \begin{threeparttable}
	\begin{tabular}{c|l|c|c|ccc|c|c|c|ccc|c} 
        \hline
        \multirow{3}{*}{Scenario}&\multirow{3}{*}{Method}&\multicolumn{6}{c|}{Client Unlearning on $\mathcal{C}_1$}&\multicolumn{6}{c}{Client Unlearning on $\mathcal{C}_7$} \\ \cline{3-14}
        & & Utility$\uparrow$ & Efficacy$\downarrow$ &\multicolumn{3}{c|}{Efficiency$\downarrow$} & Trade-off$\uparrow$& Utility$\uparrow$ & Efficacy$\downarrow$ &\multicolumn{3}{c|}{Efficiency$\downarrow$} & Trade-off$\uparrow$\\ \cline{3-14}
        & & $A_t$ (\%) &$A_{\mathrm{bd}}$ (\%) &$R_T$ (s)&$R_C$ (GB) &$R_S$ (GB)&$\mathrm{BUS}$& $A_t$ (\%) &$A_{\mathrm{bd}}$ (\%) &$R_T$ (s)&$R_C$ (GB) &$R_S$ (GB)&$\mathrm{BUS}$\\
        \hline

        \multirow{7}{*}{\makecell{ResNet-18\\CIFAR-10}} 
        & \textit{Retrain}      & 87.9\,$\pm$\,1.67 & 9.43\,$\pm$\,0.38  & 16,328\,$\pm$\,569.97  & 50.04\,$\pm$\,0.00 & 0\,$\pm$\,0.00    & 0.768\,$\pm$\,0.001 & 88.8\,$\pm$\,1.88 & 10.4\,$\pm$\,0.02 & 17,382\,$\pm$\,550.10  & 50.04\,$\pm$\,0.00 & 0\,$\pm$\,0.00    & 0.765\,$\pm$\,0.000 \\
        & FedEraser    & 82.9\,$\pm$\,0.19 & 11.1\,$\pm$\,0.45  & 4,176\,$\pm$\,104.06   & 11.47\,$\pm$\,0.00 & 9.38\,$\pm$\,0.00 & 0.769\,$\pm$\,0.005 & 88.4\,$\pm$\,0.73 & 11.0\,$\pm$\,0.49 & 5,328\,$\pm$\,193.44   & 11.47\,$\pm$\,0.00 & 9.38\,$\pm$\,0.00 & 0.775\,$\pm$\,0.006 \\
        & FedRecovery  & 24.6\,$\pm$\,1.63 & 10.5\,$\pm$\,0.11  & 29,741\,$\pm$\,837.21  & 0\,$\pm$\,0.00     & 41.7\,$\pm$\,0.00 & 0.630\,$\pm$\,0.011 & 34.6\,$\pm$\,1.58 & 1.16\,$\pm$\,0.50 & 28,946\,$\pm$\,1063.71  & 0\,$\pm$\,0.00     & 41.7\,$\pm$\,0.00 & 0.728\,$\pm$\,0.005 \\
        & FedAU        & 38.9\,$\pm$\,0.83 & 84.3\,$\pm$\,0.18  & 22,469\,$\pm$\,625.98  & 10.42\,$\pm$\,0.00 & 0\,$\pm$\,0.00    & 0.347\,$\pm$\,0.002 & 40.0\,$\pm$\,0.84 & 84.9\,$\pm$\,0.04 & 23,582\,$\pm$\,585.62  & 10.42\,$\pm$\,0.00 & 0\,$\pm$\,0.00    & 0.345\,$\pm$\,0.001 \\
        & FedU-U       & --   & --    & --      & --    & --   & --    & --   & --   & --      & --    & --   & -- \\
\hline
	\end{tabular}
	\end{threeparttable}}
    \caption{Comparison between \tool and recovery-based unlearning methods under different experimental scenarios and unlearning requests. $\uparrow$/$\downarrow$ indicate that higher/lower is better, respectively. Shaded rows highlight \tool. Best results under $\mathrm{BUS}$ are in bold. ``--'' means the method does not support such an unlearning request.}
    \label{tab:app_main_table_system}
\end{table*}

\begin{table}[!t]
    \centering
    \scriptsize
    \setlength{\tabcolsep}{1mm}
    \resizebox{\columnwidth}{!}{
    \begin{threeparttable}
    \begin{tabular}{l|l|cccccc}
        \hline
        \multirow{3}{*}{Scenario} & \multirow{3}{*}{Method}
        & Utility$\uparrow$ & Efficacy$\downarrow$
        & \multicolumn{3}{c}{Efficiency$\downarrow$}
        & Trade-off$\uparrow$ \\ \cline{3-8}
        & & $A_t$ (\%) & $A_{\mathrm{bd}}$
        & \makecell{$R_T$ \\ (s)} & \makecell{$R_C$ \\ (GB)} & \makecell{$R_S$ \\ (GB)}
        & $\mathrm{BUS}$ \\
        \hline
        ResNet-34  & \textit{Retrain}        & 92.33 & 10.3 & 24{,}328 & 100.08 & 0 & 0.7655 \\
                   & \tool-Imm.     & 56.17 & 14.1 & 88.33    & 0.08   & 0 & 0.8017 \\
                   & \tool-Final     & 92.33 & 10.1 & 524.38   & 0.24   & 0 & 0.9534 \\
        \hline
        ResNet-101 & \textit{Retrain}        & 93.89 & 10.1 & 38{,}668 & 500.4  & 0 & 0.7660 \\
                   & \tool-Imm.     & 58.36 & 14.8 & 189.26   & 0.4      & 0 & 0.8091 \\
                   & \tool-Final     & 93.89 & 10.2 & 1{,}033  & 1.6    & 0 & 0.9510 \\
\hline
    \end{tabular}
    \end{threeparttable}}
    \caption{Full scalability results for client unlearning.}
    \label{tab:app_scalability_client}
\end{table}

\begin{table}[!t]
    \centering
    \scriptsize
    \setlength{\tabcolsep}{1mm}
    \resizebox{\columnwidth}{!}{
    \begin{threeparttable}
    \begin{tabular}{l|l|cccccc}
        \hline
        \multirow{3}{*}{Scenario} & \multirow{3}{*}{Method}
        & Utility$\uparrow$ & Efficacy$\downarrow$
        & \multicolumn{3}{c}{Efficiency$\downarrow$}
        & Trade-off$\uparrow$ \\ \cline{3-8}
        & & $A_t$ (\%) & $A_{\mathrm{mia}}$
        & \makecell{$R_T$ \\ (s)} & \makecell{$R_C$ \\ (GB)} & \makecell{$R_S$ \\ (GB)}
        & $\mathrm{BUS}$ \\
        \hline
        ResNet-34  & \textit{Retrain}        & 92.98 & 51.2 & 25{,}328 & 100.08 & 0 & 0.7873 \\
                   & \tool-Imm.     & 57.43 & 58.2 & 94.26    & 0.08   & 0 & 0.7985 \\
                   & \tool-Final     & 92.98 & 52.1 & 738.65   & 0.32   & 0 & 0.9713 \\
        \hline
        ResNet-101 & \textit{Retrain}        & 93.35 & 53.7 & 39{,}928 & 500.4  & 0 & 0.7736 \\
                   & \tool-Imm.     & 59.45 & 60.4 & 175.92   & 0.4    & 0 & 0.7920 \\
                   & \tool-Final     & 93.35 & 54.1 & 1{,}592  & 1.6    & 0 & 0.9561 \\
\hline
    \end{tabular}
    \end{threeparttable}}
    \caption{Full scalability results for sample unlearning with 50\% removal ratio.}
    \label{tab:app_scalability_sample}
\end{table}

\begin{table}[!t]
    \centering
    \scriptsize
    \setlength{\tabcolsep}{1mm}
    \resizebox{\columnwidth}{!}{
    \begin{threeparttable}
    \begin{tabular}{l|l|cccccc}
        \hline
        \multirow{3}{*}{Scenario} & \multirow{3}{*}{Method}
        & Utility$\uparrow$ & Efficacy
        & \multicolumn{3}{c}{Efficiency$\downarrow$}
        & Trade-off$\uparrow$ \\ \cline{3-8}
        & & $A_t$ (\%) & $A_{\mathrm{rec}}$
        & \makecell{$R_T$ \\ (s)} & \makecell{$R_C$ \\ (GB)} & \makecell{$R_S$ \\ (GB)}
        & $\mathrm{BUS}$ \\
        \hline
        ResNet-34  & \textit{Retrain}        & 89.32 & 122.4  & 26{,}228 & 100.08 & 0 & 0.7937 \\
                   & \tool-Imm.     & 53.34 & 122.9  & 87.49    & 0.08   & 0 & 0.8366 \\
                   & \tool-Final     & 89.32 & 110.7  & 997.3    & 0.4    & 0 & 0.9339 \\
        \hline
        ResNet-101 & \textit{Retrain}        & 90.11 & 128.6  & 40{,}479 & 500.4  & 0 & 0.7937 \\
                   & \tool-Imm.     & 55.27 & 119.3  & 238.4    & 0.4    & 0 & 0.8143 \\
                   & \tool-Final     & 90.11 & 114.5  & 1{,}433  & 1.2    & 0 & 0.9304 \\
\hline
    \end{tabular}
    \end{threeparttable}}
    \caption{Full scalability results for class unlearning.}
    \label{tab:app_scalability_class}
\end{table}

\subsection{Details of the Threat Model}
\label{app_detail_of_attack}

\subsubsection{Backdoor Attack.}
For \textit{client unlearning}, we evaluate whether the unlearned model still retains backdoor behavior associated with the target client in federated learning~\cite{bagdasaryan2020backdoor}. We utilize a data-poisoning backdoor attack and quantify its \textit{Attack Success Rate (ASR)}, denoted as $A_{\mathrm{bd}}$ (lower is better). An ideal unlearned model should reduce ASR to the random-guessing level, i.e., $1/C_{\mathrm{cls}}$ for an $C_{\mathrm{cls}}$-class classifier (10\% for CIFAR-10 and $1/62 \approx 1.61\%$ for FEMNIST). We assume a semi-honest FL protocol execution: the server aggregates client updates normally and does not perform specialized defenses. A malicious client can arbitrarily modify its own local training inputs and labels before computing local updates. The attacker observes the global model of each round and trains with the same optimizer and local epochs as benign clients.

Let an input sample be $\mathbf x\in \mathbb R^{C_{\mathrm{in}}\times H_{\mathrm{img}}\times W_{\mathrm{img}}}$ with label $y\in\{0,\ldots,C_{\mathrm{cls}}-1\}$. We define a fixed trigger patch $\mathbf T_{\mathrm{trig}} \in \mathbb R^{C_{\mathrm{in}}\times5\times5}$ placed at the bottom-right corner of the image. In our implementation, $\mathbf T_{\mathrm{trig}}$ is initialized as all zeros, and only the bottom-right $2\times 2$ region is set to high-magnitude constants in the normalized input space as $(\mathbf T_{\mathrm{trig}})_{0,-2:,-2:},\quad (\mathbf T_{\mathrm{trig}})_{1,-2:,-2:},\quad (\mathbf T_{\mathrm{trig}})_{2,-2:,-2:}$,
\begin{equation}
(\mathbf T_{\mathrm{trig}})_{0,-2:,-2:}=1,
\end{equation}
\begin{equation}
(\mathbf T_{\mathrm{trig}})_{1,-2:,-2:}=-1,
\end{equation}
\begin{equation}
(\mathbf T_{\mathrm{trig}})_{2,-2:,-2:}=-1,
\end{equation}
with the remaining entries of $(\mathbf T_{\mathrm{trig}})$ being zero. For grayscale FEMNIST, we first replicate the input to three channels and then apply the same trigger definition. The attacker stamps the trigger onto randomly selected inputs and changes their labels to the target label, while keeping the remaining samples unchanged.

After unlearning, we evaluate backdoor effectiveness on the global test set $\mathcal{D}_{\text{test}}$ by stamping the trigger onto every test input and computing the fraction of predictions equal to $y^\star$ (the backdoor label, fixed to 6 in all experiments). Unless explicitly stated otherwise, ASR is measured by using the same trigger $(\mathbf T_{\mathrm{trig}})$ and target label $y^\star$ across all runs.

\subsubsection{Membership Inference Attack.}
To quantify the efficacy of \textit{Sample Unlearning}, we evaluate the unlearned model via a black-box membership inference attack (MIA) following the implementation in the FedEraser codebase~\cite{liu2021federaser}. The attacker aims to decide whether a queried example belongs to the forgotten subset (member) or not (non-member).

We train an attack classifier using the global model before unlearning as a shadow model, consistent with the FedEraser pipeline. Let $f_w(\mathbf x)\in\mathbb R^{C_{\mathrm{cls}}}$ denote the logits produced by a model with parameters $w$ over $C_{\mathrm{cls}}$ classes. For each queried sample $\mathbf x$, we obtain the softmax probability vector and use its sorted version as the attack feature. This label-agnostic transformation reduces dependence on the ground-truth class identity and provides a more consistent representation across different datasets. We then construct a binary-labeled dataset for training the attacker: (1) \textbf{Members}, consisting of samples drawn from the shadow ``training'' loaders, and (2) \textbf{Non-members}, consisting of samples drawn from a held-out test loader. Features are extracted from the shadow model for both groups, and the resulting attacker dataset is split into train/test partitions with a $90\%/10\%$ ratio. As the attack model, we adopt an XGBoost binary classifier with a tree-based booster. To mitigate potential class imbalance between member and non-member samples during training, we apply the standard positive-class reweighting strategy in the classifier. We train the attacker by minimizing log-loss and use early stopping to prevent overfitting.

Given a target model $w$, we evaluate membership leakage on the forget set used in the unlearning request. Concretely, we treat samples from the forget loader ($\mathcal{D}_i^u$) as \textbf{members} and draw an equal-sized set of \textbf{non-members} from the global test loader by taking batches until the counts match. We then compute the MIA success rate as the attacker’s performance on distinguishing $\mathcal{D}_i^u$ from non-members under a balanced evaluation set. Since the evaluation set is balanced, random guessing yields an expected success of $50\%$, which we treat as the ideal (no distinguishability) point in the main paper’s efficacy metric for sample unlearning.

\subsubsection{Reconstruction Attack.}
We evaluate class-unlearning efficacy under a strong honest-but-curious (HBC) threat model, in which the adversary employs an Auxiliary Classifier GAN (ACGAN) to reconstruct images associated with the target class from the unlearned model. Specifically, the evaluated model is reused as the discriminator and auxiliary classifier, while the generator follows an approximately reversed architecture of the evaluated model, progressively mapping latent vectors to the original input space. We attach a binary source head to the frozen feature extractor of the evaluated model and use its original classification head as the auxiliary classifier. The source head and generator are trained, while the evaluated feature extractor and classifier remain fixed. During attack training, the evaluated feature extractor and original classifier remain fixed, while only the source head and generator are optimized. We train each attack for at least 200 and at most 600 rounds, stopping when the moving-average generator loss changes by less than 0.01 for 5 consecutive rounds. All methods within the same dataset/task use the same stopping rule and maximum attack budget. Reconstruction quality is measured using the Fréchet Inception Distance (FID) between real and reconstructed target-class images. A larger raw FID indicates greater semantic distortion and weaker recoverability of the deleted class. To avoid rewarding arbitrary model degradation or excessive distortion, the normalized efficacy score used in BUS measures closeness to the corresponding Retrain FID rather than treating unboundedly larger FID as better.

\subsection{Additional Results}
\label{sec:app_ret}

\noindent\textbf{Main Result.}
We first present the detailed experimental results of \tool and different kinds of baseline methods (direct-editing or recovery-based) under varying unlearning requests in Tables~\ref{tab:app_main_table_client} and~\ref{tab:app_main_table_system}.

\begin{table}[!t]
    \centering
    \scriptsize
    \renewcommand{\arraystretch}{0.8}
    \setlength{\tabcolsep}{1mm}
    \begin{tabular*}{\columnwidth}{@{\extracolsep{\fill}}llrrrrr@{}}
        \toprule
        \multicolumn{7}{@{}l}{\textbf{(a) Recovery rounds at matched accuracy}} \\
        \textbf{Dataset} & \textbf{Request} & \textbf{Clients} & \textbf{Target (\%)} & \textbf{\tool} & \textbf{PGD} & \textbf{NoT} \\
        \midrule
        CIFAR-10 & Client & 9 & 87.9 & \textbf{2} & 10 & 5 \\
         & Sample & 10 & 88.0 & \textbf{2} & 7 & 4 \\
         & Class & 10 & 78.5 & \textbf{1} & 6 & 14 \\
        \addlinespace[2pt]
        FEMNIST & Client & 9 & 75.6 & \textbf{3} & 6 & 13 \\
         & Sample & 10 & 75.4 & \textbf{3} & 5 & 12 \\
         & Class & 10 & 73.4 & \textbf{4} & 12 & 13 \\
        \bottomrule
    \end{tabular*}\par\smallskip
    \begin{tabular*}{\columnwidth}{@{\extracolsep{\fill}}llrll@{}}
        \toprule
        \multicolumn{5}{@{}l}{\textbf{(b) Concurrent requests before recovery}} \\
        \textbf{Case} & \textbf{Primary type} & \textbf{Acc.\ (\%)} & \textbf{Primary probe} & \textbf{Second probe} \\
        \midrule
        S1 & Client & 55.53 & ASR 15.3\% & ASR 15\% \\
         & Sample & 53.75 & MIA 59.6\% & ASR 13\% \\
         & Class & 42.11 & FID 125.2 & ASR 13\% \\
        \addlinespace[2pt]
        S2 & Client & 56.29 & ASR 12.6\% & MIA 55\% \\
         & Sample & 57.48 & MIA 57.9\% & MIA 56\% \\
         & Class & 52.21 & FID 110.7 & MIA 54\% \\
        \bottomrule
    \end{tabular*}\par\smallskip
    \begin{tabular*}{\columnwidth}{@{\extracolsep{\fill}}lrrr@{}}
        \toprule
        \multicolumn{4}{@{}l}{\textbf{(c) Delayed client unlearning} ($t'=t-2$)} \\
        \textbf{Checkpoint} & \textbf{Acc.\ (\%)} & \textbf{ASR (\%)} & \textbf{BUS} \\
        \midrule
        \textit{Immediate} & 59.8 & 13.2 & 0.835 \\
        \textit{Endpoint} & 87.9 & 10.2 & 0.948 \\
        \bottomrule
    \end{tabular*}
    \caption{Supplementary evaluation of recovery, concurrent requests, and delayed uploads. Panel (a) reports the number of participating clients, the \textit{Retrain} accuracy target, and the recovery rounds for each method. Panels (b) and (c) report \tool results. S1 deletes the second requester's full client contribution, and S2 deletes 30\% of its local records.}
    \label{tab:app_followup_results}
\end{table}

At \textit{Immediate}, we evaluate the edited model before recovery. At \textit{Endpoint}, \tool, PGD, and NoT use the same federated recovery protocol to reach the corresponding \textit{Retrain} test accuracy. For concurrent requests, recovery starts from the merged model. All clients with retained data participate and exclude the requested deletions from training. Endpoint time and communication include editing and recovery.

\noindent\textbf{Scalability.} We present the full scalability results of \tool and \textit{Retrain} in Tables~\ref{tab:app_scalability_client},~\ref{tab:app_scalability_sample}, and~\ref{tab:app_scalability_class}. For CIFAR-10 client unlearning on $\mathcal{C}_1$, \tool reduces the accuracy gap to \textit{Retrain} at the \textit{Immediate} checkpoint by 58.9\% relative to PGD and 40.5\% relative to NoT (Table~\ref{tab:app_main_table_client}). 
The ablation and fixed-strength experiments (Tables~\ref{tab:ablation} and~\ref{tab:fixed_grid}) use the same requests, data partitions, and starting checkpoints, with separate seeds for the editing stage.

\noindent\textbf{Concurrent requests.} Panel (b) of Table~\ref{tab:app_followup_results} pairs the primary requester's efficacy probes from Tables~\ref{tab:app_scalability_client}, \ref{tab:app_scalability_sample}, and~\ref{tab:app_scalability_class} with those of the second requester on the same merged models. It also reports test accuracy before recovery. Within each scenario, the second requester's probe varies little across primary request types.

\noindent\textbf{Delayed client unlearning.} The Dirichlet-partition test leaves one FL round between the aggregation of the stored upload and the edit. Panel (c) of Table~\ref{tab:app_followup_results} reports accuracy, ASR, and BUS for the delayed request. After recovery, \tool reaches the \textit{Retrain} accuracy target and attains a lower ASR than immediately after the edit.